\documentclass[a4paper,12pt]{article}

\usepackage[T1]{fontenc}
\usepackage{mlmodern}
\usepackage[margin=2.5cm]{geometry}
\usepackage{amsmath,amsthm,amssymb}
\usepackage[square,numbers,sort]{natbib}

\newtheorem{theorem}{Theorem}[section]
\newtheorem{lemma}[theorem]{Lemma}
\newtheorem{proposition}[theorem]{Proposition}
\newtheorem{corollary}[theorem]{Corollary}
\theoremstyle{definition}
\newtheorem{example}[theorem]{Example}
\newtheorem{remark}[theorem]{Remark}

\usepackage{authblk}

\begin{document}
%%% Authors names
\author[1]{Ryutaroh Matsumoto}
\author[2]{Ferruh \"Ozbudak}
%%% Affiliations and emails
\affil[1]{Institute of Science Tokyo\thanks{ryutaroh@ict.e.titech.ac.jp}}
\affil[2]{Sabanci University, FENS, Istanbul\thanks{ferruh.ozbudak@sabanciuniv.edu}}
\title{Singleton Bounds and Optimal Stabilizer Constructions for Quantum Rank-Metric Codes}
\date{30 December 2026}
\maketitle
\begin{abstract}
  Let $q$ be a power of a prime $p$.
  We measure Pauli errors on $n$ layers of $m$ qudits of dimension $q$ by
  the rank over $\mathbb{F}_q$ of their $n \times 2m$ label matrices.
  Minimum rank distance $d \geq 1$ occurs at some dimension $K > 1$
  exactly when $\max(n, 2m)(d - 1) < mn$.
  The largest $K$ over all quantum codes is then
  $q^{mn - \max(n, 2m)(d - 1)}$.
  For $d \geq 2$, a stabilizer code of distance $d$ attains this
  dimension exactly when its check space is an additive maximum rank
  distance (MRD) code.
  For these distances we obtain optimal $\mathbb{F}_q$-linear checks on
  every feasible layout by expanding Hermitian ($n \leq 2m$) or
  symplectic ($n \geq 2m$) self-orthogonal Gabidulin codes with a common
  scaled-trace coordinate rule.
  For each integer $K$ with $2 \leq K \leq q^{mn}$, the largest distance
  is $1 + \lfloor (mn - \log_q K)/\max(n, 2m) \rfloor$.

  For additive Calderbank--Shor--Steane (CSS) codes with sector distances
  $d_X, d_Z$, we prove $\log_q K \leq mn - \max(m, n)(d_X + d_Z - 2)$,
  with equality exactly when each nonzero sector check space is MRD.
  Equality can occur even when a sector check space is not
  $\mathbb{F}_q$-linear.
  For every feasible $d \geq 2$, the general dimension bound is attained
  by a stabilizer code whose check space does not split as $C_X \times C_Z$
  in the given coordinates.
  At that distance an additive CSS code attaining the general bound exists
  if and only if $n \leq m$.
  For the same feasible $d \geq 2$, the column bound of Kim and coauthors
  is attained by a stabilizer code exactly when $d$ is odd and
  $n \geq 2m$, or $d = 2$ and $n \leq 2m$.


\end{abstract}

\section{Introduction}
In this paper we study quantum error-correcting codes in the rank metric.
A Pauli error on $n$ layers of $m$ qudits of dimension $q$ is given, up to a
phase, by an $n \times 2m$ matrix over $\mathbb{F}_q$, and its weight is the
rank of this matrix.
For classical codes the rank metric goes back to
Delsarte~\citep{delsarte78} and Gabidulin~\citep{gabidulin85}, and the codes
attaining the Singleton bound are the maximum rank distance (MRD) codes.
We determine the largest dimension of a quantum code at each feasible
minimum rank distance $d$. For $d \geq 2$, a stabilizer code of distance
$d$ attains this dimension if and only if its check space is an additive
MRD code.
The motivation comes from stacked quantum memories, which we now recall.

Scaling fault-tolerant quantum computers motivates architectures that
reduce control overhead while managing correlated faults across blocks
of physical carriers.
Inspired by multi-level cells in classical solid-state memories,
\citet{delfosse24stack} introduced the \emph{stacked quantum memory}
architecture, in which $mn$ qubits are organized into $m$ cells of $n$
layers each and a single-layer Clifford circuit is executed identically
across all $n$ layers.
The transversal CNOT implemented by a single global entangling pulse in
\citep[Fig.~1a]{bluvstein24} motivates shared control as one possible
source of correlated faults.
In our model, a fault on one cell may apply $X$ to all $n$ of its layers,
producing a Pauli of Hamming weight $n$ whose label has rank~$1$ (see
\citep[\S V]{delfosse24stack} and \citep[\S II-B]{nizuka26isita}).
Consequently, a quantum rank-metric code can correct a low-rank correlated
error whose physical Hamming weight exceeds its uniform Hamming correction
radius. Example~\ref{ex:hamming_vs_rank} in Section~\ref{sec:fo_prelim}
illustrates this explicitly with a binary $3$-cell, $6$-layer code that
corrects all Pauli errors of label rank at most~$1$ (including $X$ on all
six layers of one cell), although its uniform Hamming correction radius
is at most~$2$.
Extending stacked quantum memories from binary qubits ($q=2$) to $q$-ary
qudits is likewise motivated by multi-level physical platforms such as
trapped ions and molecular magnets \citep{wang20}; in particular,
\citet{ringbauer22} demonstrated a universal trapped-ion qudit
processor with local dimension up to~$7$.

Let $q$ be a power of a prime $p$.
On $n$ layers of $m$ qudits, each $mn$-qudit Pauli operator is labeled by
the horizontal concatenation
$A = (A_X \mid A_Z) \in \mathbb{F}_q^{n \times 2m}$ of two $n \times m$
matrices, with one row per layer.
Its rank weight is $w_R(A) := \mathrm{rank}_{\mathbb{F}_q}(A)$.
For a quantum code $Q \subseteq (\mathbb{C}^q)^{\otimes mn}$ of
dimension $K := \dim_{\mathbb{C}} Q$ ($2 \leq K \leq q^{mn}$), put
$k := \log_q K$ and define its minimum rank distance $d := d(Q)$ to be
the smallest rank weight of a Pauli label not detectable by $Q$
(for a general code, neither $k$ nor $\log_p K$ need be an integer).
For any vector $x = (x_1, \ldots, x_b) \in \mathbb{F}_{q^a}^b$, we
likewise define its $\mathbb{F}_q$-rank weight $w_R(x)$ to be the
dimension of the $\mathbb{F}_q$-linear span of its entries
$x_1, \ldots, x_b$.
We consider a stacked quantum memory with $m$ cells and $n$ layers,
consisting of $mn$ $q$-ary qudits, in which each circuit location
applies the same ideal gate to the same one or two cells in every layer
and a faulty location may introduce an arbitrary error on the selected
stacks immediately after the ideal gate (affecting at most $n$ or $2n$
qudits, with possibly different errors on different layers).
When $n = 1$ and $m \geq 2$, the physical layout is an ordinary memory
of $m$ qudits, although every nonzero error label still has rank~$1$
regardless of its Hamming weight, so the rank metric does not reduce to
the Hamming metric.

We first recall the earlier work on quantum rank-metric codes for stacked
memories.
\citet{delfosse24stack} formulated binary
stacked quantum memories, analyzed correlated faults via binary Pauli
rank, and gave a binary Calderbank--Shor--Steane (CSS) code on a square
array
\citep[Section~VI, Theorem~2]{delfosse24stack} encoding
$k = a(a - 2r)$ logical qubits with distance at least $r + 1$ for odd
side length $a$ and $r < a/2$ using their group-based definition of
rank (see Remark~\ref{rem:delfosse_conv}).
Following \citep[Proposition~1 and the proof of Theorem~2]{delfosse24stack},
we obtain the $Z$ evaluation vector by raising each entry of the $X$
evaluation vector to the power $2^r$.
For odd $a$ and $1 \leq r < a/2$,
\citet[full version, \S 5, p.~14, after (33)]{nizuka26isita} compute
the minimum rank distance of each trace dual as $r+1$.
In the matrix convention these minima give the two logical sector
distances, since every nonzero check in either sector has rank at
least $a-r+1>r+1$.

\citeauthor{nizuka26isita} treat
binary and prime-field stacked memories (with the roles of $m$ and $n$
reversed relative to the present notation in their model sections
\citep[\S II-B]{nizuka26isita}, \citep[\S 3.1]{nizuka26sita}) and
construct codes at the full length $n = 2m$ in the present notation
whose parameters attain the row bound
\citep[Proposition~III.2, (18)]{kim26}.
At $n = 2m$, the CSS bound below gives $k \leq mn - 4m(d-1)$.
Thus for $d \geq 2$ no positive-rate additive CSS code can attain
the row bound $k = mn - 2m(d-1)$.
In \citep[\S V-A--\S V-B, p.~436]{nizuka26isita}, Nizuka and
Matsumoto use an ordinary Gabidulin code over $\mathbb{F}_{2^{2m}}$ with
base field $\mathbb{F}_2$, building on Hermitian self-dual Gabidulin
codes from an ordinary trace-self-dual basis \citep{islam22} to obtain
nested self-orthogonal subcodes.
In \citep[\S 5.1, pp.~177--178]{nizuka26sita}, they use a generalized
Gabidulin code over $\mathbb{F}_{p^{2m}}$ with base field $\mathbb{F}_p$
via the scaled-basis construction of
\citet[Lemma~2.8 and Theorem~4.1]{ho26} at full length $n = 2m$.

\citet[\S II-F]{kim26}
formulate the stacked rank for arbitrary prime powers $q$.
\citet[\S VII-A]{kim26} also extend the binary construction of
\citep{delfosse24stack} to lengths $a \equiv 2 \pmod{4}$.
Across all lengths with $a \geq 5$, $4 \nmid a$, and $2 \leq r < a/2$
(including odd $a$), they show that the sector distances satisfy
$d_X = d_Z = r + 1$ in the matrix
convention for a self-dual normal basis
\citep[Proposition~VII.3(i)]{kim26}, and give a certifying decoder in
each sector up to rank $\lfloor r/2 \rfloor$
\citep[Proposition~VII.4(iii)--(iv)]{kim26}.

For stabilizer codes encoding a positive integral number of logical
qudits, \citet[Proposition~III.2, (18)--(20)]{kim26} obtained the row
bound $k \leq mn - 2m(d - 1)$ and the mixed cell--row bound (their
column bound), which equals $n(m - d + 1)$ for odd $d$ and
$(n - 2)(m - d + 2)$ for even $d$.
Our main contributions are the following.

(1) \emph{The Singleton bound and the optimal parameters.}
We determine the exact optimum for arbitrary quantum codes on every
layout: a minimum rank distance $d \geq 1$ is feasible at some dimension
greater than one precisely when $\max\{n, 2m\}(d - 1) < mn$, and the
largest code dimension at that distance is
$q^{mn - \max\{n, 2m\}(d - 1)}$ (using the zero check space for $d = 1$,
and Theorems~\ref{thm:fo_general} and~\ref{thm:fo_allK} for $d \geq 2$).
Conversely, at any prescribed integer dimension $2 \leq K \leq q^{mn}$,
the largest distance is
$1 + \lfloor (mn - \log_q K)/\max\{n, 2m\} \rfloor$, even when $K$ is
not a power of $p$ (Theorem~\ref{thm:fo_allK}).
The upper bound is $\log_q K \leq mn - (d - 1)\max\{n, 2m\}$, and it holds
for every quantum code of dimension $K \geq 2$ and minimum rank distance
$d$ (see \eqref{eq:fo_bound} in Theorem~\ref{thm:fo_general}).

(2) \emph{Comparison with the earlier bounds.}
Grouping each layer into a single system of dimension $q^m$ gives the
row bound via \citep[(1)]{grassl22} (recovering the numerical inequality
in \eqref{eq:fo_bound} when $n \leq 2m$), whereas grouping each cell
into a single system of dimension $q^n$ yields the whole-cell bound
$k \leq n(m - 2\lfloor (d - 1)/2 \rfloor)$ via \citep[(1)]{grassl22}.
Group by layers if $n \leq m$ and by cells otherwise.
For $q^{\max\{m, n\}} > 2$, the bound stated in \citet[Theorem~1]{hu20},
with \citep[Definition~3]{hu20} interpreted as explained after
Theorem~\ref{thm:fo_rect}, implies the numerical inequality of
Theorem~\ref{thm:fo_rect}; when $n > 2m$, taking $(u, v) = (0, d - 1)$
in Theorem~\ref{thm:fo_rect} yields \eqref{eq:fo_bound}.
Our bound $mn - \max\{n, 2m\}(d - 1)$ on $k$ is strictly smaller than
the row, whole-cell, and mixed cell--row bounds for $n > 2m$ and even
$d$ in the feasible range.
At $(n, m, d) = (9, 4, 4)$, where $2m \nmid n$, the three erasure bounds give $12$, $18$, and
$14$, while we prove $k \leq 9$ and attain $k = 9$ for every prime power.
For $2m \mid n$, equality in \eqref{eq:fo_bound} can be obtained from earlier
constructions. We explain this in Remark~\ref{rem:fo_stack}.
The geometric reason the unified bound can improve on whole-cell erasure
bounds is that in the feasible range we take $(d - 1)$-dimensional
subspaces $U, U'$ with $U' \subseteq U^\perp$ and constrain column
spaces for $n \leq 2m$ and row spaces otherwise, using the dot and
symplectic products, respectively.
This produces mutually orthogonal detectable label spaces of
$\mathbb{F}_q$-dimension $\max\{n, 2m\}(d - 1)$; when $n > 2m$, it
exploits individual directions in the $2m$ label coordinates even though
a whole-cell erasure consumes two directions at once, and
Lemma~\ref{lem:fo_ab}(3) yields
$\log_q K \leq mn - \max\{n, 2m\}(d - 1)$ for arbitrary code subspaces
(Theorem~\ref{thm:fo_general}).

(3) \emph{Equality.}
For $d \geq 2$, Theorem~\ref{thm:fo_equality} characterizes stabilizer
equality in \eqref{eq:fo_bound} by the maximum rank distance (MRD)
property of the check space.
Lemma~\ref{lem:fo_ab}(2) proves directly a subspace version of the
pointwise Fourier identity of \citet[Theorem~3, (18)]{lai26}.
Using this identity, Theorem~\ref{thm:fo_general} shows that equality in
\eqref{eq:fo_bound} forces $\mathrm{Tr}(\Pi P(A)) = 0$ for
$1 \leq w_R(A) \leq \min\{n, 2m\} - d + 1$, where $\Pi$ projects onto
$Q$ and $P(A)$ represents the label $A$; Corollary~\ref{cor:fo_gcount}
evaluates the rank-$d$ coefficient of the difference of the normalized
weight enumerators.

(4) \emph{Optimal constructions.}
For $d = 1$ the zero check space is optimal,
and for $d \geq 2$ we build optimal stabilizer codes on every feasible
layout over every prime power $q$.
For $n = 2m$, evaluation points yielding Hermitian self-orthogonal
generalized Gabidulin codes are due to \citet[Theorem~4.1]{ho26}.
For $n < 2m$, we use a signed trace-orthogonal basis and a polynomial
with prescribed kernel to construct evaluation points yielding Hermitian
self-orthogonal generalized Gabidulin codes (Theorem~\ref{thm2}).
For $n > 2m$, starting from an alternating form of rank
$2\lfloor n/2 \rfloor$, we use a polynomial with prescribed kernel to
obtain $2m$ independent entries with the required symplectic moments,
without assuming $2m \mid n$ (Theorem~\ref{thm:fo_sympl}).
Write $q = q_0^u$ with $q_0$ a power of $p$.
For the twists of \citet{otal17} allowed in Theorems~\ref{thm3}
and~\ref{thm:fo_tall}, write $\eta$ for the twist coefficient and $h$
for the index in $x \mapsto x^{q_0^h}$ (Section~\ref{sec:fo_exp}).
The resulting optimal additive checks are $\mathbb{F}_q$-linear exactly
when $\eta = 0$ or $u \mid h$.
The untwisted choice $\eta = 0$ works for every prime power.
For each feasible $d \geq 2$, Corollary~\ref{cor:fo_noncss} gives optimal
checks that do not split in the fixed $X, Z$ coordinates, applying a
rank-preserving symplectic shear only if the initial checks split.

(5) \emph{CSS codes.}
For additive CSS codes (extending the
original binary construction \citep{calderbank96,steane96}), the check
space splits as $C = C_X \times C_Z$ in the given coordinates; the
sector distances defined in Corollary~\ref{thm:fo_css} satisfy
$d_{\mathrm{CSS}} = \min\{d_X, d_Z\}$.
For $\mathbb{F}_q$-linear CSS check spaces with $k > 0$ and sector rank
distances $d_X, d_Z$,
\citet[Theorems~III.1, IV.1--IV.2 and Corollary~IV.3]{kim26} established
the CSS Singleton bound $k \leq mn - \max\{m, n\}(d_X + d_Z - 2)$, its
equality structure, optimal pairs, and purity.
We extend both the bound and the equality criterion to arbitrary
$\mathbb{F}_p$-linear CSS check spaces, allowing nonintegral $k$ in the
bound (Example~\ref{ex:fo_nonint}, with $q = 4$, $K = 32$, $k = 5/2$)
and equality even when a sector check space is not $\mathbb{F}_q$-linear
(Example~\ref{ex:fo_cssadd}).
Theorem~\ref{thm:fo_csseq} characterizes CSS equality in
\eqref{eq:SingletonCSS_additive} by the MRD property of each nonzero
sector check space.
The parameters of the CSS codes with equality in
\eqref{eq:SingletonCSS_additive} are also obtained from the classical
coset construction with nested Gabidulin codes of
\citet[Theorem~11 and the last paragraph of \S VI-A,
pp.~1131--1132]{silva11}:
in matrix coordinates the smaller code and the trace dual of the larger
code are the $X$ checks and the $Z$ checks, respectively.
The entropy argument in
\citep[proof of Theorem~12, (13)--(16) and the equality
argument following (16), p.~1132]{silva11}, applied to
the cosets in the two sectors, also gives the additive CSS bound and the
necessity of the MRD condition for each nonzero sector check space.
At feasible $d \geq 2$, a positive-rate additive CSS code of distance at
least $d$ exists exactly when $2(d - 1) < \min\{m, n\}$
(Subsection~\ref{sec:fo_asym}, after Corollary~\ref{thm:fo_css}).
At $(n, m, d) = (9, 4, 4)$, $2(d - 1) = 6 \geq 4$, so no additive
CSS code with $K > 1$ reaches distance~$4$.
For $0 < 2(d - 1) < \min\{m, n\}$, the difference between the largest
achievable values of $k$ for general and additive CSS codes is
$(2\max\{m, n\} - \max\{n, 2m\})(d - 1)$ (for a comparison of upper
bounds see \citep[Remark~III.3, (22)--(23)]{kim26}).
The gap vanishes exactly for $n \leq m$; in that range
\citet[Theorem~IV.2]{kim26} (with both offsets $d - 1$) already attain
the optimum $k = mn - 2m(d - 1)$ over every $\mathbb{F}_q$ via CSS codes.
At $(n, m, d) = (7, 3, 2)$ the row and mixed bounds both give $15$.
The CSS bound at $d_X = d_Z = 2$ gives $7$.
The upper bounds differ by $8$, while the attainable maxima at
distance~$2$ differ by $14 - 7 = 7$.

(6) \emph{Attainment of the column bound.}
For binary codes with $2m \mid n$, $1 \leq j < m$, and
$k = n(m - j)$, \citet[Corollary~III.6]{kim26} give maximum distances
$j + 1$ for stabilizer codes and $\lfloor j/2 \rfloor + 1$ for CSS
codes; for even $j$ the former meets the column bound by part~(iii) when
$n > 2m$ and by part~(i) when $n = 2m$.
\citet[Section~VIII-D]{kim26} ask about attainment of the column bound
at even distances and beyond the family $2m \mid n$.
At $d = 2$, the row and mixed bounds both give $k \leq m(n - 2)$.
\citet[Theorem~IV.2]{kim26} attain equality for $3 \leq n \leq m$ over
every $\mathbb{F}_q$ by CSS codes, and
\citet[Proposition~III.4(i)--(ii)]{kim26} give the binary cases
$(n, m) = (3, 2)$ and $n = 2m \geq 4$.
For $n = 2m \geq 4$, the full-length deduction in Remark~\ref{rem:fo_stack} with $j = 1$ gives
equality over every prime power.
Corollary~\ref{cor:fo_kim} classifies the feasible cases with
$d \geq 2$: the column bound is attained exactly when $d$ is odd and
$n \geq 2m$, or when $d = 2$ and $n \leq 2m$.

The remainder of the paper is organized as follows.
Section~\ref{sec:fo_prelim} introduces the stacked quantum memory model.
For each fixed ideal circuit and fault budget covered by
Lemma~\ref{lem:fault_bounds}, one recovery channel works for all input
states supported on the code and all trace-preserving channels whose
Kraus operators lie in the stated fault span.
Example~\ref{ex:gate_examples} illustrates distance loss under
Pauli-normalizer gates over $\mathbb{F}_4$.
Section~\ref{sec:fo_bounds} establishes the bounds and equality
criteria.
Both expansions in Theorem~\ref{thm1} (Section~\ref{sec:fo_exp})
preserve rank and transport the relevant trace pairing on the entire
label space.
Section~\ref{sec:fo_constr} uses the two expansions to construct
optimal checks, and Section~\ref{sec:fo_attain} determines the optimum
at fixed dimension and classifies column-bound attainment.
Appendix~\ref{app:universality} establishes approximate single-layer
universality of the $\mathbb{F}_q$-symplectic gates together with
$T_{\pi/4}^{(1)}$ (Proposition~\ref{prop:universality}); Lemma~\ref{lem:fault_bounds} does not cover this
additional gate.

\section{Stacked quantum memory and gates}\label{sec:fo_prelim}
In this section we fix the notation for Pauli labels and stabilizer codes on
$n$ layers of $m$ qudits, and we give a sufficient condition for recovery
from circuit faults (Lemma~\ref{lem:fault_bounds}).

Keep $q$ and $p$ as in Section~1.
Each of the $mn$ qudits has computational basis
$\{|y\rangle : y \in \mathbb{F}_q\}$.
Put $\zeta_p := \exp(2\pi i / p)$ and
$\chi(y) := \zeta_p^{\mathrm{Tr}_{\mathbb{F}_q/\mathbb{F}_p}(y)}$,
and define the single-qudit Pauli operators
\[
  X(a)|y\rangle := |y + a\rangle, \qquad
  Z(b)|y\rangle := \chi(by)|y\rangle \qquad (a, b, y \in \mathbb{F}_q).
\]
For a row vector $v = (x \mid z) \in \mathbb{F}_q^{2r}$, write
$P_r(v) := \bigotimes_{j=1}^r X(x_j) Z(z_j)$.
For an $n \times 2m$ label matrix
$A = (A_X \mid A_Z) \in \mathbb{F}_q^{n \times 2m}$, fix the
representative $mn$-qudit Pauli tensor
$P(A) := \bigotimes_{i=1}^n P_m(A_{i,*})$, where $A_{i,*}$ denotes the
$i$-th row of $A$ (giving the $r = m$ label on layer $i$).
We define the ambient $r$-qudit Pauli group with arbitrary unimodular
phases by
$\mathcal{P}_r := \{\lambda P_r(v) : |\lambda| = 1,\; v \in \mathbb{F}_q^{2r}\}$;
a general error operator on the $mn$-qudit space is a complex linear
combination of the canonical Pauli tensors $P(A)$
\citep[Corollary~4]{ketkar06}.

For $A = (A_X \mid A_Z), B = (B_X \mid B_Z) \in \mathbb{F}_q^{n \times 2m}$,
consider the alternating $\mathbb{F}_p$-bilinear form
\begin{equation}
  \langle A, B \rangle_t
  = \mathrm{Tr}_{\mathbb{F}_q/\mathbb{F}_p}[ \mathrm{Tr}_{\mathrm{mat}}[A_X B_Z^T - A_Z B_X^T]], \label{eq:mt}
\end{equation}
where $\mathrm{Tr}_{\mathrm{mat}}$ denotes the trace of square matrices.
Direct computation with $Z(b)X(a') = \chi(a'b) X(a')Z(b)$ shows that
$P(A) P(B) = \zeta_p^{-\langle A, B \rangle_t} P(B) P(A)$, so
\eqref{eq:mt} tests commutation of Pauli operators over any prime power
$q$ (the absolute trace $\mathrm{Tr}_{\mathbb{F}_q/\mathbb{F}_p}$ is
essential when $[\mathbb{F}_q : \mathbb{F}_p] > 1$).

For any $\mathbb{F}_p$-linear subspace $C \subseteq \mathbb{F}_q^{n \times 2m}$,
let $C^\perp$ denote its dual with respect to \eqref{eq:mt}.
If $C \subseteq C^\perp$, then the canonical Pauli operators
$\{P(A) : A \in C\}$ pairwise commute and have finite order, generating
one possible finite abelian lift in $\mathcal{P}_{mn}$.
More generally, we call any finite abelian subgroup
$\mathcal{S} \subset \mathcal{P}_{mn}$ whose Pauli-label image equals
$C$ a \emph{commuting check group} for $C$.
Adapting the character construction of \citet{ashikhmin00}, fix a
multiplicative character
$\chi_{\mathcal{S}} : \mathcal{S} \to \mathbb{C}^*$ (a group
homomorphism satisfying $\chi_{\mathcal{S}}(\omega I) = \omega$ for
every scalar operator $\omega I \in \mathcal{S}$; a common eigenvector
of the commuting unitaries in $\mathcal{S}$ yields such a character);
the associated
stabilizer coding space is the joint $\chi_{\mathcal{S}}$-eigenspace
\[
  Q := \{ |\psi\rangle : E|\psi\rangle = \chi_{\mathcal{S}}(E)|\psi\rangle
          \text{ for all } E \in \mathcal{S} \},
\]
which is fixed pointwise by the rephased operators
$\chi_{\mathcal{S}}(E)^{-1} E$ ($E \in \mathcal{S}$).
All labels in $C$ have equally many lifts to $\mathcal{S}$.
Thus a fraction $1/|C|$ of the terms in the character-average projector
$\Pi := |\mathcal{S}|^{-1} \sum_{E \in \mathcal{S}}
\overline{\chi_{\mathcal{S}}(E)} E$ onto $Q$ are scalar.
Each contributes trace $q^{mn}$ before averaging, and all other traces
vanish.
Hence $K := \mathrm{Tr}\,\Pi = q^{mn}/|C|$
(see also the stabilizer projector calculation in
\citep[proof of Theorem~13, p.~12]{ketkar06}).
In the notation of \citep{ketkar06}, $Q$ has parameters $((mn, K))_q$, also
denoted $[[mn, k]]_q$ when
$k = \log_q K = mn - \dim_{\mathbb{F}_p}(C)/[\mathbb{F}_q : \mathbb{F}_p]$
is an integer.
Whenever distance is discussed, we assume $K > 1$, equivalently
$C \subsetneq C^\perp$ ($C$ is not self-dual).

We define the $\mathbb{F}_q$-rank weight of a matrix $A$ of any size
over $\mathbb{F}_q$ by $w_R(A) := \mathrm{rank}_{\mathbb{F}_q}(A)$
(while for vectors in $\mathbb{F}_{q^a}^b$, $w_R$ was defined in
Section~1).
For any subset $S$ (of a space of matrices over $\mathbb{F}_q$ of fixed
dimensions, or of $\mathbb{F}_{q^a}^b$ for any $a, b \geq 1$) containing
at least one nonzero element, we define its minimum rank weight by
\begin{equation}
  d_R(S) := \min \{ w_R(z) : z \in S,\; z \neq 0 \}. \label{eq:dr}
\end{equation}
For any quantum code $Q \subseteq (\mathbb{C}^q)^{\otimes mn}$ of
dimension $K \geq 2$ with orthogonal projector $\Pi$, a label
$A \in \mathbb{F}_q^{n \times 2m}$ is \emph{detectable} by $Q$ if
$\Pi P(A) \Pi = c\,\Pi$ for some $c \in \mathbb{C}$ \citep{knill97}.
Because the operators $P(A)$ span all operators and $K \geq 2$, some
label is undetectable, and the \emph{minimum rank distance} $d(Q)$ is
the smallest rank of a label not detectable by $Q$.
For the stabilizer code $Q$ of an $\mathbb{F}_p$-linear check space
$C \subsetneq C^\perp$, if $A \in C$ then $P(A)$ acts on $Q$ as a
unimodular scalar; if $A \notin C^\perp$ then $P(A)$ maps $Q$ onto an
orthogonal joint eigenspace of $\mathcal{S}$ and $\Pi P(A) \Pi = 0$;
and if $A \in C^\perp \setminus C$ then $P(A)$ commutes with $\Pi$, so
$\Pi P(A) \Pi = P(A) \Pi \neq 0$, while $\mathrm{Tr}(\Pi P(A)) = 0$
since $\Pi$ is a linear combination of $P(B)$ ($B \in C$) and
$\mathrm{Tr}(P(B) P(A)) = 0$ for $B \neq -A$.
Hence $A$ is detectable by $Q$ if and only if
$A \notin C^\perp \setminus C$, and therefore
$d(Q) = d_R(C^\perp \setminus C)$ (if one instead starts from a
dual-containing space $D \supsetneq D^\perp$, the check space is
$D^\perp$ and the logical distance is $d_R(D \setminus D^\perp)$).

For two operators $S$ and $T$ on the same space we write $S \propto T$ if
$S = \lambda T$ for some $\lambda \in \mathbb{C}$ with $|\lambda| = 1$.
Recall that the full $r$-qudit Pauli normalizer is the normalizer of
$\mathcal{P}_r$ in the unitary group on $(\mathbb{C}^q)^{\otimes r}$,
consisting of all unitary operators $G$ satisfying
$G P_r(v) G^\dagger \propto P_r(\phi_G(v))$ for all
$v \in \mathbb{F}_q^{2r}$.
Because conjugation preserves Pauli multiplication modulo phases and
commutator phases, the induced label map
$\phi_G : \mathbb{F}_q^{2r} \to \mathbb{F}_q^{2r}$ is automatically an
$\mathbb{F}_p$-linear bijection preserving the trace-symplectic pairing
(for $r = m$ on a single layer, the $n = 1$ case of \eqref{eq:mt}).
We call a unitary gate $G$ on $r$ qudits an
\emph{$\mathbb{F}_q$-symplectic gate} if there exists
$S_G \in \mathrm{Sp}(2r, \mathbb{F}_q)$ such that
\[
  G P_r(v) G^\dagger \propto P_r(v S_G)
  \qquad \text{for all } v \in \mathbb{F}_q^{2r},
\]
where
$\mathrm{Sp}(2r, \mathbb{F}_q) := \{ S \in \mathbb{F}_q^{2r \times 2r} : S J_r S^T = J_r \}$
is the symplectic group and
$J_r := \bigl( \begin{smallmatrix} 0 & I_r \\ -I_r & 0 \end{smallmatrix} \bigr)$.
These are the matrices $S$ for which the map $v \mapsto vS$ preserves the
symplectic form $(v, w) \mapsto v J_r w^T$ on $\mathbb{F}_q^{2r}$.
The scalar in $\propto$ may depend on $v$.

We recall the notions on channels which we use in
Lemma~\ref{lem:fault_bounds}; see \citep[Section~8.2]{nielsen10} and
\citep{knill97}.
A \emph{state} is a positive semidefinite operator $\rho$ of trace one, and
$\rho$ is \emph{supported on} a code $Q$ with orthogonal projector $\Pi$ if
$\Pi \rho \Pi = \rho$.
A \emph{quantum channel} is a map
$\rho \mapsto \sum_i E_i \rho E_i^\dagger$,
where the finite family of \emph{Kraus operators} $E_i$ satisfies
$\sum_i E_i^\dagger E_i = I$.
This condition ensures that the map preserves trace.
In Lemma~\ref{lem:fault_bounds} we consider a circuit $U = U_s \cdots U_1$,
where the gate $U_1$ is applied first, and at most $t$ of its gates are
followed by a fault.
A fault after the gate $U_\ell$ is an arbitrary operator $F$ on the qudits of
the one or two cells on which $U_\ell$ acts, in all $n$ layers.
With faults $F_1, \ldots, F_\nu$ after the gates
$U_{\ell_1}, \ldots, U_{\ell_\nu}$, where $\ell_1 < \cdots < \ell_\nu$, the
circuit applies the operator $\mathcal{E}$ which is obtained from the
product $U_s \cdots U_1$ by replacing $U_{\ell_j}$ with $F_j U_{\ell_j}$
for $1 \leq j \leq \nu$.
The set $\mathcal{W}_t$ of Lemma~\ref{lem:fault_bounds} is the complex vector
space spanned by these operators $\mathcal{E}$ for $0 \leq \nu \leq t$; for
$\nu = 0$ we have $\mathcal{E} = U$.
For each fixed $U$ and $t$ satisfying the hypotheses of
Lemma~\ref{lem:fault_bounds}, a single \emph{recovery channel}
$\mathcal{R}$ restores $U \rho U^\dagger$ from the output of any
channel with Kraus operators in $\mathcal{W}_t$, for every input
state $\rho$ supported on $Q$.

For prime-power qudits with $[\mathbb{F}_q : \mathbb{F}_p] > 1$, the
sufficient bound on the number of faulty locations in terms of
$d_R(C^\perp \setminus C)$ depends on whether the ideal gates are
$\mathbb{F}_q$-symplectic or merely lie in the full Pauli normalizer.
The following lemma establishes sufficient conditions under both
conventions.

\begin{lemma}\label{lem:fault_bounds}
  Let $Q$ be a stabilizer code with commuting check group $\mathcal{S}$,
  character $\chi_{\mathcal{S}}$, additive check label space
  $C \subsetneq C^\perp$ in $\mathbb{F}_q^{n \times 2m}$, and minimum
  rank distance $d := d_R(C^\perp \setminus C)$.
  Consider an ideal circuit $U = U_s \cdots U_1$ composed of $1$- or
  $2$-cell gates applied identically across all $n$ layers, let
  $t \in \mathbb{Z}_{\geq 0}$, and let $\mathcal{W}_t$ denote the
  complex linear span of all faulty circuit operators $\mathcal{E}$
  obtained by inserting arbitrary operators $F_1, \ldots, F_\nu$
  ($0 \leq \nu \leq t$) immediately after $\nu$ ideal gates
  $U_{\ell_1}, \ldots, U_{\ell_\nu}$
  ($1 \leq \ell_1 < \cdots < \ell_\nu \leq s$), where each $F_j$ acts on
  the stacks selected by $U_{\ell_j}$ (so $U \in \mathcal{W}_t$ for
  $\nu = 0$).
  \begin{enumerate}
  \item Suppose every ideal gate $G$ on $r \in \{1, 2\}$ qudits per
    layer is an $\mathbb{F}_q$-symplectic gate.
    Then for every such ideal circuit $U$ (irrespective of $t$), the
    output code $UQ$ is the joint $\chi_U$-eigenspace of the commuting
    check group $U \mathcal{S} U^\dagger$ with
    character $\chi_U(U E U^\dagger) := \chi_{\mathcal{S}}(E)$.
    The conjugated checks $U \mathcal{S} U^\dagger$ have label space
    $C S_U$, where $S_U \in \mathrm{Sp}(2m, \mathbb{F}_q)$ is the
    symplectic matrix acting on each layer, and $UQ$ satisfies
    $d(UQ) = d(Q)$.
    Moreover, if $8t < d$, then the recovery conclusion below holds.
  \item Suppose instead that every ideal gate $G$ on $r \in \{1, 2\}$
    qudits per layer lies in the full $r$-qudit Pauli normalizer.
    If $8[\mathbb{F}_q : \mathbb{F}_p] t < d$, then the recovery
    conclusion below holds.
  \end{enumerate}
  For each fixed $U$ and $t$ satisfying the respective threshold above,
  there is a single trace-preserving recovery channel $\mathcal{R}$ such
  that for every trace-preserving channel with Kraus operators
  $E_i \in \mathcal{W}_t$ ($\sum_i E_i^\dagger E_i = I$) and every state
  $\rho$ supported on $Q$,
  \[
    \mathcal{R}\!\left(\sum_i E_i \rho E_i^\dagger\right)
    = U \rho U^\dagger.
  \]
  Equivalently, $\mathcal{R}$ corrects every trace-preserving error
  channel on the output code $UQ$ whose Kraus operators lie in
  $\mathcal{W}_t U^\dagger$.
\end{lemma}
\begin{proof}
  Set $V_i := U_i \cdots U_1$ for $1 \leq i \leq s$ (and $V_0 := I$).
  Put $c := 1$ in case~(1) and $c := [\mathbb{F}_q : \mathbb{F}_p]$ in
  case~(2).
  In case~(1) (resp.\ case~(2)), each ideal gate $U_i$---and hence each
  prefix $V_i$---induces an $\mathbb{F}_q$-linear (resp.\
  $\mathbb{F}_p$-linear) automorphism on every row of a label matrix in
  $\mathbb{F}_q^{n \times 2m}$ identically across all $n$ layers,
  preserving \eqref{eq:mt}.
  In case~(1), conjugating $\mathcal{S}$ by $U$ yields the check group
  $U \mathcal{S} U^\dagger$ with transported character
  $\chi_U(U E U^\dagger) = \chi_{\mathcal{S}}(E)$; the induced common
  right action $A \mapsto A S_U$ ($S_U \in \mathrm{Sp}(2m, \mathbb{F}_q)$)
  gives check label space $C S_U$, $(C S_U)^\perp = C^\perp S_U$, and
  hence $d(UQ) = d(Q)$ (as $S_U$ preserves $\mathbb{F}_q$-rank).

  Now let $\mathcal{E}$ be any faulty circuit operator with arbitrary
  operators $F_1, \ldots, F_\nu$ ($0 \leq \nu \leq t$) inserted
  immediately after $U_{\ell_1}, \ldots, U_{\ell_\nu}$
  ($1 \leq \ell_1 < \cdots < \ell_\nu \leq s$), each $F_j$ supported on
  the $r_j \in \{1, 2\}$ stacks of $U_{\ell_j}$.
  Cancelling consecutive prefixes gives
  \[
    U^\dagger \mathcal{E}
    = (V_{\ell_\nu}^\dagger F_\nu V_{\ell_\nu}) \cdots
      (V_{\ell_1}^\dagger F_1 V_{\ell_1}).
  \]
  Expanding each $F_j$ in the Pauli basis on its $r_j \leq 2$ stacks
  expresses $V_{\ell_j}^\dagger F_j V_{\ell_j}$ as a linear combination
  of pulled-back Pauli operators.
  Each Pauli term of $F_j$ has rows in the coordinate space of its
  $2 r_j$ label columns.
  Over the field of linearity in the relevant case, its dimension is
  $2 r_j c \leq 4c$.
  Pulling back a basis therefore gives at most $4c$ generators for the
  $\mathbb{F}_q$-span of the image; hence every pulled-back single-fault
  Pauli label has $\mathbb{F}_q$-rank at most $4c$.
  Multiplying across all $\nu \leq t$ faulty locations and using rank
  subadditivity expresses $U^\dagger \mathcal{E}$ as a linear
  combination of Pauli operators whose labels have $\mathbb{F}_q$-rank
  at most $4c\nu \leq 4ct$.
  For a Pauli history this is the input version of the output rank
  estimates in \citep[\S V, Lemma~2]{delfosse24stack},
  \citep[Theorem~1, p.~434]{nizuka26isita}, and
  \citep[Lemma~2, p.~176]{nizuka26sita} for the fields considered there,
  with scalar phases discarded as in Remark~\ref{rem:delfosse_conv} (cf.\
  \citep[Theorem~6, p.~178]{nizuka26sita} for a combined condition).
  Under the common $\mathbb{F}_q$-linear action the ranks agree; Pauli
  expansion handles arbitrary supported faults, and restricting scalars
  to $\mathbb{F}_p$ accounts for the extra factor $[\mathbb{F}_q : \mathbb{F}_p]$
  in case~(2).

  Now take any two Pauli terms $P(A)$ and $P(B)$ arising from the
  expansions of $U^\dagger \mathcal{E}_1$ and $U^\dagger \mathcal{E}_2$
  for any two (possibly different) faulty circuit operators
  $\mathcal{E}_1, \mathcal{E}_2$ with at most $t$ faults each.
  The cross label $B - A$ of $P(A)^\dagger P(B)$ has rank at most
  $8ct < d$, so $B - A \notin C^\perp \setminus C$ and
  $\Pi P(A)^\dagger P(B) \Pi$ is a scalar multiple of $\Pi$.
  By sesquilinearity,
  $\Pi E^\dagger E' \Pi = c_{E,E'} \Pi$ for all
  $E, E' \in \mathcal{W}_t$ (since
  $(U^\dagger E)^\dagger (U^\dagger E') = E^\dagger E'$).
  By the Knill--Laflamme criterion \citep{knill97} applied to a basis of $\mathcal{W}_t$ on $Q$, a
  single trace-preserving channel $\mathcal{R}_0$ recovers $\rho$ from
  every trace-preserving channel with Kraus operators in $\mathcal{W}_t$.
  Set $\mathcal{R}(X) := U \mathcal{R}_0(X) U^\dagger$.
  This gives the required output $U \rho U^\dagger$ for every state
  $\rho$ supported on $Q$.
\end{proof}

Example~\ref{ex:gate_examples} gives $\mathbb{F}_q$-symplectic gates and
shows that, over $\mathbb{F}_4$, applying the same Pauli-normalizer gate in
each layer can lower the minimum rank distance from $2$ to $1$.

\begin{example}\label{ex:gate_examples}
  Examples of $\mathbb{F}_q$-symplectic gates in every
  characteristic include the $\mathbb{F}_q$-Fourier gate
  $F|y\rangle := q^{-1/2} \sum_{w \in \mathbb{F}_q} \chi(yw)|w\rangle$,
  which sends $(a \mid b)$ to $(-b \mid a)$, and controlled addition
  $|y, w\rangle \mapsto |y, w + y\rangle$, which sends $(a, b \mid c, f)$
  to $(a, b + a \mid c - f, f)$.
  For the full Pauli normalizer when $[\mathbb{F}_q : \mathbb{F}_p] > 1$,
  the common row action may be only $\mathbb{F}_p$-linear, and the
  rank-invariance step of Lemma~\ref{lem:fault_bounds}(1) can indeed fail.
  Take $q = 4$, $\mathbb{F}_4 = \mathbb{F}_2(\alpha)$
  ($\alpha^2 + \alpha + 1 = 0$), $n = 3$, and $m = 2$, and order columns
  as $(X_1, X_2 \mid Z_1, Z_2)$.
  The one-qudit Pauli-normalizer gate $G|x\rangle = |x^2\rangle$ induces
  the local label map $(a \mid b) \mapsto (a^2 \mid b^2)$ (since
  $G^{-1} = G$ and
  $\mathrm{Tr}_{\mathbb{F}_4/\mathbb{F}_2}(b x^2) =
  \mathrm{Tr}_{\mathbb{F}_4/\mathbb{F}_2}(b^2 x)$).
  In the layer order of Section~\ref{sec:fo_prelim}, put
  $U = (G \otimes I_4)^{\otimes 3}$ (acting with $G$ on cell~$1$ in each
  layer) and let $g$ be its label action; note that $g$ is an involution
  ($g^2 = \mathrm{id}$).

  Writing $0, 1, 2, 3$ for the field elements $0, 1, \alpha, \alpha^2$
  in $A$, $B$, and the determinant table below, set
  \[
    A = \begin{pmatrix}
      0 & 3 & 0 & 0 \\
      2 & 3 & 3 & 1 \\
      2 & 0 & 2 & 0 \\
      0 & 2 & 0 & 3
    \end{pmatrix},
    \qquad
    B = \begin{pmatrix}
      0 & 2 & 3 & 2 \\
      0 & 1 & 0 & 3 \\
      0 & 3 & 0 & 0 \\
      2 & 2 & 1 & 0
    \end{pmatrix},
    \qquad
    C = \left\{
      \begin{pmatrix} x \\ xA \\ xB \end{pmatrix}
      : x \in \mathbb{F}_4^4
    \right\},
  \]
  let $Q$ be a stabilizer code with check space $C$, and put
  $J = \left(\begin{smallmatrix} 0 & I_2 \\ I_2 & 0 \end{smallmatrix}\right)$.
  Direct multiplication gives $J + A J A^T + B J B^T = 0$, so
  $C \subseteq C^\perp$.
  Moreover, $f(a, b, c) := \det(a I_4 + b A + c B)$ is nonzero on the
  normalized representatives of the $21$ projective points of
  $\mathbb{P}^2(\mathbb{F}_4)$: $f(1, 0, 0) = 1$,
  $(f(a, 1, 0))_{a=0}^3 = (3, 3, 3, 1)$, and
  $(f(a, b, 1))_{a,b=0}^3$ has rows
  $(2,1,1,2)$, $(3,1,2,2)$, $(1,2,3,3)$, and $(1,1,2,3)$.
  For $x \neq 0$, a dependence among $x, xA, xB$ would give
  $x(a I_4 + b A + c B) = 0$ for some nonzero triple, contrary to the
  table.
  Thus $d_R(C) = 3$.
  Since $|C| = 4^4 < 4^6$, we have $C \subsetneq C^\perp$ and equality
  holds in \eqref{eq:fo_mrd}, so Theorem~\ref{thm:fo_equality} gives
  $K = 16$ and $d(Q) = 2$.
  For the label
  \[
    D = \left(\begin{array}{cc|cc}
      1 & 1 & 0 & 0 \\
      \alpha^2 & \alpha & 0 & 0 \\
      0 & 0 & 0 & 0
    \end{array}\right)
    \overset{g}{\longmapsto}
    \left(\begin{array}{cc|cc}
      1 & 1 & 0 & 0 \\
      \alpha & \alpha & 0 & 0 \\
      0 & 0 & 0 & 0
    \end{array}\right),
  \]
  the row identity $J D_{1,*}^T + A J D_{2,*}^T = 0$ gives
  $D \in C^\perp$, and $w_R(D) = 2 < d_R(C)$ excludes $D \in C$.
  Since $g$ preserves~\eqref{eq:mt}, $g(D) \in g(C)^\perp \setminus g(C)$.
  Its two nonzero rows are proportional, so $d(UQ) = 1$.
  A gate in the full Pauli normalizer can therefore lower rank distance.
\end{example}
Notice that, under its gate and fault-count hypotheses,
Lemma~\ref{lem:fault_bounds} proves existence of recovery for any
additive check space $C \subsetneq C^\perp$ without requiring
$C$ itself to be $\mathbb{F}_q$-linear.
Therefore it is important to study additive rank-metric codes that are
self-orthogonal with respect to \eqref{eq:mt}.

\begin{remark}\label{rem:delfosse_conv}
  Section~V of \citet{delfosse24stack} defines the rank of a stacked
  error, while Section~VI defines minimum rank distance for its quantum
  Gabidulin codes and describes the transformed output code $Q' = UQ$.
  \citet{delfosse24stack} describe binary Pauli rank using the group
  generated by the layer operators and set aside a global phase near
  \citep[(6)]{delfosse24stack}.
  We discard the scalar phase of each layer Pauli and take $w_R(A)$ to
  be the $\mathbb{F}_q$-rank of the resulting label matrix (cf.\
  \citep[\S II-B, p.~434, (2)--(3)]{nizuka26isita} for $q = 2$).
  \Citet[full version, Remark~1, pp.~5--6]{nizuka26isita} point out the
  role of scalar phases; the following one-fault example quantifies the
  discrepancy.
  Under a literal reading retaining phases in the generated group, take
  $n = 5$, $m = 2$, and $q = 2$ (with $X = X(1)$, $Z = Z(1)$, and
  $Y = iXZ$).
  Suppose a two-cell gate is followed by a fault whose layer operators
  are $X \otimes I$, $Z \otimes I$, $I \otimes X$, $I \otimes Z$, and
  $Y \otimes I$.
  The first four labels span $\mathbb{F}_2^4$, so the binary label rank
  is~$4$.
  Since $(Z \otimes I)(X \otimes I)(Y \otimes I) = i I_4$, every label
  has four representatives in the generated group $H$; thus $|H| = 64$.
  All squares and commutators in $H$ lie in $\{\pm I_4\}$, so
  $H / \{\pm I_4\} \cong (\mathbb{Z}/2\mathbb{Z})^5$ needs five
  generators, and hence so does $H$, exceeding $4t = 4$ for $t = 1$,
  whereas quotienting by all scalar phases recovers dimension~$4$.
  Subject to this phase-quotient matrix convention,
  \eqref{eq:mt}--\eqref{eq:dr} and Lemma~\ref{lem:fault_bounds} express
  and extend the stacked-memory framework to arbitrary prime powers.
\end{remark}

\begin{example}\label{ex:hamming_vs_rank}
  A quantum rank-metric code can correct a low-rank error whose physical
  Hamming weight exceeds its uniform Hamming correction radius.
  Let $Q$ be a stabilizer code with the binary check space $C$
  constructed later in Theorem~\ref{thm3} for $q = 2$, $m = 3$, $n = 6$,
  $\ell = 2$, $s = 1$, and $\eta = 0$; here $Q$ has parameters
  $[[18, 6]]_2$, $d = d_R(C^\perp \setminus C) = 3$, and $d_R(C) = 5$.
  For any two Pauli labels $A, B$ of rank at most~$1$, their difference
  $B - A$ has rank at most~$2 < d = 3$ and is therefore detectable by
  $Q$, so by \citep{knill97} a single recovery channel simultaneously
  corrects the error space spanned by all Pauli representatives of label
  rank at most~$1$, including $X$ on every layer of one cell (a physical
  weight-$6$ error).
  For a specified cell there is also a recovery channel, chosen for that
  cell, which corrects all errors supported there (indeed, all pairwise
  label differences occupy at most two columns and thus have rank at
  most~$2$).
  However, any recovery correcting all errors on a specified cell must
  fail on some rank-one Pauli error on a second cell; hence arbitrary
  errors on one \emph{unknown} cell are not correctable (consistent with
  Lemma~\ref{lem:fault_bounds} at $d = 3$).
  Indeed, in the binary $6 \times 6$ label space we have
  $\dim_{\mathbb{F}_2} C = 12$ and $\dim_{\mathbb{F}_2} C^\perp = 24$.
  Let $V$ be the full label space supported on any three prescribed rows
  or any three prescribed columns.
  Then $\dim_{\mathbb{F}_2} V = 18$ and
  $\dim_{\mathbb{F}_2}(V \cap C^\perp) \geq 18 + 24 - 36 = 6$.
  Every nonzero member of $V \cap C^\perp$ has rank at most
  $3 < d_R(C) = 5$, hence lies in $C^\perp \setminus C$ and has rank
  exactly~$3$.
  For distinct cells $i, j$, take $V$ supported on $X_i, Z_i, X_j$.
  Write $0 \neq D \in V \cap C^\perp$ as $D = A + B$, with $A$
  supported on $X_i, Z_i$ and $B$ on $X_j$.
  Since $D$ has rank~$3$, the ranks of $A$ and $B$ must be $2$ and $1$;
  since $P(A)^\dagger P(B)$ has label $D$ and nonscalar compression on
  $Q$, no channel corrects both $P(A)$ and $P(B)$ by \citep{knill97}.

  To compare with the physical-site Hamming distance, define
  \[
    w_H(A) := \#\bigl\{(i, j) : ((A_X)_{ij}, (A_Z)_{ij}) \neq (0, 0)\bigr\},
    \qquad
    d_H := \min_{A \in C^\perp \setminus C} w_H(A).
  \]
  Next choose $V$ supported on three rows.
  Projection of $V \cap C^\perp$ onto any one of those rows is
  injective, since every nonzero word has rank~$3$.
  The intersection has dimension at least~$6$, so each projection is
  onto $\mathbb{F}_2^6$ and $|V \cap C^\perp| = 64$.
  At each of the $9$ sites in those rows, $48$ of the $64$ words are
  nonzero.
  The mean Hamming weight of the $63$ nonzero words is
  $9 \cdot 48 / 63 = 48/7 < 7$.
  Thus $d_H \leq 6$, and the uniform Hamming correction radius satisfies
  $\lfloor (d_H - 1)/2 \rfloor \leq 2$, so the weight-$6$ error
  lies well outside the uniform Hamming correction guarantee.
\end{example}

The gates in Lemma~\ref{lem:fault_bounds} belong to the Pauli normalizer.
In Appendix~\ref{app:universality} we show that the $\mathbb{F}_q$-symplectic
gates together with one more gate, which is not in the Pauli normalizer, are
approximately universal on one layer (Proposition~\ref{prop:universality}).
The proofs in Sections~\ref{sec:fo_bounds}--\ref{sec:fo_attain}
do not use this result.

\section{Rank-metric Singleton bounds and equality}\label{sec:fo_bounds}
In this section $m, n \geq 1$ are arbitrary.
We establish unified Singleton bounds for all quantum codes (stabilizer
or non-stabilizer) of dimension $K \geq 2$ on $n$ layers of $m$ cells,
deduce the additive CSS Singleton bound as a corollary, and characterize
the additive stabilizer and CSS check spaces that attain these bounds.

\subsection{Spaces of error labels of small rank}\label{sec:fo_sub1}
We first define the two families of spaces of error labels which we use.
For $A \in \mathbb{F}_q^{n \times 2m}$ let
$\mathrm{Col}(A) \subseteq \mathbb{F}_q^n$ be the space spanned by the
columns of $A$ and let $\mathrm{Row}(A) \subseteq \mathbb{F}_q^{2m}$ be
the space spanned by its rows.
Put
\[
  J := \begin{pmatrix} 0 & I_m \\ -I_m & 0 \end{pmatrix},
\]
so that \eqref{eq:mt} reads
$\langle A, B \rangle_t =
\mathrm{Tr}_{\mathbb{F}_q/\mathbb{F}_p}[\mathrm{Tr}_{\mathrm{mat}}(A J B^T)]$.
On $\mathbb{F}_q^n$ we use the standard column pairing
$a \cdot b = \sum_{i=1}^n a_i b_i$, and on $\mathbb{F}_q^{2m}$ the
symplectic form $(a, b) \mapsto a J b^T$ on row vectors.
We write $T^\perp$ and $W^\perp$ for the orthogonal spaces of subspaces
$T \subseteq \mathbb{F}_q^n$ and $W \subseteq \mathbb{F}_q^{2m}$ with
respect to these forms.
For such subspaces put
\[
  \mathcal{L}_1(T) := \{ A \in \mathbb{F}_q^{n \times 2m} :
     \mathrm{Col}(A) \subseteq T \}
  \quad \text{and} \quad
  \mathcal{L}_2(W) := \{ A \in \mathbb{F}_q^{n \times 2m} :
     \mathrm{Row}(A) \subseteq W \}.
\]
The space $\mathcal{L}_1(T)$ with $T$ spanned by $r$ standard unit
vectors consists of the labels supported within the chosen $r$ layers.
For $0 \leq r \leq m$, the space $\mathcal{L}_2(W)$ with $W$ spanned
by the first $r$ standard unit vectors of $\mathbb{F}_q^{2m}$ consists
of the labels of $X$ type supported within the first $r$ cells.
The next lemma gives the dimensions, rank bounds and orthogonal
complements of these two label spaces.

\begin{lemma}\label{lem:fo_L}
  Let $T \subseteq \mathbb{F}_q^n$ and $W \subseteq \mathbb{F}_q^{2m}$
  be subspaces.
  Then $\mathcal{L}_1(T)$ and $\mathcal{L}_2(W)$ are
  $\mathbb{F}_q$-linear,
  $\dim_{\mathbb{F}_q} \mathcal{L}_1(T) = 2m \dim T$ and
  $\dim_{\mathbb{F}_q} \mathcal{L}_2(W) = n \dim W$, every matrix of
  $\mathcal{L}_1(T)$ has rank at most $\dim T$, every matrix of
  $\mathcal{L}_2(W)$ has rank at most $\dim W$, and
  \[
    \mathcal{L}_1(T)^\perp = \mathcal{L}_1(T^\perp)
    \quad \text{and} \quad
    \mathcal{L}_2(W)^\perp = \mathcal{L}_2(W^\perp).
  \]
\end{lemma}
\begin{proof}
  The statements on the dimensions and on the ranks are clear.
  Let $A \in \mathcal{L}_2(W)$ and $B \in \mathcal{L}_2(W^\perp)$ with
  rows $a_i$ and $b_i$.
  Then $\mathrm{Tr}_{\mathrm{mat}}(A J B^T) = \sum_{i=1}^n a_i J b_i^T = 0$.
  Hence $\mathcal{L}_2(W^\perp) \subseteq \mathcal{L}_2(W)^\perp$, and
  both spaces have dimension $[\mathbb{F}_q : \mathbb{F}_p]\,n(2m - \dim W)$ over $\mathbb{F}_p$.
  Let $A \in \mathcal{L}_1(T)$ and $B \in \mathcal{L}_1(T^\perp)$.
  The columns of $B J^T$ are a signed permutation of the columns of $B$,
  and hence they are in $T^\perp$.
  Therefore $\mathrm{Tr}_{\mathrm{mat}}(A J B^T) =
  \mathrm{Tr}_{\mathrm{mat}}(A (B J^T)^T)$ is the sum of the products
  $a \cdot b$ of the columns $a$ of $A$ and the corresponding columns
  $b$ of $B J^T$, which is zero.
  Hence $\mathcal{L}_1(T^\perp) \subseteq \mathcal{L}_1(T)^\perp$, and
  both spaces have dimension $2[\mathbb{F}_q : \mathbb{F}_p]\,m(n - \dim T)$ over $\mathbb{F}_p$.
  This completes the proof.
\end{proof}

\subsection{The general bound and erasure comparisons}\label{sec:fo_general}
In this subsection we prove the Singleton bound
(Theorem~\ref{thm:fo_general}), and we compare it with the row, whole-cell
and mixed cell--row bounds (Corollary~\ref{cor:fo_compare}).
Let $\Pi$ project orthogonally onto a quantum code
$Q \subseteq (\mathbb{C}^q)^{\otimes mn}$ of arbitrary integer dimension
$K$ with $2 \leq K \leq q^{mn}$ ($K$ need not be a power of $p$), and
recall detectability and $d(Q)$ from Section~\ref{sec:fo_prelim}.
For a label $A \in \mathbb{F}_q^{n \times 2m}$, put
\[
  a(A) := \frac{|\mathrm{Tr}(\Pi P(A))|^2}{K^2}
  \quad \text{and} \quad
  b(A) := \frac{\mathrm{Tr}(\Pi P(A) \Pi P(A)^\dagger)}{K}.
\]
These are the normalized individual Pauli contributions to the quantum
weight enumerators of \citep{shor97,rains98}, grouped here by rank
weight rather than Hamming weight; for prime-power qudits, the
individual terms $a(A), b(A)$ and their pointwise symplectic Fourier
identity are developed in
\citep[Section~III, Definitions~1--2, (13), (15), and Theorem~3,
(18)--(19)]{lai26} (with the opposite pairing sign in
\citep[(2)]{lai26}).
We prove the subspace transform directly in Lemma~\ref{lem:fo_ab}(2).
For the stabilizer code $Q$ of an $\mathbb{F}_p$-linear check space
$C \subsetneq C^\perp$, the three cases established in
Section~\ref{sec:fo_prelim} give the indicator formulas (cf.\
\citep[\S VI-A, p.~10]{lai26})
\begin{equation}\label{eq:fo_ab_stab}
  a(A) = \begin{cases} 1 & \text{if } A \in C, \\
                       0 & \text{otherwise,} \end{cases}
  \qquad
  b(A) = \begin{cases} 1 & \text{if } A \in C^\perp, \\
                       0 & \text{otherwise.} \end{cases}
\end{equation}
Part~(3) of the next lemma is the key step in the proofs of
Theorems~\ref{thm:fo_general} and~\ref{thm:fo_rect}.

\begin{lemma}\label{lem:fo_ab}
  Let $Q$ be a quantum code of dimension $K \geq 2$.
  \begin{enumerate}
  \item We have $a(0) = b(0) = 1$ and $0 \leq a(A) \leq b(A)$ for
    every label $A$, and $a(A) = b(A)$ if and only if $A$ is
    detectable by $Q$.
  \item For every $\mathbb{F}_p$-linear subspace
    $\mathcal{L} \subseteq \mathbb{F}_q^{n \times 2m}$ we have
    \[
      \sum_{A \in \mathcal{L}} b(A)
      = \frac{K\,|\mathcal{L}|}{q^{mn}}
        \sum_{B \in \mathcal{L}^\perp} a(B).
    \]
  \item Let $\mathcal{L}, \mathcal{L}' \subseteq
    \mathbb{F}_q^{n \times 2m}$ be $\mathbb{F}_p$-linear subspaces with
    $\mathcal{L}' \subseteq \mathcal{L}^\perp$ such that every label
    of $\mathcal{L}$ and every label of $\mathcal{L}'$ is detectable
    by $Q$.
    Then
    \[
      K^2\,|\mathcal{L}|\,|\mathcal{L}'| \leq q^{2mn}.
    \]
    If equality holds, then $a(B) = 0$ for every
    $B \in \mathcal{L}^\perp \setminus \mathcal{L}'$.
  \end{enumerate}
\end{lemma}
\begin{proof}
  For operators $S, T$ on $(\mathbb{C}^q)^{\otimes mn}$ put
  $\langle S, T \rangle := \mathrm{Tr}(S^\dagger T)$.

  (1) As $P(0) = I$ and $\mathrm{Tr}(\Pi) = K$, we have
  $a(0) = b(0) = 1$.
  For any label $A$, putting $S := \Pi P(A) \Pi$ and
  $\|X\|_{\mathrm{HS}}^2 := \langle X, X \rangle$ gives
  $\langle S, S \rangle = K\,b(A)$, $\langle \Pi, S \rangle = \mathrm{Tr}(\Pi P(A))$,
  and
  \[
    K\bigl(b(A) - a(A)\bigr)
    = \left\|\Pi P(A)\Pi - \frac{\mathrm{Tr}(\Pi P(A))}{K}\,\Pi\right\|_{\mathrm{HS}}^2
    \geq 0,
  \]
  so $0 \leq a(A) \leq b(A)$, with $a(A) = b(A)$ precisely when
  $\Pi P(A) \Pi = (\mathrm{Tr}(\Pi P(A))/K)\,\Pi$, that is, if and only
  if $A$ is detectable.

  (2) The operators $P(B)$, $B \in \mathbb{F}_q^{n \times 2m}$, are
  unitary and $\langle P(B), P(B') \rangle = 0$ for $B \neq B'$, so
  that they form an orthogonal basis of the operator space
  \citep{ketkar06}, and
  \[
    \Pi = \frac{1}{q^{mn}} \sum_{B} \langle P(B), \Pi \rangle\,P(B).
  \]
  For labels $A, B$ we have
  $P(A) P(B) P(A)^\dagger = \zeta_p^{-\langle A, B \rangle_t} P(B)$.
  For a fixed $B$ the map
  $A \mapsto \zeta_p^{-\langle A, B \rangle_t}$ is a character of
  $\mathcal{L}$, which is trivial if and only if
  $B \in \mathcal{L}^\perp$.
  Hence
  \[
    \sum_{A \in \mathcal{L}} P(A) \Pi P(A)^\dagger
    = \frac{|\mathcal{L}|}{q^{mn}}
      \sum_{B \in \mathcal{L}^\perp} \langle P(B), \Pi \rangle\,P(B).
  \]
  We multiply by $\Pi$ and take the trace.
  As $\mathrm{Tr}(\Pi P(B)) \langle P(B), \Pi \rangle =
  |\mathrm{Tr}(\Pi P(B))|^2 = K^2 a(B)$, we get
  $K \sum_{A \in \mathcal{L}} b(A) = (|\mathcal{L}|/q^{mn})\,K^2
  \sum_{B \in \mathcal{L}^\perp} a(B)$.

  (3) By detectability, parts~(1)--(2), $\mathcal{L}' \subseteq \mathcal{L}^\perp$,
  and then the same argument with $\mathcal{L}$ and $\mathcal{L}'$
  exchanged,
  \[
    \sum_{A \in \mathcal{L}} a(A)
    = \frac{K\,|\mathcal{L}|}{q^{mn}} \sum_{B \in \mathcal{L}^\perp} a(B)
    \geq \frac{K\,|\mathcal{L}|}{q^{mn}} \sum_{B \in \mathcal{L}'} a(B)
    \geq \frac{K^2 |\mathcal{L}|\,|\mathcal{L}'|}{q^{2mn}}
      \sum_{A \in \mathcal{L}} a(A).
  \]
  Cancelling the sum, which is at least $a(0) = 1$, gives the
  inequality.
  At equality every discarded nonnegative term in the first inequality
  vanishes, so $a(B) = 0$ for every
  $B \in \mathcal{L}^\perp \setminus \mathcal{L}'$.
  This completes the proof.
\end{proof}

We now prove the Singleton bound for quantum rank-metric codes by
applying Lemma~\ref{lem:fo_ab}(3) to the label spaces of
Lemma~\ref{lem:fo_L}.

\begin{theorem}\label{thm:fo_general}
  Let $Q$ be a quantum code of dimension $K \geq 2$ on $n$ layers of
  $m$ cells with minimum rank distance $d = d(Q)$, and put
  $N := \min\{n, 2m\}$ and $L := \max\{n, 2m\}$.
  Then $2(d - 1) < N$ and
  \begin{equation}\label{eq:fo_bound}
    \log_q K \leq mn - (d - 1)\max\{n, 2m\}.
  \end{equation}
  If equality holds in \eqref{eq:fo_bound}, then
  $\mathrm{Tr}(\Pi P(A)) = 0$ for every label $A$ with
  $1 \leq w_R(A) \leq N - d + 1$, and $\Pi P(A) \Pi = 0$ for every
  label $A$ with $1 \leq w_R(A) \leq d - 1$.
\end{theorem}
\begin{proof}
  If $n \leq 2m$, put $V := \mathbb{F}_q^n$ and
  $\mathcal{L}(U) := \mathcal{L}_1(U)$ for a subspace $U \subseteq V$.
  If $n > 2m$, put $V := \mathbb{F}_q^{2m}$ and
  $\mathcal{L}(U) := \mathcal{L}_2(U)$.
  Then $\dim V = N$, and by Lemma~\ref{lem:fo_L} we have
  $|\mathcal{L}(U)| = q^{L \dim U}$, every label of $\mathcal{L}(U)$
  has rank at most $\dim U$, and
  $\mathcal{L}(U)^\perp = \mathcal{L}(U^\perp)$, where
  $\dim U^\perp = N - \dim U$.
  Moreover every label $A$ is in $\mathcal{L}(U)$ for a subspace $U$
  of dimension $w_R(A)$, namely for $U = \mathrm{Col}(A)$ if
  $n \leq 2m$ and for $U = \mathrm{Row}(A)$ if $n > 2m$.
  Note that $NL = 2mn$.

  Since $K \geq 2$, an undetectable label exists and has rank at most
  $N$, so $d - 1 < N$.
  For any subspaces $U, U' \subseteq V$ of dimension at most $d - 1$
  with $U' \subseteq U^\perp$, the labels of $\mathcal{L}(U)$ and of
  $\mathcal{L}(U')$ have rank less than $d$, hence they are detectable,
  and $\mathcal{L}(U') \subseteq \mathcal{L}(U)^\perp$.
  By Lemma~\ref{lem:fo_ab}(3),
  \begin{equation}\label{eq:fo_UU}
    2 \log_q K \leq 2mn - L(\dim U + \dim U').
  \end{equation}
  Choosing $U \subseteq V$ of dimension $d - 1$ and
  $U' \subseteq U^\perp$ of dimension $\min\{d - 1, N - d + 1\}$ in
  \eqref{eq:fo_UU} gives
  \[
    0 < 2 \log_q K \leq L\bigl(N - \min\{2(d - 1), N\}\bigr),
  \]
  which yields both $2(d - 1) < N$ and \eqref{eq:fo_bound}.

  Assume now that equality holds in \eqref{eq:fo_bound}.
  For any $(d - 1)$-dimensional subspace $U \subseteq V$ and every
  $(d - 1)$-dimensional subspace $U' \subseteq U^\perp$, equality holds
  in Lemma~\ref{lem:fo_ab}(3) for $(\mathcal{L}(U), \mathcal{L}(U'))$,
  forcing every $A \in \mathcal{L}(U)^\perp$ with $a(A) > 0$ to belong
  to $\mathcal{L}(U')$.
  Because $\dim U^\perp = N - d + 1 > d - 1$, the intersection of all
  $(d - 1)$-dimensional subspaces $U' \subseteq U^\perp$ is $\{0\}$
  (including for $d = 1$, where $U = U' = \{0\}$), so
  $\bigcap_{U'} \mathcal{L}(U') = \{0\}$ and hence $a(A) = 0$ for every
  nonzero $A \in \mathcal{L}(U)^\perp$.
  Now any label $A$ with $1 \leq w_R(A) \leq N - d + 1$ has its column
  space (if $n \leq 2m$) or row space (if $n > 2m$) $R \subseteq V$ of
  dimension at most $N - d + 1$, so $\dim R^\perp \geq d - 1$; choosing
  a $(d - 1)$-dimensional subspace $U \subseteq R^\perp$ gives
  $A \in \mathcal{L}(U)^\perp$ and therefore $a(A) = 0$.
  If $1 \leq w_R(A) \leq d - 1$, then $A$ is detectable, so that
  $\Pi P(A) \Pi = c\,\Pi$ with $c = \mathrm{Tr}(\Pi P(A))/K$, and
  $c = 0$, as $d - 1 \leq N - d + 1$.
  This completes the proof.
\end{proof}

Let $Q$ be a stabilizer code of dimension $K = q^{mn}/|C| > 1$ with
additive check space $C \subsetneq C^\perp$ and
$k = \log_q K = mn - \dim_{\mathbb{F}_p}(C)/[\mathbb{F}_q : \mathbb{F}_p] > 0$
(so $\log_p K \in \mathbb{Z}$, while $k$ need not be an integer).
For any $\mathbb{F}_p$-linear subspace
$\mathcal{L} \subseteq \mathbb{F}_q^{n \times 2m}$, put
\[
  \nu_C(\mathcal{L}) := \dim_{\mathbb{F}_p}(\mathcal{L} \cap C^\perp)
                      - \dim_{\mathbb{F}_p}(\mathcal{L} \cap C),
\]
which is the $\mathbb{F}_p$-dimension of the image of
$\mathcal{L} \cap C^\perp$ in $C^\perp / C$.
Enlarging $\mathcal{L}$ to an additive subspace
$\mathcal{L}' \supseteq \mathcal{L}$ adds at most
$\dim_{\mathbb{F}_p}(\mathcal{L}'/\mathcal{L})$ independent images in
$C^\perp / C$, giving the growth inequalities
\[
  0 \leq \nu_C(\mathcal{L}') - \nu_C(\mathcal{L})
    \leq \dim_{\mathbb{F}_p}(\mathcal{L}'/\mathcal{L}).
\]
By \eqref{eq:fo_ab_stab},
\[
  p^{\nu_C(\mathcal{L})}
  = \frac{\sum_{A \in \mathcal{L}} b(A)}{\sum_{A \in \mathcal{L}} a(A)}.
\]
Multiplying this formula by its counterpart for $\mathcal{L}^\perp$ and
applying Lemma~\ref{lem:fo_ab}(2) cancels the two positive sums in the
denominator, leaving
$K^2 |\mathcal{L}|\,|\mathcal{L}^\perp| / q^{2mn} = K^2$; taking
$\log_p$ yields the complementarity identity
$\nu_C(\mathcal{L}) + \nu_C(\mathcal{L}^\perp) = 2\log_p K$
(for regions of qubits, the cleaning dichotomy is
\citep[Lemma~1]{bravyi09} and the coordinate-region count is
\citep[Theorem~1, (71)]{yoshida10}; the general linear-algebra identity
over $\mathbb{F}_p$ with the trace form is
\citep[Theorem~3.15(b)]{kalachev22} with $\xi = C$ and
$\alpha = \mathcal{L}$ in their notation).
The images of $\mathcal{L} \cap C^\perp$ and
$\mathcal{L}^\perp \cap C^\perp$ in $C^\perp / C$ are mutual orthogonal
complements, since they are orthogonal and their dimensions sum to
$2\log_p K$.
Note that the first family $\mathcal{L}_1(T)$ includes support on whole
layers and the second family $\mathcal{L}_2(W)$ includes support on
whole cells, while both allow linear relations beyond physical support
constraints (for example, take $m = n = 2$: the space
$\mathcal{L}_1(\langle (1, 1) \rangle_{\mathbb{F}_q})$ imposes equal
rows, whereas the space of all labels supported at one fixed site has
$\mathbb{F}_q$-dimension~$2$ and belongs to neither family, since any
nonzero $\mathcal{L}_1(T)$ has $\mathbb{F}_q$-dimension at least~$4$ and
any nonzero $\mathcal{L}_2(W)$ allows a row in either layer);
Lemma~\ref{lem:fo_ab} applies to arbitrary additive subspaces, including
all three types.
In the orientation of Theorem~\ref{thm:fo_general}, choose
$U \subseteq \mathbb{F}_q^N$ of dimension $d - 1$ and
$U' \subseteq U^\perp$ of dimension $\min\{d - 1, N - d + 1\}$ as above.
Detectability gives $\nu_C(\mathcal{L}(U)) = \nu_C(\mathcal{L}(U')) = 0$;
complementarity and the growth inequality then immediately recover the
stabilizer bound via
\[
  0 < 2\log_p K = \nu_C(\mathcal{L}(U)^\perp)
  \leq [\mathbb{F}_q : \mathbb{F}_p]\,L \max\{N - 2(d - 1), 0\},
\]
giving $k \leq mn - (d - 1)\max\{n, 2m\}$.
When $k$ is nonintegral, the slack is at least
$1/[\mathbb{F}_q : \mathbb{F}_p]$ in \eqref{eq:fo_bound} for stabilizer
codes and in \eqref{eq:SingletonCSS_additive} for additive CSS codes,
since $\log_p K$ and both right-hand sides are integers.
We call a stabilizer code with $K > 1$ \emph{pure} in rank distance if
$C$ contains no nonzero matrix of rank below $d$,
equivalently $d_R(C^\perp) = d$; by \eqref{eq:fo_ab_stab}, the equality
clause of Theorem~\ref{thm:fo_general} implies that $C$ has no nonzero
matrix of rank at most $N - d + 1$ and $C^\perp$ has no nonzero matrix
of rank at most $d - 1$ (so every stabilizer code attaining
\eqref{eq:fo_bound} is pure).
We now return to arbitrary quantum codes.
At equality in \eqref{eq:fo_bound}, the next corollary gives the rank-$d$
coefficient of the difference of the two normalized quantum weight
enumerators.

\begin{corollary}\label{cor:fo_gcount}
  Let $Q$, $d$, $N$ and $L$ be as in Theorem~\ref{thm:fo_general}, and
  assume that equality holds in \eqref{eq:fo_bound}.
  Then the rank-$d$ coefficient of the difference of the two normalized
  quantum weight enumerators is
  \[
    \sum_{w_R(A) = d} \bigl( b(A) - a(A) \bigr)
    = \genfrac{[}{]}{0pt}{}{N}{d}_q (q^L - 1),
  \]
  where $\genfrac{[}{]}{0pt}{}{N}{d}_q$ denotes the Gaussian binomial
  coefficient counting $d$-dimensional subspaces of $\mathbb{F}_q^N$.
\end{corollary}
\begin{proof}
  We use the notation of the proof of Theorem~\ref{thm:fo_general}.
  Let $U \subseteq V$ be a subspace of dimension $d$.
  As $2(d - 1) < N$, we have $d \leq N - d + 1$ and
  $\dim U^\perp = N - d \leq N - d + 1$.
  By Theorem~\ref{thm:fo_general} we have $a(A) = 0$ for the nonzero
  labels of $\mathcal{L}(U)$ and of $\mathcal{L}(U^\perp)$, and
  $b(A) = a(A)$ for the labels of rank less than $d$.
  By Lemma~\ref{lem:fo_ab}(2),
  \[
    \sum_{A \in \mathcal{L}(U)} b(A)
    = \frac{K q^{Ld}}{q^{mn}} = q^{L},
  \]
  as $K = q^{mn - (d - 1)L}$.
  The rank-$d$ labels in $\mathcal{L}(U)$ are precisely those with
  $\mathrm{Col}(A) = U$ if $n \leq 2m$, and those with
  $\mathrm{Row}(A) = U$ if $n > 2m$.
  Hence the sum of $b(A) - a(A)$ over these labels is $q^L - 1$.
  Every label of rank $d$ is counted for exactly one subspace $U$ of
  dimension $d$ of $V$.
  This completes the proof.
\end{proof}

In particular, for a stabilizer code $Q$ with check space $C \subsetneq C^\perp$ attaining
\eqref{eq:fo_bound} with $d \geq 2$, \eqref{eq:fo_ab_stab} gives
$b(A) - a(A) = 1$ for $A \in C^\perp \setminus C$ and $0$ otherwise;
since $C$ has no nonzero matrix of rank at most $N - d + 1$ and
$N - d + 1 \geq d$ (as $2(d - 1) < N$), $C^\perp$ contains exactly
$\genfrac{[}{]}{0pt}{}{N}{d}_q (q^L - 1)$ matrices of rank $d$, and none
of them lies in $C$.
For the symmetric Hamming-weight analogues at quantum Singleton
equality, \citet[Theorem~9]{huber20} give the first Shor--Laflamme
enumerator, and the quantum MacWilliams identity gives the second
\citep[p.~3, footnote~1]{huber20} (see also
\citep[Theorems~5--6]{du23}); here rank replaces support size.
If $A$ repeats one nonzero row on all $n$ layers, then $w_R(A) = 1$ and
its Hamming weight after grouping by layers is $n$.
For $n \leq 2m$ and $d \geq 2$, equality in \eqref{eq:fo_bound} forces
$\mathrm{Tr}(\Pi P(A)) = 0$ by Theorem~\ref{thm:fo_general}, even though
$n > n - d + 1$.
The next example illustrates Theorem~\ref{thm:fo_general} for a code $Q$
which is not a stabilizer code.
It also illustrates Corollary~\ref{cor:fo_gcount} for a stabilizer code
$Q_1$ which contains $Q$ and attains equality in \eqref{eq:fo_bound}.

\begin{example}\label{ex:fo_K3}
  Let $q = 2$, $n = 3$ and $m = 2$.
  The stabilizer code $Q_1$ of \citep[Proposition~III.4(i)]{kim26} has
  dimension $4$ and minimum rank distance $2$, and equality holds in
  \eqref{eq:fo_bound}, as $mn - (d - 1)\max\{n, 2m\} = 6 - 4 = 2$.
  Let $Q \subseteq Q_1$ be a subspace of dimension $3$.
  The labels which are detectable by $Q_1$ are detectable by $Q$, so
  that $d(Q) \geq 2$, and $d(Q) = 2$ by
  Theorem~\ref{thm:fo_general}.
  The dimension of $Q$ is not a power of $2$, and $Q$ is not a
  stabilizer code.
  For $Q_1$ the sum of $b(A) - a(A)$ over the labels of rank $2$ is
  $105$, which is the number
  $\genfrac{[}{]}{0pt}{}{3}{2}_2 (2^4 - 1)$ of
  Corollary~\ref{cor:fo_gcount}.
\end{example}

For stabilizer codes encoding a positive integral number of logical
qudits, \citet[Proposition~III.2, (18)--(20)]{kim26} proved the row bound
$k \leq mn - 2m(d - 1)$ and the mixed cell--row erasure bound
\begin{equation}\label{eq:fo_kim19}
  k \leq \begin{cases}
    n(m - d + 1), & \text{$d$ odd}, \\
    (n - 2)(m - d + 2), & \text{$d$ even},
  \end{cases}
\end{equation}
and grouping layers or cells relates the row and whole-cell bounds to
the quantum Singleton bound \citep{knill97,rains99,grassl22} (specifically
\citep[(1) and Theorem~1]{grassl22}, with the ambient bound
$K \leq q^{mn}$ sufficient at grouped distance one).
In fact, Lemma~\ref{lem:fo_ab}(3) yields the general erasure pattern of
\citep[(20)]{kim26}---and hence all three bounds---for arbitrary
$K > 1$ in one step.
Choose disjoint row sets $R_1, R_2 \subseteq \{1, \ldots, n\}$ and
disjoint cell sets $B_1, B_2 \subseteq \{1, \ldots, m\}$ of sizes
$r_j, c_j$ with $r_j + 2c_j \leq d - 1$ ($j = 1, 2$), and put
$S_j := (R_j \times \{1, \ldots, m\}) \cup (\{1, \ldots, n\} \times B_j)$.
Every label supported on $S_j$ has rank at most $r_j + 2c_j \leq d - 1$
(separating the $r_j$ rows from the $2c_j$ columns).
Taking the full label spaces on $S_1$ and $S_2 \setminus S_1$ yields
mutually orthogonal detectable spaces whose total number of sites is
$|S_1 \cup S_2| = mn - (n - r_1 - r_2)(m - c_1 - c_2)$; since there are
$q^2$ labels per site, Lemma~\ref{lem:fo_ab}(3) gives
$K^2 q^{2|S_1 \cup S_2|} \leq q^{2mn}$, i.e.,
$k \leq (n - r_1 - r_2)(m - c_1 - c_2)$.
Setting $(r_j, c_j) = (d - 1, 0)$, $(0, \lfloor (d - 1)/2 \rfloor)$, and
$((d - 1) \bmod 2, \lfloor (d - 1)/2 \rfloor)$ (whose required disjoint
choices exist by Theorem~\ref{thm:fo_general}) gives the row bound
$mn - 2m(d - 1)$, the whole-cell bound
$n(m - 2\lfloor (d - 1)/2 \rfloor)$, and the mixed cell--row bound
\eqref{eq:fo_kim19}, respectively.
The mixed bound \eqref{eq:fo_kim19} improves on
$n(m - 2\lfloor (d - 1)/2 \rfloor)$ by $2(m - d + 2)$ for even $d$
(agreeing for odd $d$), yet for $n > 2m$ and even $d$ both remain
strictly weaker than \eqref{eq:fo_bound}, as the next corollary records.

\begin{corollary}\label{cor:fo_compare}
  Let $m, n \geq 1$ and $d \geq 2$ with
  $mn - \max\{n, 2m\}(d - 1) \geq 1$.
  Then the right side of \eqref{eq:fo_bound} is at most the row bound
  $mn - 2m(d - 1)$ and at most the mixed cell--row bound
  \eqref{eq:fo_kim19}, which in turn is at most the whole-cell bound
  $n(m - 2\lfloor (d - 1)/2 \rfloor)$.
  Equality with \eqref{eq:fo_bound} holds in the following cases:
  \begin{enumerate}
  \item The row bound $mn - 2m(d - 1)$ agrees with \eqref{eq:fo_bound}
    if and only if $n \leq 2m$.
  \item The whole-cell bound $n(m - 2\lfloor (d - 1)/2 \rfloor)$ agrees
    with \eqref{eq:fo_bound} if and only if $d$ is odd and $n \geq 2m$.
  \item The mixed cell--row bound \eqref{eq:fo_kim19} agrees with
    \eqref{eq:fo_bound} if and only if $d$ is odd and $n \geq 2m$, or
    $d = 2$ and $n \leq 2m$.
  \end{enumerate}
  In particular, the right side of \eqref{eq:fo_bound} is strictly
  smaller than both the row bound and \eqref{eq:fo_kim19} if and only if
  $n > 2m$ and $d$ is even.
\end{corollary}
\begin{proof}
  Since $mn - \max\{n, 2m\}(d - 1) \geq 1$, we have
  $2\lfloor (d - 1)/2 \rfloor \leq d - 1 < m$, so the whole-cell bound
  minus \eqref{eq:fo_kim19} equals $0$ for odd $d$ and
  $2(m - d + 2) > 0$ for even $d$.
  For any $R = r_1 + r_2$ and $S = c_1 + c_2$ with
  $r_j + 2c_j \leq d - 1$ for nonnegative integers $r_j, c_j$, we have
  \[
    mR + nS \leq \frac{\max\{n, 2m\}(R + 2S)}{2}
    \leq \max\{n, 2m\}(d - 1).
  \]
  Since $(n - R)(m - S) = mn - mR - nS + RS$, equality with the right
  side of \eqref{eq:fo_bound} requires $RS = 0$ and equality throughout.
  This occurs exactly for $R = 2(d - 1)$, $S = 0$ if $n \leq 2m$, and
  for $R = 0$, $S = d - 1$ if $n \geq 2m$ and $d$ is odd (since then
  each $2c_j = d - 1$).
  The mixed choice reduces to the second case for odd $d$, to the first
  for $d = 2$, and has $RS > 0$ otherwise.
  Conversely, each stated condition yields equality.
\end{proof}

Outside the range $mn - \max\{n, 2m\}(d - 1) \geq 1$ of the corollary,
Theorem~\ref{thm:fo_general} still excludes $K > 1$ at $n = 3$, $m = 1$,
and $d = 2$ (where both the row bound and \eqref{eq:fo_kim19} give
$k \leq 1$).

\subsection{Asymmetric bounds and the CSS dimension gap}\label{sec:fo_asym}
In this subsection we prove a bound in terms of the two sectors of a label
(Theorem~\ref{thm:fo_rect}), and we obtain the Singleton bound for additive
CSS codes (Corollary~\ref{thm:fo_css}).
Fix integers $a, b \geq 1$.
For any $\mathbb{F}_p$-linear subspace
$D \subseteq \mathbb{F}_q^{a \times b}$, put
$\langle U, V \rangle_{\mathrm{tr}} :=
\mathrm{Tr}_{\mathbb{F}_q/\mathbb{F}_p}(\mathrm{Tr}_{\mathrm{mat}}(U V^T))$,
and let $D^{\circ_{\mathrm{tr}}}$ denote the orthogonal complement of $D$
with respect to this nondegenerate symmetric $\mathbb{F}_p$-bilinear
form.
If $D$ is $\mathbb{F}_q$-linear, testing all $\mathbb{F}_q$-scalar
multiples shows that $V \in D^{\circ_{\mathrm{tr}}}$ exactly when
$\mathrm{Tr}_{\mathrm{mat}}(U V^T) = 0$ for every $U \in D$.
For an $\mathbb{F}_q$-linear subspace
$T \subseteq \mathbb{F}_q^{\min\{a, b\}}$, let
$S(T) \subseteq \mathbb{F}_q^{a \times b}$ consist of the matrices whose
columns lie in $T$ if $a \leq b$, and whose rows lie in $T$ if $a > b$.
Testing one column or row at a time gives
\[
  |S(T)| = q^{\max\{a, b\}\dim_{\mathbb{F}_q} T},
  \qquad
  S(T)^{\circ_{\mathrm{tr}}} = S(T^\perp)
\]
under the standard dot product on $\mathbb{F}_q^{\min\{a, b\}}$.
The next theorem is a bound for the codes which detect every label
$(A_X \mid A_Z)$ such that the ranks of $A_X$ and $A_Z$ are at most $u$
and at most $v$, respectively.

\begin{theorem}\label{thm:fo_rect}
  Let $Q$ be a quantum code of dimension $K \geq 2$ on $n$ layers of
  $m$ cells, and let $u, v \geq 0$ be integers such that every label
  $(A_X \mid A_Z)$ with $\mathrm{rank}_{\mathbb{F}_q}(A_X) \leq u$ and
  $\mathrm{rank}_{\mathbb{F}_q}(A_Z) \leq v$ is detectable by $Q$.
  Then $u + v < \min\{m, n\}$ and
  \[
    \log_q K \leq mn - \max\{m, n\}(u + v).
  \]
  Both conclusions also hold if the two ranks in the hypothesis are
  replaced by the respective numbers of nonzero rows for $n \leq m$, or
  nonzero columns for $n > m$.
\end{theorem}
\begin{proof}
  Use $S(\cdot)$ above with $(a, b) = (n, m)$.
  Choose subspaces $T, T' \subseteq \mathbb{F}_q^{\min\{m, n\}}$ with
  $T' \subseteq T^\perp$, $\dim T = \min\{u, m, n\}$, and
  $\dim T' = \min\{v, \min\{m, n\} - \dim T\}$.
  Then $\mathcal{L} := S(T) \times S(T')$ is detectable, satisfies
  $\mathcal{L} \subseteq \mathcal{L}^\perp$ by \eqref{eq:mt}, and has
  $|\mathcal{L}| = q^{\max\{m, n\} \min\{u + v, m, n\}}$.
  Applying Lemma~\ref{lem:fo_ab}(3) with $\mathcal{L}' = \mathcal{L}$
  gives
  \[
    0 < \log_q K \leq mn - \max\{m, n\} \min\{u + v, m, n\},
  \]
  which yields both $u + v < \min\{m, n\}$ and
  $\log_q K \leq mn - \max\{m, n\}(u + v)$.
  For grouped Hamming thresholds, group by layers if $n \leq m$ and by
  cells otherwise.
  Choose $T, T'$ of the respective dimensions above, spanned by disjoint
  subsets of the standard basis.
  Each label in $S(T) \times S(T')$ then has grouped $X, Z$ weights at
  most $u, v$, respectively.
  The proof applies unchanged, including to one binary symbol.
\end{proof}
\noindent For this grouping, use a basis and its trace-dual as in
Example~\ref{ex:fo_nonint}, using columns for cells; each nonzero
grouped symbol occupies one row or column in its sector, so each sector
rank is at most its grouped Hamming weight.
The hypothesis of Theorem~\ref{thm:fo_rect} therefore gives
detectability for grouped Hamming weights at most $u$ and $v$.
Choose an inclusion-maximal detectable grouped rectangle containing the
given one.
We interpret \citep[Definition~3]{hu20} in this sense.
The enlarged rectangle has $X$ and $Z$ distances equal to one plus its
corresponding thresholds, hence at least $u + 1$ and $v + 1$,
respectively.
Reference~\citep{hu20} lists the $Z$ distance first.
For $q^{\max\{m, n\}} > 2$, the bound stated in
\citep[Theorem~1]{hu20} therefore gives
\[
  \log_{q^{\max\{m, n\}}} K \leq \min\{m, n\} - u - v.
\]
Multiplying by $\max\{m, n\}$ gives the numerical bound of
Theorem~\ref{thm:fo_rect}.
For $n > 2m$, the choice $(u, v) = (0, d - 1)$ recovers
\eqref{eq:fo_bound}, including even distances.
Our direct proof above avoids the half-length restriction used for each
sector in \citep[Section~5.1]{hu20}.
There may be several incomparable maximal distance pairs.
For example, at $(n, m, d) = (7, 3, 2)$ and $K = q^{14}$ from
Theorem~\ref{thm:fo_allK}, group by the three cells.
Every label in either rectangle $(1, 0)$ or $(0, 1)$ has rank at most~$1$
and is hence detectable, while the grouped argument in the proof of
Theorem~\ref{thm:fo_rect} gives $14 \leq 21 - 7(u + v)$, hence
$u + v \leq 1$.
Thus $(2, 1)$ and $(1, 2)$ are incomparable maximal distance pairs in
$X, Z$ order (by contrast, the sector distances in
Corollary~\ref{thm:fo_css} require no choice of rectangle).

Specializing Theorem~\ref{thm:fo_rect} to additive CSS check spaces
yields the CSS Singleton bound for arbitrary $\mathbb{F}_p$-linear CSS
codes (extending \citep[Theorem~III.1, (11)]{kim26} from
$\mathbb{F}_q$-linear to $\mathbb{F}_p$-linear check spaces and
nonintegral $\log_q K$).

\begin{corollary}\label{thm:fo_css}
  Let $C_X, C_Z \subseteq \mathbb{F}_q^{n \times m}$ be
  $\mathbb{F}_p$-linear subspaces satisfying
  $C_X \subseteq C_Z^{\circ_{\mathrm{tr}}}$ and
  $K := q^{mn}/(|C_X|\,|C_Z|) > 1$, and put $C := C_X \times C_Z$.
  Set $d_X := d_R(C_Z^{\circ_{\mathrm{tr}}} \setminus C_X) \geq 1$ and
  $d_Z := d_R(C_X^{\circ_{\mathrm{tr}}} \setminus C_Z) \geq 1$.
  Then $C \subsetneq C^\perp$ with respect to \eqref{eq:mt},
  $d_{\mathrm{CSS}} := d_R(C^\perp \setminus C) = \min\{d_X, d_Z\}$,
  $d_X + d_Z \leq \min\{m, n\} + 1$, and
  \begin{equation}\label{eq:SingletonCSS_additive}
    \log_q K \leq mn - \max\{m, n\}(d_X + d_Z - 2).
  \end{equation}
\end{corollary}
\begin{proof}
  By \eqref{eq:mt} and symmetry of $\langle \cdot, \cdot \rangle_{\mathrm{tr}}$,
  $C = C_X \times C_Z \subseteq C_Z^{\circ_{\mathrm{tr}}} \times C_X^{\circ_{\mathrm{tr}}} = C^\perp$,
  and strictness follows from $K = q^{mn}/(|C_X|\,|C_Z|) > 1$.
  Moreover, since $K > 1$, we have
  $\log_p K = \dim_{\mathbb{F}_p}(C_Z^{\circ_{\mathrm{tr}}})
  - \dim_{\mathbb{F}_p}(C_X)
  = \dim_{\mathbb{F}_p}(C_X^{\circ_{\mathrm{tr}}})
  - \dim_{\mathbb{F}_p}(C_Z) > 0$,
  so $C_Z^{\circ_{\mathrm{tr}}} \setminus C_X$ and
  $C_X^{\circ_{\mathrm{tr}}} \setminus C_Z$ are nonempty and
  $d_X, d_Z \geq 1$ are well-defined.
  Every logical label $(A_X \mid A_Z) \in C^\perp \setminus C$ has
  either $A_X \in C_Z^{\circ_{\mathrm{tr}}} \setminus C_X$ (hence
  $\mathrm{rank}_{\mathbb{F}_q}(A_X) \geq d_X$) or
  $A_Z \in C_X^{\circ_{\mathrm{tr}}} \setminus C_Z$ (hence
  $\mathrm{rank}_{\mathbb{F}_q}(A_Z) \geq d_Z$).
  Consequently, every label with
  $\mathrm{rank}_{\mathbb{F}_q}(A_X) \leq d_X - 1$ and
  $\mathrm{rank}_{\mathbb{F}_q}(A_Z) \leq d_Z - 1$ lies outside
  $C^\perp \setminus C$ and is detectable.
  For every logical label $(A_X \mid A_Z) \in C^\perp \setminus C$, we
  also have
  $\mathrm{rank}_{\mathbb{F}_q}(A_X \mid A_Z) \geq
  \max\{\mathrm{rank}_{\mathbb{F}_q}(A_X), \mathrm{rank}_{\mathbb{F}_q}(A_Z)\}
  \geq \min\{d_X, d_Z\}$.
  Padding a minimizing sector with a zero block yields equality
  $d_{\mathrm{CSS}} = \min\{d_X, d_Z\}$, and applying
  Theorem~\ref{thm:fo_rect} with $u = d_X - 1$ and $v = d_Z - 1$ gives
  $d_X + d_Z - 2 < \min\{m, n\}$ and \eqref{eq:SingletonCSS_additive}.
\end{proof}

For CSS checks $C = C_X \times C_Z$, put $V := \mathbb{F}_q^{n \times m}$.
Since both intersections in $\nu_C$ split by sector, $\nu_C$ is additive
on products of $\mathbb{F}_p$-linear subspaces $A, B \subseteq V$.
Applying complementarity to $A \times \{0\}$, whose orthogonal is
$V \times A^{\circ_{\mathrm{tr}}}$, and using
$\nu_C(V \times \{0\}) = \log_p K$ gives
\[
  \nu_C(A \times \{0\}) + \nu_C(\{0\} \times A^{\circ_{\mathrm{tr}}})
  = \log_p K
\]
(cf.\ \citep[Proposition~4.2]{kalachev22} for the binary application
and \citep[Theorem~3.15(a)]{kalachev22} for the general result
with $(\xi, \eta, \alpha) = (C_X, C_Z, A)$ on $V$ under the
absolute-trace pairing), and the growth inequalities restrict directly
to either axis $A \times \{0\}$ or $\{0\} \times B$.

Let $Q$ attain \eqref{eq:fo_bound} at $d \geq 2$ (with
$k = mn - \max\{n, 2m\}(d - 1)$), and let $Q_{\mathrm{CSS}}$ be any
additive CSS code of Corollary~\ref{thm:fo_css} on the same layout with
$K_{\mathrm{CSS}} > 1$ (logarithmic dimension
$k_{\mathrm{CSS}} := \log_q K_{\mathrm{CSS}}$) and
$d_{\mathrm{CSS}} \geq d$.
For the CSS competitor, $d_X + d_Z - 2 \geq 2(d - 1)$ gives
$k_{\mathrm{CSS}} \leq mn - 2\max\{m, n\}(d - 1)$ by
\eqref{eq:SingletonCSS_additive}, so
\begin{equation}\label{eq:css_gap}
  k - k_{\mathrm{CSS}}
  \geq \bigl(2\max\{m, n\} - \max\{n, 2m\}\bigr)(d - 1)
  = \begin{cases}
      0, & n \leq m, \\
      2(n - m)(d - 1), & m < n \leq 2m, \\
      n(d - 1), & n > 2m.
    \end{cases}
\end{equation}
By Corollary~\ref{thm:fo_css} and \citep[Theorem~IV.2]{kim26} (with both
distance-offset parameters equal to $d - 1$), an additive CSS competitor
with $K_{\mathrm{CSS}} > 1$ and $d_{\mathrm{CSS}} \geq d$ exists
precisely when $2(d - 1) < \min\{m, n\}$, in which case the largest
additive CSS logarithmic dimension is $mn - 2\max\{m, n\}(d - 1)$ and
equality in \eqref{eq:css_gap} holds precisely for competitors of this
logarithmic dimension (for example,
$(n, m, d) = (4, 3, 2)$ gives $6 - 4 = 2$, whereas the penalty vanishes
when $n \leq m$ and $2(d - 1) < n$).
For $n > m$ and $d \geq 2$, the right-hand side of \eqref{eq:css_gap} is
positive; if a stabilizer code attaining \eqref{eq:fo_bound} split as an
additive CSS code, using that same code as its own competitor in
\eqref{eq:css_gap} would give $0 > 0$, so no such splitting is possible.

The next example gives additive check spaces of CSS type for which
$\log_q K$ can be nonintegral.

\begin{example}\label{ex:fo_nonint}
  Let $[\mathbb{F}_q : \mathbb{F}_p] > 1$ and $m = n = 3$.
  Let $z \in \mathbb{F}_{q^3} \setminus \mathbb{F}_q$ and
  $\alpha \in \mathbb{F}_q \setminus \{0, -1\}$, and put
  \[
    g := (1, z, z^2), \qquad
    h := (z^2, \alpha z, -1 - \alpha), \qquad
    x := (\alpha z, -z^2, 0).
  \]
  Fix an $\mathbb{F}_q$-basis of $\mathbb{F}_{q^3}$ and its trace-dual.
  For $u, v \in \mathbb{F}_{q^3}^3$, form
  $U, V \in \mathbb{F}_q^{3 \times 3}$ by expanding the entries of $u$
  and $v$ as rows in the basis and its trace-dual, respectively.
  Then $\langle U, V \rangle_{\mathrm{tr}} =
  \mathrm{Tr}_{\mathbb{F}_{q^3}/\mathbb{F}_p}(u \cdot v)$ with
  $u \cdot v = u_1 v_1 + u_2 v_2 + u_3 v_3$, and the rank of $U$ or
  $V$ equals the $\mathbb{F}_q$-rank weight of $u$ or $v$.
  Let $1 \leq j \leq 3[\mathbb{F}_q : \mathbb{F}_p]$, let
  $W \subseteq \mathbb{F}_{q^3}$ be an $\mathbb{F}_p$-linear subspace of
  dimension $3[\mathbb{F}_q : \mathbb{F}_p] - j$, and put
  \[
    C_X := \mathbb{F}_{q^3}\, g + W x, \qquad
    C_Z := \mathbb{F}_{q^3}\, h .
  \]
  We have $g \cdot h = x \cdot h = 0$, hence
  $C_X \subseteq C_Z^{\circ_{\mathrm{tr}}}$.
  The third entry of $g$ is nonzero and the third entry of $x$ is zero,
  so that $|C_X| = q^3 p^{3[\mathbb{F}_q : \mathbb{F}_p] - j}$ and
  $K = q^9/(|C_X|\,|C_Z|) = p^j$, that is,
  $\log_q K = j/[\mathbb{F}_q : \mathbb{F}_p]$ (which is nonintegral
  precisely when $[\mathbb{F}_q : \mathbb{F}_p] \nmid j$).

  A word of rank $1$ is $b v$ with
  $b \in \mathbb{F}_{q^3} \setminus \{0\}$ and
  $0 \neq v \in \mathbb{F}_q^3$.
  It is orthogonal to $\mathbb{F}_{q^3}\, g$ only if $v \cdot g = 0$,
  and to $\mathbb{F}_{q^3}\, h$ only if $v \cdot h = 0$.
  This is not possible, as the entries of $g$ are linearly independent
  over $\mathbb{F}_q$, and so are the entries of $h$.
  Hence $d_X \geq 2$ and $d_Z \geq 2$.
  By Corollary~\ref{thm:fo_css}, $d_X + d_Z \leq 4$; thus
  $d_X = d_Z = d = 2$.
  By Theorem~\ref{thm:fo_general} no check space on this layout with
  $K > 1$ has $d \geq 3$.
  For $q = 4$ and $W = \mathbb{F}_2$ we get $K = 32$ and
  $\log_q K = 5/2$, that is, five qubits are encoded in nine systems of
  dimension $4$.
\end{example}

\subsection{Equality for stabilizer and CSS codes}\label{sec:fo_sub4}
We now determine the check spaces for which equality holds in
\eqref{eq:fo_bound} and \eqref{eq:SingletonCSS_additive}.
We first recall additive codes of maximum rank distance.
Let $a, b \geq 1$.
An \emph{additive code} in $\mathbb{F}_q^{a \times b}$ is an
$\mathbb{F}_p$-linear subspace
$\mathcal{A} \subseteq \mathbb{F}_q^{a \times b}$.
In this discussion we take the minimum nonzero rank and define the MRD
property only for nonzero codes.
Let $1 \leq \delta \leq \min\{a, b\}$ be an integer.
If $\mathcal{A}$ is nonzero and every nonzero matrix of $\mathcal{A}$
has rank at least $\delta$, then
\begin{equation}\label{eq:fo_mrd}
  |\mathcal{A}| \leq q^{\max\{a, b\}(\min\{a, b\} - \delta + 1)},
\end{equation}
see \citep{delsarte78}; the same puncturing bound---deleting
$\delta - 1$ rows when $a \leq b$, or $\delta - 1$ columns when
$b \leq a$---applies to any subset
$\mathcal{A} \subseteq \mathbb{F}_q^{a \times b}$ whose distinct
elements satisfy $\mathrm{rank}_{\mathbb{F}_q}(A - B) \geq \delta$
(for an additive code, minimum nonzero rank equals minimum pairwise
rank distance).
If an additive code $\mathcal{A}$ attains equality in \eqref{eq:fo_mrd}
for $\delta = d_R(\mathcal{A})$, then $\mathcal{A}$ is called an
\emph{additive MRD code}.
For an additive $C \subseteq \mathbb{F}_q^{n \times 2m}$,
equation~\eqref{eq:mt} gives
$\langle A, B \rangle_t = \langle A, B J^T \rangle_{\mathrm{tr}}$.
Since $(J^T)^{-1} = J$, we obtain
\begin{equation}\label{eq:fo_J}
  C^\perp = \{ B J : B \in C^{\circ_{\mathrm{tr}}} \},
\end{equation}
where right multiplication by $J$ preserves the rank.
The following duality result for additive MRD codes with respect to the
absolute trace pairing is stated in
\citep[Sections~1.1, 1.5, Theorem~1]{sheekey16} (crediting
\citep[Theorem~5.5]{delsarte78}; see also
\citep{gabidulin85,ravagnani16} for the $\mathbb{F}_q$-linear case,
\citep{sheekey19} for the parameter
dependence of the rank distribution, and
\citep{gorla18} for the subspace-counting method).
We give a unified direct additive proof of duality, the minimum-rank
count, and the parameter dependence of the full rank distribution.

\begin{lemma}\label{lem:fo_dual}
  Let $\mathcal{A} \subseteq \mathbb{F}_q^{a \times b}$ be an additive
  MRD code with $d_R(\mathcal{A}) = \delta \geq 1$.
  \begin{enumerate}
  \item If $\delta \geq 2$, then $\mathcal{A}^{\circ_{\mathrm{tr}}}$ is
    an additive MRD code with
    $d_R(\mathcal{A}^{\circ_{\mathrm{tr}}}) = \min\{a, b\} - \delta + 2$.
  \item The number of matrices of rank $\delta$ in $\mathcal{A}$ is
    $\genfrac{[}{]}{0pt}{}{\min\{a, b\}}{\delta}_q (q^{\max\{a, b\}} - 1)$;
    more generally, for every $0 \leq j \leq \min\{a, b\}$, the number
    of matrices of rank $j$ in $\mathcal{A}$ depends only on
    $(q, a, b, \delta)$.
  \end{enumerate}
\end{lemma}
\begin{proof}
  Transpose if necessary to assume $a \leq b$, and use $S(\cdot)$ from
  Subsection~\ref{sec:fo_asym} on $\mathbb{F}_q^{a \times b}$.
  For every subspace $E \subseteq \mathbb{F}_q^a$ of dimension
  $\delta - 1$, every nonzero matrix of $S(E)$ has rank at most
  $\delta - 1 < \delta$, so $\mathcal{A} \cap S(E) = \{0\}$.
  Since $|\mathcal{A}|\,|S(E)| = q^{b(a - \delta + 1)} q^{b(\delta - 1)}
  = q^{ab}$, we obtain the direct-sum decomposition over $\mathbb{F}_p$:
  \[
    \mathbb{F}_q^{a \times b} = \mathcal{A} \oplus S(E).
  \]
  Taking trace orthogonals via $S(E)^{\circ_{\mathrm{tr}}} = S(E^\perp)$
  yields $\mathcal{A}^{\circ_{\mathrm{tr}}} \cap S(E^\perp) = \{0\}$.
  Every matrix in $\mathbb{F}_q^{a \times b}$ of rank at most
  $a - \delta + 1$ lies in $S(E^\perp)$ for some $(\delta - 1)$-dimensional
  $E$, so every nonzero matrix of $\mathcal{A}^{\circ_{\mathrm{tr}}}$
  has rank at least $a - \delta + 2$.
  For $\delta \geq 2$, $|\mathcal{A}^{\circ_{\mathrm{tr}}}| =
  q^{b(\delta - 1)} > 1$, so \eqref{eq:fo_mrd} forces
  $d_R(\mathcal{A}^{\circ_{\mathrm{tr}}}) = a - \delta + 2$ and
  $\mathcal{A}^{\circ_{\mathrm{tr}}}$ is MRD, proving~(1).

  For~(2), let $U \subseteq \mathbb{F}_q^a$ have dimension
  $j \in \{0, \ldots, a\}$.
  For $j < \delta$ the minimum rank gives $|\mathcal{A} \cap S(U)| = 1$;
  for $j \geq \delta$, choosing a $(\delta - 1)$-dimensional subspace
  $E \subseteq U$ and restricting the direct sum above to $S(U)$ yields
  $S(U) = (\mathcal{A} \cap S(U)) \oplus S(E)$, so
  $|\mathcal{A} \cap S(U)| = q^{b(j - \delta + 1)}$.
  By induction on $j$, the number of matrices in $\mathcal{A}$ with
  column space equal to $U$ is
  $N_j := q^{b \max\{j - \delta + 1, 0\}}
   - \sum_{h=0}^{j-1} \genfrac{[}{]}{0pt}{}{j}{h}_q N_h$,
  so the full count of rank-$j$ matrices in $\mathcal{A}$ is
  $\genfrac{[}{]}{0pt}{}{a}{j}_q N_j$, which depends only on
  $(q, a, b, \delta)$.
  In particular, $N_0 = 1$, $N_j = 0$ for $0 < j < \delta$, and
  $N_\delta = q^b - 1$, so multiplying by
  $\genfrac{[}{]}{0pt}{}{a}{\delta}_q$ gives the asserted rank-$\delta$
  count (including $\delta = 1$).
\end{proof}

We now characterize equality in \eqref{eq:fo_bound} for stabilizer codes
with nonzero check space.

\begin{theorem}\label{thm:fo_equality}
  Let $C \subsetneq C^\perp$ be a nonzero $\mathbb{F}_p$-linear subspace
  of $\mathbb{F}_q^{n \times 2m}$, let $d = d_R(C^\perp \setminus C)$,
  and let $N, L$ be as in Theorem~\ref{thm:fo_general}.
  Equality holds in \eqref{eq:fo_bound} if and only if $C$ is an additive
  MRD code.
  In that case the code is pure, $C^\perp$ is an additive MRD code, and
  \[
    d_R(C^\perp) = d = N - d_R(C) + 2 \geq 2,
    \qquad
    |C| = q^{L(d - 1)},
    \qquad
    k = mn - L(d - 1).
  \]
\end{theorem}
\begin{proof}
  Note that $NL = 2mn$.
  Assume first that equality holds in \eqref{eq:fo_bound}.
  If $d = 1$, equality would force $|C| = 1$, contradicting $C \neq \{0\}$;
  hence $d \geq 2$.
  By Theorem~\ref{thm:fo_general} and \eqref{eq:fo_ab_stab}, every
  nonzero matrix of $C^\perp$ has rank at least $d$ (so the code is
  pure) and every nonzero matrix of $C$ has rank at least $N - d + 2$.
  Since $|C| = q^{L(d - 1)}$ and $|C^\perp| = q^{L(N - d + 1)}$,
  applying \eqref{eq:fo_mrd} to both spaces shows directly that $C$ and
  $C^\perp$ are additive MRD codes with $d_R(C) = N - d + 2$ and
  $d_R(C^\perp) = d$.

  Conversely, suppose $C$ is an additive MRD code.
  Since $C \subsetneq C^\perp$, \eqref{eq:fo_mrd} gives
  \[
    |C| = q^{L(N - d_R(C) + 1)} < q^{LN/2},
    \qquad
    d_R(C) > N/2 + 1.
  \]
  By \eqref{eq:fo_J} and Lemma~\ref{lem:fo_dual}, $C^\perp$ is an
  additive MRD code with
  $2 \leq d_R(C^\perp) = N - d_R(C) + 2 < d_R(C)$.
  Hence its minimum-rank matrices lie outside $C$, giving
  $d = d_R(C^\perp)$ and $|C| = q^{L(d - 1)}$.
  This gives equality in \eqref{eq:fo_bound}.
\end{proof}

Self-orthogonal additive MRD check spaces attaining \eqref{eq:fo_bound}
by Theorem~\ref{thm:fo_equality} are constructed for $n \leq 2m$ in
Theorem~\ref{thm3} and for $n \geq 2m$ in Theorem~\ref{thm:fo_tall}.

We next determine the additive CSS check spaces attaining
\eqref{eq:SingletonCSS_additive}, extending
\citep[Theorem~IV.1(i)--(ii)]{kim26} from $\mathbb{F}_q$-linear to
$\mathbb{F}_p$-linear check spaces.
In the Hamming metric, a pure CSS code from two linear constituents is
asymmetric quantum MDS if and only if both constituents are MDS
\citep[Corollary~2.5(i)]{wang10}; for restrictions on double weight
distributions at equality see \citep[Theorem~7]{du23}.

\begin{theorem}\label{thm:fo_csseq}
  Under the hypotheses and notation ($K, d_X, d_Z$) of
  Corollary~\ref{thm:fo_css},
  \begin{equation}\label{eq:fo_csseq}
    \log_q K = mn - \max\{m, n\}(d_X + d_Z - 2)
  \end{equation}
  if and only if each of $C_X$ and $C_Z$ is zero or an additive MRD
  code.
  In this case
  \[
    |C_X| = q^{\max\{m, n\}(d_Z - 1)}, \qquad
    |C_Z| = q^{\max\{m, n\}(d_X - 1)},
  \]
  $d_R(C_Z^{\circ_{\mathrm{tr}}}) = d_X$ and
  $d_R(C_X^{\circ_{\mathrm{tr}}}) = d_Z$.
\end{theorem}
\begin{proof}
  Assume first that \eqref{eq:fo_csseq} holds.
  By Corollary~\ref{thm:fo_css}, $d_X + d_Z - 2 < \min\{m, n\}$.
  Fix any $(d_X - 1)$-dimensional subspace
  $T \subseteq \mathbb{F}_q^{\min\{m, n\}}$.
  For every $(d_Z - 1)$-dimensional subspace $T' \subseteq T^\perp$, with
  $S(\cdot)$ for $(a, b) = (n, m)$ from Subsection~\ref{sec:fo_asym}, put
  $\mathcal{L} := S(T) \times S(T')$; then
  $\mathcal{L}^\perp = S(T'^\perp) \times S(T^\perp)$, $\mathcal{L}$ is
  detectable by Corollary~\ref{thm:fo_css}, $\mathcal{L} \subseteq
  \mathcal{L}^\perp$ since $T' \subseteq T^\perp$, and
  $K|\mathcal{L}| = q^{mn}$ by \eqref{eq:fo_csseq}.
  Applying Lemma~\ref{lem:fo_ab}(3) with $\mathcal{L}' = \mathcal{L}$
  and \eqref{eq:fo_ab_stab} to $(0 \mid Z) \in C \cap \mathcal{L}^\perp$
  forces $C_Z \cap S(T^\perp) \subseteq S(T')$.
  Since $\dim T^\perp = \min\{m, n\} - d_X + 1 > d_Z - 1$, intersecting
  over all $(d_Z - 1)$-dimensional subspaces $T' \subseteq T^\perp$ gives
  $C_Z \cap S(T^\perp) = \{0\}$.
  Varying $T$ shows that every nonzero matrix of $C_Z$ has rank at least
  $\min\{m, n\} - d_X + 2$, giving
  $|C_Z| \leq q^{\max\{m, n\}(d_X - 1)}$ (trivially if $C_Z = \{0\}$,
  and by \eqref{eq:fo_mrd} otherwise).
  By symmetry between $C_X$ and $C_Z$, every nonzero matrix of $C_X$
  has rank at least $\min\{m, n\} - d_Z + 2$ and
  $|C_X| \leq q^{\max\{m, n\}(d_Z - 1)}$.
  Since $|C_X|\,|C_Z| = q^{mn - \log_q K} = q^{\max\{m, n\}(d_X + d_Z - 2)}$,
  equality holds in both bounds, so $C_Z$ is zero (if $d_X = 1$) or an
  additive MRD code with $d_R(C_Z) = \min\{m, n\} - d_X + 2$ (if
  $d_X \geq 2$), and analogously for $C_X$ and $d_Z$.

  Conversely, suppose each of $C_X$ and $C_Z$ is zero or an additive MRD
  code.
  Since $K > 1$, neither sector is the full space
  $\mathbb{F}_q^{n \times m}$ and $C_X \subsetneq C_Z^{\circ_{\mathrm{tr}}}$.
  By Lemma~\ref{lem:fo_dual}, $C_Z^{\circ_{\mathrm{tr}}}$ is an additive
  MRD code (or the full space if $C_Z = \{0\}$).
  If $C_X \neq \{0\}$, then strict inclusion and \eqref{eq:fo_mrd} give
  $d_R(C_Z^{\circ_{\mathrm{tr}}}) < d_R(C_X)$, so the minimum-rank
  nonzero matrices of $C_Z^{\circ_{\mathrm{tr}}}$ lie outside $C_X$; the
  same holds trivially if $C_X = \{0\}$.
  Hence
  \[
    d_X = d_R(C_Z^{\circ_{\mathrm{tr}}}),
    \qquad
    |C_Z| = q^{\max\{m, n\}(d_X - 1)}.
  \]
  Interchanging $X$ and $Z$ and multiplying the sizes gives
  \eqref{eq:fo_csseq} and all four asserted identities (and the same
  deduction applies after the forward implication).
\end{proof}

The last two identities in Theorem~\ref{thm:fo_csseq} give purity in
both sectors (cf.\ \citep[Corollary~IV.3]{kim26} for
$\mathbb{F}_q$-linear check spaces).
In Example~\ref{ex:fo_cssadd} the scalar field of $C_X$ is exactly
$\mathbb{F}_3$, while $C_Z$ is $\mathbb{F}_9$-linear (exchanging the
sectors reverses their roles).

\begin{example}\label{ex:fo_cssadd}
  Take $q = 9$ and $m = n = 3$.
  As in Example~\ref{ex:fo_nonint}, expand the entries of $X$ words as
  rows in a fixed $\mathbb{F}_9$-basis of $\mathbb{F}_{9^3}$ and those
  of $Z$ words in its trace-dual.
  We compute the scalar field of $C_X$ in vector coordinates.
  Let $z \in \mathbb{F}_{9^3} \setminus \mathbb{F}_9$ (then
  $[\mathbb{F}_9(z) : \mathbb{F}_9] = 3$, so $1, z, z^2$ are
  $\mathbb{F}_9$-linearly independent).
  By surjectivity of the norm \citep[Theorem~2.28]{lidl97}, choose
  $\eta \in \mathbb{F}_{9^3}$ whose norm
  $N_{\mathbb{F}_{9^3}/\mathbb{F}_9}(\eta)$ is a nonsquare in
  $\mathbb{F}_9$ (equivalently,
  $N_{\mathbb{F}_{9^3}/\mathbb{F}_3}(\eta) = -1 \neq 1$).
  Put $g := (1, z, z^2)$, $g' := (1, z^9, z^{18})$,
  \[
    C_X := \{ a g + \eta a^3 g' : a \in \mathbb{F}_{9^3} \}
    \quad \text{and} \quad
    C_Z := \{ v \in \mathbb{F}_{9^3}^3 : g \cdot v = g' \cdot v = 0 \}.
  \]
  For $s = 1$, we have $G_2(g) = \mathbb{F}_{9^3} g + \mathbb{F}_{9^3} g'$
  in the notation of Subsection~\ref{subsec:fo_agtg}, so
  Lemma~\ref{lem:agtg_mrd} in the untwisted case gives $|G_2(g)| = 9^6$
  and $d_R(G_2(g)) = 2$.
  Likewise, $C_X = \mathcal{A}_{1, 1, 3}^{(3)}(\eta, 1, g)$ is the
  additive generalized twisted Gabidulin code of \citet{otal17}
  ($q_0 = 3$, $u = 2$, $t = b = 3$, $\ell = s = h = 1$, $\vec{P} = g$).
  By Lemma~\ref{lem:agtg_mrd}, since $\gcd(h, tu) = \gcd(1, 6) = 1$,
  $C_X$ is $\mathbb{F}_3$-linear of size $9^3$ with $d_R(C_X) = 3$ and
  exact scalar field $\mathbb{F}_3$ (so $C_X$ is not
  $\mathbb{F}_9$-linear).
  Testing all $\mathbb{F}_{9^3}$-multiples of $g$ and $g'$ under trace
  duality gives $C_Z = G_2(g)^{\circ_{\mathrm{tr}}}$, so
  Lemma~\ref{lem:fo_dual} shows that
  $C_Z$ is an additive MRD code of size $9^3$ and $d_R(C_Z) = 3$.
  Since $C_X \subseteq G_2(g) = C_Z^{\circ_{\mathrm{tr}}}$ and $K = 9^3$,
  Theorem~\ref{thm:fo_csseq} gives equality in Corollary~\ref{thm:fo_css}
  with $d_X = d_Z = 2$ and $\log_q K = 3 = 9 - 3 \cdot 2$.
\end{example}

\section{Scaled-trace expansions and Gabidulin codes}\label{sec:fo_exp}
In this section we prepare the tools for the constructions of
Section~\ref{sec:fo_constr}.
We first give two rank-preserving expansions of vectors over an extension
field into matrices over $\mathbb{F}_q$ (Theorem~\ref{thm1}).
Then we recall the additive generalized twisted Gabidulin codes and their MRD
property (Lemma~\ref{lem:agtg_mrd}).

\subsection{One coordinate rule for row and column expansions}
We first establish the existence of scaled trace-orthogonal bases with
prescribed signs over every finite extension $\mathbb{F}_{q^t}/\mathbb{F}_q$.
For an extension degree $t$, \citet[Theorem~3.8, p.~14049]{zhao21}
established a nonsingular diagonal Moore product $V V^T$ for odd $q$ and
even $t$ (see also \citep[Definition~2]{jerkovits21} for weak
self-orthogonal bases).
For $t = 2m$, \citep[Lemma~2.5]{ho26} gives the equivalent scaled-trace
formulation $V^T \Lambda V = I_t$ (the $G = I_t$ case of
Lemma~\ref{lem:scaled_basis} below).
We use the $G = I_t$ case here to build two rank-preserving expansions
from one coordinate rule, and the signed case in
Section~\ref{sec:fo_constr} to construct evaluation points yielding
Hermitian self-orthogonal codes for $n < 2m$.

\begin{lemma}\label{lem:scaled_basis}
  Let $q$ be a prime power, let $t \geq 1$, and let
  $G = \mathrm{diag}(d_1, \ldots, d_t)$ be a diagonal matrix with
  entries $d_i \in \{1, -1\} \subseteq \mathbb{F}_q^*$.
  Then there exist $\gamma \in \mathbb{F}_{q^t}^*$ and an ordered
  $\mathbb{F}_q$-basis $\beta = (\beta_1, \ldots, \beta_t)$ of
  $\mathbb{F}_{q^t}$ such that
  $\mathrm{Tr}_{\mathbb{F}_{q^t}/\mathbb{F}_q}(\gamma \beta_i \beta_j)
  = d_i \delta_{i,j}$ for all $1 \leq i, j \leq t$.
  Moreover, for any generator $\sigma$ of
  $\mathrm{Gal}(\mathbb{F}_{q^t}/\mathbb{F}_q)$, setting
  $V := (\sigma^a(\beta_i))_{0 \leq a < t,\, 1 \leq i \leq t}$ and
  $\Lambda := \mathrm{diag}(\sigma^a(\gamma))_{0 \leq a < t}$, we have
  $V^T \Lambda V = G$, $V$ is invertible, and $V G V^T = \Lambda^{-1}$.
\end{lemma}
\begin{proof}
  For $\gamma \in \mathbb{F}_{q^t}^*$, the form
  $B_\gamma(x, y) := \mathrm{Tr}_{\mathbb{F}_{q^t}/\mathbb{F}_q}(\gamma xy)$
  is symmetric and nondegenerate \citep[Theorem~2.24]{lidl97}.
  If $q$ is even, then $G = I_t$ and $\mathbb{F}_{q^t}/\mathbb{F}_q$
  admits an ordinary trace-self-dual basis ($\gamma = 1$) by
  \citep[Theorem~1]{jungnickel90} (cf.\ \citep{seroussi80}).
  If $q$ is odd, there are exactly two congruence classes of
  nondegenerate symmetric $\mathbb{F}_q$-bilinear forms of dimension $t$,
  distinguished by the determinant modulo squares
  \citep[Lemma~1]{jungnickel90}.
  In any fixed $\mathbb{F}_q$-basis, writing the trace as the sum over
  $\sigma^a$ ($0 \leq a < t$) gives $[B_\gamma] = V^T \Lambda V$ and
  $[B_1] = V^T V$, so
  $\det B_\gamma / \det B_1 = \det \Lambda
  = N_{\mathbb{F}_{q^t}/\mathbb{F}_q}(\gamma)$.
  By surjectivity of the norm \citep[Theorem~2.28]{lidl97}, we may
  choose $\gamma \in \mathbb{F}_{q^t}^*$ so that $\det B_\gamma$
  matches the square class of $\det G$, yielding a basis $\beta$ with
  Gram matrix $G = V^T \Lambda V$.
  Since $G$ and $\Lambda$ are invertible with $G^2 = I_t$, it follows
  immediately that $V$ is invertible and $V G V^T = \Lambda^{-1}$.
\end{proof}

For any extension $\mathbb{F}_{q^t}/\mathbb{F}_q$ ($t \geq 1$),
Lemma~\ref{lem:scaled_basis} with $G = I_t$ yields $\gamma \in \mathbb{F}_{q^t}^*$
and an ordered $\mathbb{F}_q$-basis $\beta = (\beta_1, \ldots, \beta_t)$
of $\mathbb{F}_{q^t}$ satisfying
\begin{equation}\label{eq:scaled_orth}
  \mathrm{Tr}_{\mathbb{F}_{q^t}/\mathbb{F}_q}(\gamma \beta_i \beta_j)
  = \delta_{i,j} \qquad (1 \leq i, j \leq t).
\end{equation}
For $a \in \mathbb{F}_{q^t}$, write $[a]_\beta \in \mathbb{F}_q^t$ for
its column coordinate vector in $\beta$, and for a tuple
$x = (x_1, \ldots, x_b) \in \mathbb{F}_{q^t}^b$, write
$[x]_\beta := ([x_1]_\beta \cdots [x_b]_\beta) \in \mathbb{F}_q^{t \times b}$.
Expanding field elements in $\beta$ and applying \eqref{eq:scaled_orth}
gives
\begin{equation}\label{eq:coord_dot}
  ([x]_\beta)_{i,j}
  = \mathrm{Tr}_{\mathbb{F}_{q^t}/\mathbb{F}_q}(\gamma \beta_i x_j),
  \qquad
  [a]_\beta^T [a']_\beta
  = \mathrm{Tr}_{\mathbb{F}_{q^t}/\mathbb{F}_q}(\gamma a a')
  \qquad (a, a' \in \mathbb{F}_{q^t}).
\end{equation}
For $x, z' \in \mathbb{F}_{q^t}^b$, summing the second identity of
\eqref{eq:coord_dot} with $a = x_j, a' = z'_j$ over $j = 1, \ldots, b$
gives
\[
  \mathrm{Tr}_{\mathrm{mat}}([x]_\beta^T [z']_\beta)
  = \mathrm{Tr}_{\mathrm{mat}}([x]_\beta [z']_\beta^T)
  = \mathrm{Tr}_{\mathbb{F}_{q^t}/\mathbb{F}_q}\!\left(
    \gamma \sum_{j=1}^b x_j z'_j
  \right),
\]
since both matrix traces sum the same entrywise products.

We now set up the two vector pairings that will be carried to the matrix
pairing \eqref{eq:mt} by the same coordinate rule \eqref{eq:coord_dot}:
\begin{enumerate}
\item \emph{Row-oriented space $\mathbb{F}_{q^{2m}}^n$.}
  Write $\bar{a} := a^{q^m}$ for $a \in \mathbb{F}_{q^{2m}}$, and let
  $(\theta, \bar{\theta})$ be a normal basis of
  $\mathbb{F}_{q^{2m}}/\mathbb{F}_{q^m}$ (as in
  \citep[(6) and Lemma~14]{ketkar06} with base field
  $\mathbb{F}_{q^m}$).
  Linear independence over $\mathbb{F}_{q^m}$ rules out
  $\bar{\theta} = \pm \theta$, so $\theta^2 - \bar{\theta}^2 \neq 0$.
  For $c = (c_1, \ldots, c_n), c' = (c'_1, \ldots, c'_n) \in \mathbb{F}_{q^{2m}}^n$,
  write $\langle c, c' \rangle_H := \sum_{i=1}^n c_i \bar{c}'_i$ for the
  Hermitian inner product.
  Since conjugation negates both numerator and denominator of
  $(\langle c, c' \rangle_H - \langle c', c \rangle_H) / (\theta^2 - \bar{\theta}^2)$,
  this quotient lies in $\mathbb{F}_{q^m}$, and we define the
  trace-alternating form on $\mathbb{F}_{q^{2m}}^n$ by
  \begin{equation}\label{eq:vt}
    \langle c, c' \rangle_t
    := \mathrm{Tr}_{\mathbb{F}_{q^m}/\mathbb{F}_p}\!\left[
      \frac{\langle c, c' \rangle_H - \langle c', c \rangle_H}{\theta^2 - \bar{\theta}^2}
    \right]
    = \mathrm{Tr}_{\mathbb{F}_{q^{2m}}/\mathbb{F}_p}\!\left[
      \frac{\langle c, c' \rangle_H}{\theta^2 - \bar{\theta}^2}
    \right],
  \end{equation}
  where the second equality follows from trace transitivity because
  $\overline{\langle c, c' \rangle_H / (\theta^2 - \bar{\theta}^2)}
  = -\langle c', c \rangle_H / (\theta^2 - \bar{\theta}^2)$.
  Up to an overall sign, this is the trace-alternating form of
  \citep{ketkar06} (which uses the denominator
  $\bar{\theta}^2 - \theta^2$ for the same basis order; negation
  preserves orthogonality, and the sign in \eqref{eq:vt} matches
  \eqref{eq:mt} with a positive sign in Theorem~\ref{thm1}).
  For an $\mathbb{F}_p$-linear code $D \subseteq \mathbb{F}_{q^{2m}}^n$,
  denote by $D^\perp$ its dual with respect to \eqref{eq:vt}, and for an
  $\mathbb{F}_{q^{2m}}$-linear code $D$, denote by $D^{\perp_H}$ its
  Hermitian dual.
\item \emph{Column-oriented space $\mathbb{F}_{q^n}^{2m}$.}
  For $u = (x \mid z), u' = (x' \mid z') \in \mathbb{F}_{q^n}^{2m}$ with
  $x, z, x', z' \in \mathbb{F}_{q^n}^m$, define the symplectic form
  \begin{equation}\label{eq:symp_vec}
    \langle (x \mid z), (x' \mid z') \rangle_s
    := \sum_{j=1}^m (x_j z'_j - z_j x'_j).
  \end{equation}
  For a fixed scale $\gamma \in \mathbb{F}_{q^n}^*$, we use the
  trace-symplectic pairing
  $(u, u') \mapsto \mathrm{Tr}_{\mathbb{F}_{q^n}/\mathbb{F}_p}(\gamma \langle u, u' \rangle_s)$.
  For an $\mathbb{F}_p$-linear code $D \subseteq \mathbb{F}_{q^n}^{2m}$,
  denote by $D^\perp$ its dual with respect to this trace-symplectic
  pairing, and for an
  $\mathbb{F}_{q^n}$-linear code $D$, denote by $D^{\perp_s}$ its dual
  with respect to \eqref{eq:symp_vec}.
\end{enumerate}

The next theorem gives two rank-preserving expansions from the common
coordinate rule \eqref{eq:coord_dot}, both defined for every
$m, n \geq 1$.
For vectors, an unsubscripted $\perp$ refers to \eqref{eq:vt} in
part~(1) and Subsection~\ref{subsec:fo_wide}, and to
$\mathrm{Tr}_{\mathbb{F}_{q^n}/\mathbb{F}_p}(\gamma \langle \cdot, \cdot \rangle_s)$
in part~(2) and Subsection~\ref{subsec:fo_tall}.
Matrix check spaces use \eqref{eq:mt}.
The pairing subscripts $t, s$ indicate trace and symplectic forms,
independently of the extension degree $t$ and the step $s$ used below.
These conventions apply also when $n = 2m$.

\begin{theorem}\label{thm1}
  Let $q$ be a power of a prime $p$, and let $m, n \geq 1$.
  \begin{enumerate}
  \item \emph{(Row expansion, $t = m$.)}
    Let $\gamma \in \mathbb{F}_{q^m}^*$ and
    $\beta = (\beta_1, \ldots, \beta_m)$ satisfy \eqref{eq:scaled_orth}
    for $\mathbb{F}_{q^m}/\mathbb{F}_q$.
    Every $c \in \mathbb{F}_{q^{2m}}^n$ decomposes uniquely as
    $c = \theta x + \bar{\theta}\gamma z$ with
    $x, z \in \mathbb{F}_{q^m}^n$.
    Define
    \begin{equation}\label{eq:M}
      \Psi_\beta^{\mathrm{row}}(c)
      := \bigl( [x]_\beta^T \mid [z]_\beta^T \bigr)
      \in \mathbb{F}_q^{n \times 2m}.
    \end{equation}
    Then $\Psi_\beta^{\mathrm{row}} : \mathbb{F}_{q^{2m}}^n \to \mathbb{F}_q^{n \times 2m}$
    is an $\mathbb{F}_q$-linear bijection such that for all
    $c, c' \in \mathbb{F}_{q^{2m}}^n$,
    \[
      \mathrm{rank}_{\mathbb{F}_q} \Psi_\beta^{\mathrm{row}}(c) = w_R(c)
      \quad \text{and} \quad
      \langle \Psi_\beta^{\mathrm{row}}(c), \Psi_\beta^{\mathrm{row}}(c') \rangle_t
      = \langle c, c' \rangle_t
    \]
    (with \eqref{eq:mt} on the left and \eqref{eq:vt} on the right).
    If $D \subseteq \mathbb{F}_{q^{2m}}^n$ is $\mathbb{F}_{q^{2m}}$-linear,
    then $D^\perp = D^{\perp_H}$.

  \item \emph{(Column expansion, $t = n$.)}
    Let $\gamma \in \mathbb{F}_{q^n}^*$ and
    $\beta = (\beta_1, \ldots, \beta_n)$ satisfy \eqref{eq:scaled_orth}
    for $\mathbb{F}_{q^n}/\mathbb{F}_q$.
    For $u = (x \mid z) \in \mathbb{F}_{q^n}^{2m}$ with
    $x, z \in \mathbb{F}_{q^n}^m$, define
    \begin{equation}\label{eq:Psi_col}
      \Psi_\beta^{\mathrm{col}}(u)
      := \bigl( [x]_\beta \mid [z]_\beta \bigr)
      \in \mathbb{F}_q^{n \times 2m}.
    \end{equation}
    Then $\Psi_\beta^{\mathrm{col}} : \mathbb{F}_{q^n}^{2m} \to \mathbb{F}_q^{n \times 2m}$
    is an $\mathbb{F}_q$-linear bijection such that for all
    $u, u' \in \mathbb{F}_{q^n}^{2m}$,
    \[
      \mathrm{rank}_{\mathbb{F}_q} \Psi_\beta^{\mathrm{col}}(u) = w_R(u)
      \quad \text{and} \quad
      \langle \Psi_\beta^{\mathrm{col}}(u), \Psi_\beta^{\mathrm{col}}(u') \rangle_t
      = \mathrm{Tr}_{\mathbb{F}_{q^n}/\mathbb{F}_p}\bigl(
        \gamma \langle u, u' \rangle_s \bigr).
    \]
    If $D \subseteq \mathbb{F}_{q^n}^{2m}$ is $\mathbb{F}_{q^n}$-linear,
    then $D^\perp = D^{\perp_s}$.
  \end{enumerate}
  In each part, the expansion sends $D^\perp$ onto the orthogonal
  complement of the expanded code with respect to \eqref{eq:mt}, for
  every $\mathbb{F}_p$-linear code $D$ in the indicated domain.
  If $D \subsetneq D^\perp$, the expansion preserves the minimum rank
  weight of $D^\perp \setminus D$.
\end{theorem}
\begin{proof}
  (1) Because $\{\theta, \bar{\theta}\}$ is an $\mathbb{F}_{q^m}$-basis
  of $\mathbb{F}_{q^{2m}}$ and $\gamma \in \mathbb{F}_{q^m}^*$, the
  decomposition $c = \theta x + \bar{\theta}\gamma z$ is unique and
  $\mathbb{F}_q$-linear.
  For each $1 \leq i \leq n$, row~$i$ of $\Psi_\beta^{\mathrm{row}}(c)$
  is $([x_i]_\beta^T \mid [z_i]_\beta^T)$, which gives the coordinates
  of $c_i$ in the ordered $\mathbb{F}_q$-basis
  $(\theta \beta_1, \ldots, \theta \beta_m,
  \bar{\theta}\gamma \beta_1, \ldots, \bar{\theta}\gamma \beta_m)$ of
  $\mathbb{F}_{q^{2m}}$.
  Thus $\Psi_\beta^{\mathrm{row}}$ is an $\mathbb{F}_q$-linear bijection,
  and the row space of $\Psi_\beta^{\mathrm{row}}(c)$ has dimension
  $\dim_{\mathbb{F}_q} \mathrm{span}_{\mathbb{F}_q}\{c_1, \ldots, c_n\}
  = w_R(c)$.

  (2) Coordinate expansion in $\beta$ is an $\mathbb{F}_q$-linear
  bijection, and the columns of $\Psi_\beta^{\mathrm{col}}(u)$ are the
  coordinate vectors of the $2m$ entries of $u$, so its column space has
  dimension $w_R(u)$.

  In both parts, subtracting the matrix-trace identity after
  \eqref{eq:coord_dot} for $(z, x')$ from that for $(x, z')$ and
  applying $\mathrm{Tr}_{\mathbb{F}_q/\mathbb{F}_p}$ with
  \citep[Theorem~2.26]{lidl97} shows that the expanded pairing under
  \eqref{eq:mt} is
  \[
    \mathrm{Tr}_{\mathbb{F}_{q^t}/\mathbb{F}_p}\!\left(
      \gamma \sum_{i=1}^b (x_i z'_i - z_i x'_i)
    \right),
    \qquad
    (t, b) = (m, n) \text{ in \eqref{eq:M}},
    \quad
    (n, m) \text{ in \eqref{eq:Psi_col}}.
  \]
  In part~(1), substituting $c_i = \theta x_i + \bar{\theta}\gamma z_i$
  and $c'_i = \theta x'_i + \bar{\theta}\gamma z'_i$ into
  $c_i \bar{c}'_i - c'_i \bar{c}_i$ cancels the diagonal terms and leaves
  $(\theta^2 - \bar{\theta}^2)\gamma(x_i z'_i - z_i x'_i)$, including in
  characteristic~$2$; dividing by $\theta^2 - \bar{\theta}^2$ and
  summing over $i$ identifies the pairing with \eqref{eq:vt}.
  In part~(2), the inner sum is $\langle u, u' \rangle_s$ by
  \eqref{eq:symp_vec}.

  In both parts, the dual and distance assertions follow directly from
  bijectivity and preservation of rank and pairing.
  Finally, if $D \subseteq \mathbb{F}_{q^{2m}}^n$ is
  $\mathbb{F}_{q^{2m}}$-linear, then testing \eqref{eq:vt} on all
  $\mathbb{F}_{q^{2m}}$-scalar multiples of each codeword and using
  nondegeneracy of the trace pairing
  $(a, b) \mapsto \mathrm{Tr}_{\mathbb{F}_{q^{2m}}/\mathbb{F}_p}(ab)$
  together with $\theta^2 - \bar{\theta}^2 \neq 0$ gives
  $D^\perp = D^{\perp_H}$ (cf.\ \citep[Lemma~18, with base field
  $\mathbb{F}_{q^m}$]{ketkar06});
  similarly, for an $\mathbb{F}_{q^n}$-linear code
  $D \subseteq \mathbb{F}_{q^n}^{2m}$, testing
  $\mathrm{Tr}_{\mathbb{F}_{q^n}/\mathbb{F}_p}(\gamma \langle \cdot, \cdot \rangle_s)$
  on all $\mathbb{F}_{q^n}$-scalar multiples together with $\gamma \neq 0$
  gives $D^\perp = D^{\perp_s}$.
\end{proof}

By \eqref{eq:scaled_orth}, $\beta$ and $\gamma\beta$ are trace-dual.
Since $[\gamma z]_{\gamma\beta} = [z]_\beta$, \eqref{eq:M} expands the
coefficients $x, \gamma z$ of $\theta, \bar{\theta}$ in these dual
bases, recovering the normal-basis identification and trace-dual basis
expansion of \citet[Lemma~14 and proof of Lemma~76]{ketkar06} (see also
\citep[Proposition~II.1(iii)]{kim26}).
Right multiplication by $\mathrm{diag}(R, R^{-T})$ for any
$R \in \mathrm{GL}_m(\mathbb{F}_q)$ changes these coordinates dually
and preserves \eqref{eq:mt} because $R (R^{-T})^T = I_m$, allowing any
basis for $x$ and its trace-dual for $\gamma z$.
By contrast, for $q = p$, \citet{nizuka26isita,nizuka26sita} map
$\mathbb{F}_{p^{2m}}$-linear Hermitian self-orthogonal codes to matrices
over $\mathbb{F}_p$ via the Matsumoto--Uyematsu expansion
\citep[\S 4.1]{matsumoto00}; let $M_{\mathrm{MU}}$ denote this map
regrouped into one row per coordinate, with the $X$ entries first.
Applying $M_{\mathrm{MU}}$ directly to a general $\mathbb{F}_p$-linear
code assumed self-orthogonal only with respect to \eqref{eq:vt} does not
necessarily preserve self-orthogonality with respect to \eqref{eq:mt},
as shown by the following example (which does not contradict
\citep{nizuka26isita,nizuka26sita}, where Hermitian self-orthogonality
is assumed).

\begin{example}\label{ex:mu_fail}
  Let $q = p = 3$, $m = 2$, and $n = 2$, and construct
  $\mathbb{F}_{81} = \mathbb{F}_3(\theta)$ using a root $\theta$ of the
  irreducible polynomial $x^4 + 2x^3 + 2$ over $\mathbb{F}_3$ (so
  $\theta^4 = \theta^3 + 1$).
  For $M_{\mathrm{MU}}$ use the ordered normal basis
  $(\theta, \theta^3, \theta^9, \theta^{27})$ of
  $\mathbb{F}_{81}/\mathbb{F}_3$ as in
  \citep[\S 5.3, p.~178, steps~1 and~4]{nizuka26sita}; the example in
  \citep[\S 5.3]{nizuka26sita} uses four layers, whereas here we use two.
  For \eqref{eq:vt} take the normal basis $(\theta, \theta^9)$ of
  $\mathbb{F}_{81}/\mathbb{F}_9$ (if $\theta^9 = a\theta$ for
  $a \in \mathbb{F}_9$, raising to the ninth power gives $a^2 = 1$,
  contradicting independence in the four-element basis).
  Consider the $2$-dimensional $\mathbb{F}_3$-linear code
  $C := \mathrm{span}_{\mathbb{F}_3}\{c, c'\} \subset \mathbb{F}_{81}^2$,
  where $c = (\theta, 0)$ and $c' = (\theta^2, 0)$.
  Reduction via $\theta^4 = \theta^3 + 1$ gives
  $\theta^{19} = 2\theta + 2\theta^3$ and
  $\theta^{11} = \theta^3 + \theta - 1$, whence
  \[
    z := \frac{\langle c, c' \rangle_H - \langle c', c \rangle_H}{\theta^2 - \theta^{18}}
    = \frac{\theta^{19} - \theta^{11}}{\theta^2 - \theta^{18}}
    = 2 + 2\theta^2 + 2\theta^3 \in \mathbb{F}_9,
  \]
  which satisfies $z^3 = -z$ and therefore
  $\langle c, c' \rangle_t = \mathrm{Tr}_{\mathbb{F}_9/\mathbb{F}_3}(z) = 0$.
  Bilinearity and alternation give $C \subseteq C^\perp$.
  Moreover, $(0, 1) \in C^\perp \setminus C$ because both generators
  vanish on the second coordinate, so $C \subsetneq C^\perp$ with
  respect to \eqref{eq:vt}.

  On the other hand, write the Hermitian product in the ordered normal
  basis as
  $\langle c, c' \rangle_H =
  r_1 \theta + r_2 \theta^3 + r_3 \theta^9 + r_4 \theta^{27}$
  ($r_j \in \mathbb{F}_3$).
  Summing the coordinate identity in the proof of
  \citep[Proposition~11]{matsumoto00} gives
  $\langle M_{\mathrm{MU}}(c), M_{\mathrm{MU}}(c') \rangle_t
  = r_3 - r_1$.
  Here $\langle c, c' \rangle_H = \theta^{19} =
  2\theta + 2\theta^3$, so $(r_1, r_2, r_3, r_4) = (2, 2, 0, 0)$ and
  \[
    \langle M_{\mathrm{MU}}(c), M_{\mathrm{MU}}(c') \rangle_t
    = r_3 - r_1 = 0 - 2 = 1 \neq 0 \quad \text{in } \mathbb{F}_3.
  \]
  Hence $M_{\mathrm{MU}}(C)$ is not self-orthogonal with respect to
  \eqref{eq:mt}.
\end{example}

\subsection{Rectangular additive generalized twisted Gabidulin codes}\label{subsec:fo_agtg}
In this subsection we define the evaluation codes which we use in
Section~\ref{sec:fo_constr}.
We obtain the codes of shorter length by puncturing the codes of full
length.
Over $\mathbb{F}_{q^t}/\mathbb{F}_q$, \citet{kshevetskiy05} introduced
generalized Gabidulin codes for steps $s$ coprime to $t$.
\citet{sheekey16} introduced twisted Gabidulin codes and described the
arbitrary-generator variant in Remark~8.
\Citet{lunardon18} studied its equivalences and duals.
\citet{otal17} introduced the additive family.
For $b = t$, the MRD conclusion under the norm condition below follows
from \citet[Section~3.3, p.~12, Lemma~3 and Proposition~1 of
\texttt{arXiv:1904.05813v1}]{sheekey19} or
\citet[Theorem~6 and Remark~7, p.~19 of
\texttt{arXiv:1806.00251v1}]{sheekey20}.
We define the untwisted and twisted rectangular evaluation families once
for both orientations (Section~\ref{sec:fo_constr} uses
$(t, b) = (2m, n)$ in Subsection~\ref{subsec:fo_wide} and
$(t, b) = (n, 2m)$ in Subsection~\ref{subsec:fo_tall}).
Here $t$ is the evaluation field degree; in the row case, \eqref{eq:M}
uses a basis of length~$m$ chosen independently of the signed basis of
length~$2m$ in Theorem~\ref{thm2}.

For integers $t \geq 2$, $1 \leq \ell \leq b \leq t$, and $s \geq 1$
with $\gcd(t, s) = 1$, set $\sigma(x) := x^{q^s}$.
Given an ordered tuple
$\vec{P} = (P_1, \ldots, P_b) \in \mathbb{F}_{q^t}^b$ with
$\mathbb{F}_q$-linearly independent entries, let
\[
  G_\ell(\vec{P})
  := \Bigl\{ (f(P_1), \ldots, f(P_b)) :
     f(X) = \sum_{j=0}^{\ell-1} a_j \sigma^j(X),\ 
     a_0, \ldots, a_{\ell-1} \in \mathbb{F}_{q^t} \Bigr\}
\]
denote the untwisted generalized Gabidulin code (for the fixed extension
$\mathbb{F}_{q^t}/\mathbb{F}_q$ and step $s$).
In the Drinfeld module constructions of
\citet[preprint, proof of Theorem~3.3, (3.1)]{bastioni26} and
\citet[Proposition~3.3]{chenhuma26}, the restriction to each
designated repair group is a Gabidulin code with step $s=1$
in our notation.
Now write $q = q_0^u$ with $q_0$ a power of $p$ and
$u \in \mathbb{Z}_{\geq 1}$, assume $1 \leq \ell < b \leq t$, let $h$ be
a positive integer, and let $\eta \in \mathbb{F}_{q^t}$ satisfy
$N_{\mathbb{F}_{q^t}/\mathbb{F}_{q_0}}(\eta) \neq (-1)^{t\ell u}$.
For each $\vec{a} = (a_0, \ldots, a_{\ell-1}) \in \mathbb{F}_{q^t}^\ell$,
set $f_{\vec{a}} := \sum_{j=0}^{\ell-1} a_j \sigma^j +
\eta a_0^{q_0^h} \sigma^\ell$.
Evaluating the additive generalized twisted Gabidulin polynomials of
\citet{otal17} at $\vec{P}$---equivalently, completing $\vec{P}$ to an
$\mathbb{F}_q$-basis of $\mathbb{F}_{q^t}$ and puncturing the square
evaluation code in the last $t - b$ coordinates
\citep{sheekey19}---gives
\[
  \mathcal{A}_{\ell, s, q_0}^{(t)}(\eta, h, \vec{P})
  := \bigl\{ (f_{\vec{a}}(P_1), \ldots, f_{\vec{a}}(P_b)) :
     \vec{a} \in \mathbb{F}_{q^t}^\ell \bigr\}.
\]
When $\eta = 0$ and $\ell < b$, we have
$\mathcal{A}_{\ell, s, q_0}^{(t)}(0, h, \vec{P}) = G_\ell(\vec{P})$.

The norm in this condition is taken to $\mathbb{F}_{q_0}$, as in the
proof of \citep[Theorem~7, p.~166]{otal17}: since
$z \mapsto z^{q_0^h}$ fixes $\mathbb{F}_{q_0}$, the elements $a_0$ and
$a_0^{q_0^h}$ have the same norm to $\mathbb{F}_{q_0}$.
We prove the sufficient condition, together with puncturing to
$b \leq t$ and the exact scalar-field calculation, in
Lemma~\ref{lem:agtg_mrd}.

Since $\gcd(t, s) = 1$, $\sigma$ generates
$\mathrm{Gal}(\mathbb{F}_{q^t}/\mathbb{F}_q)$
\citep[Theorem~2.21]{lidl97}.
A \emph{reduced $\sigma$-polynomial} over $\mathbb{F}_{q^t}$ is a
formal sum $f = \sum_{j=0}^{t-1} c_j \sigma^j$ ($c_j \in \mathbb{F}_{q^t}$)
acting on $\mathbb{F}_{q^t}$ by $f(x) := \sum_{j=0}^{t-1} c_j \sigma^j(x)$,
with $\sigma$-degree $\deg_\sigma f := \max\{j : c_j \neq 0\}$ (and
$\deg_\sigma 0 := -\infty$; cf.\ \citep[Section~3.4]{lidl97},
\citep{ore33}, and \citep{sheekey19}).
Every nonzero reduced $\sigma$-polynomial $f$ of $\sigma$-degree
$r \in \{0, \ldots, t - 1\}$ satisfies the kernel bound
$\dim_{\mathbb{F}_q} \ker(f) \leq r$ (trivially for $r = 0$, as
$x \mapsto c_0 x$ is invertible, and by \citep[Theorem~5]{gow09} for
$1 \leq r < t$).
The next lemma shows that, under the norm condition above, the code of
full length remains MRD when it is punctured to any length $b$ with
$\ell < b \leq t$.

\begin{lemma}\label{lem:agtg_mrd}
  Under the hypotheses above ($t \geq 2$, $1 \leq \ell < b \leq t$,
  $\gcd(t, s) = 1$, $q = q_0^u$, $\vec{P} = (P_1, \ldots, P_b) \in
  \mathbb{F}_{q^t}^b$ has $\mathbb{F}_q$-linearly independent entries,
  and $N_{\mathbb{F}_{q^t}/\mathbb{F}_{q_0}}(\eta) \neq (-1)^{t\ell u}$),
  the evaluation code $\mathcal{A}_{\ell, s, q_0}^{(t)}(\eta, h, \vec{P})$
  is $\mathbb{F}_{q_0}$-linear of cardinality $q^{t\ell}$ and minimum
  $\mathbb{F}_q$-rank weight $b - \ell + 1$.
  Expanding every entry as a row in one fixed $\mathbb{F}_q$-basis of
  $\mathbb{F}_{q^t}$ yields an additive MRD code of size $q^{t\ell}$ in
  $\mathbb{F}_q^{b \times t}$.
  Moreover, if $\eta \neq 0$, then $q_0 \geq 3$, and the scalars
  $\{\lambda \in \mathbb{F}_{q^t} :
  \lambda\,\mathcal{A}_{\ell, s, q_0}^{(t)}(\eta, h, \vec{P}) \subseteq
  \mathcal{A}_{\ell, s, q_0}^{(t)}(\eta, h, \vec{P})\}$ form
  the subfield $\mathbb{F}_{q_0^{\gcd(h, tu)}}$, which contains
  $\mathbb{F}_q$ if and only if $u \mid h$ and equals $\mathbb{F}_{q^t}$
  if and only if $tu \mid h$.
\end{lemma}
\begin{proof}
  Each $f_{\vec{a}}$ is reduced since $\ell < b \leq t$.
  Because $\sigma^j$ is $\mathbb{F}_q$-linear and $x \mapsto x^{q_0^h}$
  is $\mathbb{F}_{q_0}$-linear, $\vec{a} \mapsto f_{\vec{a}}$ is
  $\mathbb{F}_{q_0}$-linear.
  Since $\ell < b = \dim_{\mathbb{F}_q} V$ for
  $V := \mathrm{span}_{\mathbb{F}_q}\{P_1, \ldots, P_b\}$, every nonzero
  difference of reduced $\sigma$-polynomials of $\sigma$-degree at most
  $\ell$ has $\mathbb{F}_q$-nullity at most $\ell < b$, so evaluation
  at $\vec{P}$ is injective on all such polynomials.
  In particular, the evaluation code has cardinality $q^{t\ell}$.

  We next claim that $\dim_{\mathbb{F}_q} \ker(f_{\vec{a}}) \leq \ell - 1$
  inside $\mathbb{F}_{q^t}$ whenever $\vec{a} \neq \vec{0}$.
  Suppose to the contrary that $\dim_{\mathbb{F}_q} \ker(f_{\vec{a}}) \geq \ell$,
  and put $r := \deg_\sigma f_{\vec{a}} \leq \ell$.
  The kernel bound above gives
  $\ell \leq \dim_{\mathbb{F}_q} \ker(f_{\vec{a}}) \leq r \leq \ell$,
  so $r = \ell$, $\eta a_0^{q_0^h} \neq 0$ (hence $a_0 \neq 0$ and
  $\eta \neq 0$), and the nullity of $f_{\vec{a}}$ is exactly $\ell$.
  By the endpoint norm identity for $\sigma$-polynomials whose nullity
  equals their $\sigma$-degree
  (\citep[Lemma~3 of \texttt{arXiv:1904.05813v1}]{sheekey19},
  crediting \citep[Theorem~10]{gow09laa}), we obtain
  \[
    N_{\mathbb{F}_{q^t}/\mathbb{F}_q}\!\bigl((-1)^\ell a_0 / (\eta a_0^{q_0^h})\bigr) = 1.
  \]
  Taking $N_{\mathbb{F}_q/\mathbb{F}_{q_0}}$ and using
  $N_{\mathbb{F}_{q^t}/\mathbb{F}_{q_0}}(a_0^{q_0^h}) =
  N_{\mathbb{F}_{q^t}/\mathbb{F}_{q_0}}(a_0) \neq 0$ gives
  $N_{\mathbb{F}_{q^t}/\mathbb{F}_{q_0}}(\eta) = (-1)^{t\ell u}$,
  contradicting our hypothesis.

  Consequently, for every $\vec{a} \neq \vec{0}$, the restriction of
  $f_{\vec{a}}$ to $V$ has kernel of dimension at most $\ell - 1$, so
  its image has $\mathbb{F}_q$-dimension at least $b - \ell + 1$, giving
  $w_R(f_{\vec{a}}(P_1), \ldots, f_{\vec{a}}(P_b)) \geq b - \ell + 1$.
  Thus the minimum rank weight equals $b - \ell + 1$ by
  \eqref{eq:fo_mrd}.
  If $\eta \neq 0$, then $q_0 = 2$ would give
  $N_{\mathbb{F}_{q^t}/\mathbb{F}_{q_0}}(\eta) = 1 = (-1)^{t\ell u}$,
  so $q_0 \geq 3$.
  Finally, if $\eta \neq 0$, injectivity of evaluation on polynomials of
  $\sigma$-degree at most $\ell$ lets us compare coefficients directly:
  scaling $f_{\vec{a}}$ by $\lambda \in \mathbb{F}_{q^t}^*$ gives
  $\sigma^0$-coefficient $\lambda a_0$ and $\sigma^\ell$-coefficient
  $\lambda \eta a_0^{q_0^h}$, which matches $\eta(\lambda a_0)^{q_0^h}$
  for all $a_0$ if and only if $\lambda^{q_0^h} = \lambda$.
  Adjoining~$0$ gives the fixed field
  $\mathbb{F}_{q_0^{\gcd(h, tu)}} \subseteq \mathbb{F}_{q_0^{tu}} =
  \mathbb{F}_{q^t}$, which contains $\mathbb{F}_q = \mathbb{F}_{q_0^u}$
  if and only if $u \mid h$ and equals $\mathbb{F}_{q^t}$ if and only if
  $tu \mid h$.
\end{proof}

We also record a standard consequence of the kernel bound
\citep[Theorem~5]{gow09} used in Theorems~\ref{thm2}
and~\ref{thm:fo_sympl} (cf.\
\citep[Corollary~5, p.~2220]{gow09}):
for any generator $\sigma$ of $\mathrm{Gal}(\mathbb{F}_{q^t}/\mathbb{F}_q)$
and any $r$-dimensional $\mathbb{F}_q$-subspace $U \subseteq \mathbb{F}_{q^t}$
with $0 \leq r < t$, there exists a monic $\sigma$-polynomial $A$ of
exact $\sigma$-degree $r$ over $\mathbb{F}_{q^t}$ with $\ker A = U$.
Indeed, take $A := \mathrm{id}$ for $r = 0$; for $0 < r < t$, requiring
$A = \sum_{j=0}^r a_j \sigma^j$ to vanish on an $\mathbb{F}_q$-basis of
$U$ imposes $r$ homogeneous $\mathbb{F}_{q^t}$-linear equations on the
$r + 1$ coefficients $a_j$, so a nonzero solution exists, has
$\sigma$-degree exactly $r$ and kernel precisely $U$ by the nullity
bound, and becomes monic upon normalizing its leading coefficient.

\section{Optimal constructions in both orientations}\label{sec:fo_constr}
In this section we construct stabilizer codes attaining \eqref{eq:fo_bound}.
Subsection~\ref{subsec:fo_wide} is on the layouts with $n \leq 2m$, and
Subsection~\ref{subsec:fo_tall} is on the layouts with $n \geq 2m$.
Throughout this section, write $q = q_0^u$ as in
Subsection~\ref{subsec:fo_agtg}, where $q_0$ is a power of $p$ and
$u \geq 1$ is an integer.
For the two choices of $(t, b)$ in Subsection~\ref{subsec:fo_agtg} we
have $t = \max\{n, 2m\}$.
Under the hypotheses of Lemma~\ref{lem:agtg_mrd}, Theorem~\ref{thm1}
takes the evaluation code $C_0$ to an $\mathbb{F}_{q_0}$-linear MRD
code $C$ of size $q^{t\ell}$ (in the column construction,
\eqref{eq:Psi_col} transposes the coordinate matrix of
Lemma~\ref{lem:agtg_mrd} in the same basis, preserving rank and
cardinality).
The $\mathbb{F}_q$-linearity of $C$ is equivalent to $\eta = 0$ or
$u \mid h$ by Lemma~\ref{lem:agtg_mrd} and the $\mathbb{F}_q$-linear
bijection of Theorem~\ref{thm1}.
Once $C \subseteq C^\perp$ and $t\ell < mn$, we have
$C \subsetneq C^\perp$ (and $C \neq \{0\}$ since $\ell \geq 1$), so
Theorem~\ref{thm:fo_equality} gives $k = mn - t\ell$ and $d = \ell + 1$,
attaining \eqref{eq:fo_bound}.

\subsection{Layouts with $n \leq 2m$ via Hermitian self-orthogonality}\label{subsec:fo_wide}
\Citet[Definition~2.4, Lemma~2.8, and Theorem~4.1]{ho26} showed that
when $n = 2m$, $1 \leq \ell \leq m$, and $\gcd(s, 2m) = 1$, a
generalized Gabidulin code is Hermitian self-orthogonal if one chooses
an $\mathbb{F}_q$-basis $\vec{P} = (P_1, \ldots, P_{2m})$ of
$\mathbb{F}_{q^{2m}}$ and $\gamma \in \mathbb{F}_{q^{2m}}^*$ satisfying
\eqref{eq:scaled_orth} at $t = 2m$.
\Citet[\S 5.1, pp.~177--178]{nizuka26sita} used this construction for
$n = 2m$; their Lemma~1 (p.~176) cites Ho's Theorem~4.2, now
\citep[Theorem~4.1]{ho26}.
Here we use a signed Gram matrix $G$ in Lemma~\ref{lem:scaled_basis}:
for $n < 2m$ we apply a subspace polynomial to a signed trace-orthogonal
basis and puncture; discarded terms cancel in pairs, with one additional
zero for odd $n$.
The next theorem gives evaluation points for which $G_\ell(\vec{P})$ is
Hermitian self-orthogonal.

\begin{theorem}\label{thm2}
  Let $m \geq 2$, $s \geq 1$ with $\gcd(2m, s) = 1$,
  $2 \leq n \leq 2m$, and $1 \leq \ell \leq \lfloor n/2 \rfloor$.
  Then there exists an $\mathbb{F}_q$-linearly independent tuple
  $\vec{P} = (P_1, \ldots, P_n) \in \mathbb{F}_{q^{2m}}^n$ such that
  $G_\ell(\vec{P}) \subseteq G_\ell(\vec{P})^{\perp_H}$.
\end{theorem}
\begin{proof}
  Let $\sigma(x) := x^{q^s}$ and $\bar{x} := x^{q^m}$ for
  $x \in \mathbb{F}_{q^{2m}}$.
  Since $\gcd(2m, s) = 1$, $\sigma$ generates
  $\mathrm{Gal}(\mathbb{F}_{q^{2m}}/\mathbb{F}_q)$ and
  $\sigma^m(x) = \bar{x}$ \citep[Theorem~2.21]{lidl97}.
  By nesting it suffices to take $\ell = \lfloor n/2 \rfloor$.
  Set $r := \lfloor (2m - n)/2 \rfloor$.

  \emph{Step 1: Weighted Hermitian moment identities.}
  Let $d_1, \ldots, d_{2m} \in \mathbb{F}_q^*$ begin with $r$ copies of
  $(1, -1)$ followed by $2m - 2r$ entries equal to $1$, and set
  $G := \mathrm{diag}(d_1, \ldots, d_{2m})$.
  Applying Lemma~\ref{lem:scaled_basis} (with $t = 2m$; cf.\
  \citep[Lemma~2.8]{ho26} for $G = I_{2m}$) yields
  $\gamma \in \mathbb{F}_{q^{2m}}^*$ and an $\mathbb{F}_q$-basis
  $\beta_1, \ldots, \beta_{2m}$ of $\mathbb{F}_{q^{2m}}$ such that
  $V G V^T = \Lambda^{-1}$ for
  $V = (\sigma^a(\beta_i))_{0 \leq a < 2m,\, 1 \leq i \leq 2m}$ and
  $\Lambda = \mathrm{diag}(\sigma^a(\gamma))_{0 \leq a < 2m}$.
  For $0 \leq a, b \leq m - 1$, conjugation sends row $b$ of $V$ to
  row $m + b$ (as $\sigma^m(x) = \bar{x}$), so
  $\sum_{i=1}^{2m} d_i \sigma^a(\beta_i) \overline{\sigma^b(\beta_i)}$
  is the $(a, m + b)$ off-diagonal entry of $\Lambda^{-1}$, which
  vanishes.
  By sesquilinearity,
  \begin{equation}\label{eq:sesqui}
    \sum_{i=1}^{2m} d_i f(\beta_i)\overline{g(\beta_i)} = 0
    \qquad \text{for all } f, g \in
    \mathrm{span}_{\mathbb{F}_{q^{2m}}}\{\mathrm{id}, \sigma, \ldots, \sigma^{m-1}\}.
  \end{equation}

  \emph{Step 2: Annihilating $\sigma$-polynomial and coordinate cancellation.}
  Let $U \subseteq \mathbb{F}_{q^{2m}}$ be the $\mathbb{F}_q$-subspace
  spanned by $\{\beta_{2j-1} - \beta_{2j} : 1 \leq j \leq r\}$,
  adjoining $\beta_{2r+1}$ when $n$ is odd; thus
  $\dim_{\mathbb{F}_q} U = m - \ell \in \{0, \ldots, m - 1\}$.
  By the prescribed-kernel remark after Lemma~\ref{lem:agtg_mrd}, choose
  a monic $\sigma$-polynomial $A$ over $\mathbb{F}_{q^{2m}}$ of
  $\sigma$-degree $m - \ell$ with $\ker A = U$, and put
  $P_j := A(\beta_{2m - n + j})$ ($1 \leq j \leq n$).
  Since $U \subseteq \mathrm{span}_{\mathbb{F}_q}\{\beta_1, \ldots, \beta_{2m - n}\}$,
  the retained span $\mathrm{span}_{\mathbb{F}_q}\{\beta_{2m - n + 1}, \ldots, \beta_{2m}\}$
  meets $U$ trivially, so $P_1, \ldots, P_n$ are $\mathbb{F}_q$-linearly
  independent.
  For $0 \leq a, b < \ell$, both $\sigma^a \circ A$ and
  $\sigma^b \circ A$ have $\sigma$-degree below $m$, so applying
  \eqref{eq:sesqui} to them gives
  $\sum_{i=1}^{2m} d_i \sigma^a(A(\beta_i))\overline{\sigma^b(A(\beta_i))} = 0$.
  For $1 \leq j \leq r$, $A(\beta_{2j-1}) = A(\beta_{2j})$ while
  $d_{2j-1} + d_{2j} = 0$, so the paired terms cancel; when $n$ is odd,
  $A(\beta_{2r+1}) = 0$, so the extra discarded term vanishes as well.
  Since $d_i = 1$ for $i > 2m - n$, this leaves
  \[
    \sum_{j=1}^n \sigma^a(P_j)\overline{\sigma^b(P_j)} = 0
    \qquad (0 \leq a, b < \ell),
  \]
  so $G_\ell(\vec{P}) \subseteq G_\ell(\vec{P})^{\perp_H}$.
\end{proof}

The next theorem gives optimal stabilizer codes for $3 \leq n \leq 2m$.
Their check spaces are row expansions of the evaluation codes of
Subsection~\ref{subsec:fo_agtg}.

\begin{theorem}\label{thm3}
  Suppose $3 \leq n \leq 2m$ and $1 \leq \ell < n/2$.
  Take positive integers $s, h$ with $\gcd(2m, s) = 1$, and let
  $\eta \in \mathbb{F}_{q^{2m}}$ satisfy
  $N_{\mathbb{F}_{q^{2m}}/\mathbb{F}_{q_0}}(\eta) \neq 1$; if
  $\eta \neq 0$, assume $2\ell + 2 \leq n$.
  Take any tuple $\vec{P} = (P_1, \ldots, P_n) \in \mathbb{F}_{q^{2m}}^n$
  satisfying Theorem~\ref{thm2} at order $\ell$ for $\eta = 0$ and
  $\ell + 1$ otherwise, let $\beta$ be a scaled trace-orthogonal basis
  of $\mathbb{F}_{q^m}/\mathbb{F}_q$ as in Theorem~\ref{thm1}(1), put
  $C_0 := \mathcal{A}_{\ell, s, q_0}^{(2m)}(\eta, h, \vec{P})$, and set
  $C := \Psi_\beta^{\mathrm{row}}(C_0) \subset \mathbb{F}_q^{n \times 2m}$.
  Then $C_0 \subsetneq C_0^\perp$ and $C \subsetneq C^\perp$.
  The check space $C$ defines a stabilizer code with parameters
  $[[mn, k]]_q$ and minimum rank distance
  $d = d_R(C^\perp \setminus C) = \ell + 1$, where
  $k = m(n - 2\ell)$, attaining the row Singleton bound
  \eqref{eq:fo_bound} (the same
  numerical bound as \citep[Proposition~III.2, (18)]{kim26}).
  In particular, for $m < n \leq 2m$, \eqref{eq:css_gap} gives
  $k - k_{\mathrm{CSS}} \geq 2\ell(n - m) > 0$ against every
  $\mathbb{F}_p$-linear CSS code of Corollary~\ref{thm:fo_css} with
  $K_{\mathrm{CSS}} > 1$ and $d_{\mathrm{CSS}} \geq d$.
  If $\eta = 0$, then $C_0$ is $\mathbb{F}_{q^{2m}}$-linear and $C$ is
  $\mathbb{F}_q$-linear for every $h$; if $\eta \neq 0$, then
  $q_0 \geq 3$ and
  \[
    C \text{ is } \mathbb{F}_q\text{-linear} \iff u \mid h,
    \qquad
    C_0 \text{ is } \mathbb{F}_{q^{2m}}\text{-linear} \iff 2mu \mid h.
  \]
\end{theorem}
\begin{proof}
  For $\eta = 0$, $C_0 = G_\ell(\vec{P})$.
  Otherwise $C_0 \subseteq G_{\ell+1}(\vec{P})$ by degree.
  Theorems~\ref{thm2} and~\ref{thm1}(1) therefore give
  $C_0 \subseteq C_0^\perp$.
  Since $2m\ell < mn$, the parameter transfer at the start of
  Section~\ref{sec:fo_constr} yields $C \subsetneq C^\perp$ (hence
  $C_0 \subsetneq C_0^\perp$ by Theorem~\ref{thm1}(1)),
  $k = m(n - 2\ell)$, $d = \ell + 1$, and the $\mathbb{F}_q$-linearity
  equivalence for $C$.
  For $\eta \neq 0$, we have $q_0 \geq 3$ and Lemma~\ref{lem:agtg_mrd}
  gives the $\mathbb{F}_{q^{2m}}$-linearity equivalence for $C_0$.
\end{proof}

By \eqref{eq:css_gap}, the checks in Theorem~\ref{thm3} cannot split for
$m < n \leq 2m$.
At full length $n = 2m$, the untwisted case $\eta = 0$ recovers the
parameters of the binary construction in \citep{nizuka26isita} and the
prime-field construction in \citep{nizuka26sita} in their respective
settings.

\subsection{Layouts with $n \geq 2m$ via symplectic self-orthogonality}\label{subsec:fo_tall}
We now treat the layouts with $n \geq 2m \geq 2$, for which the bound
of Theorem~\ref{thm:fo_general} is $\log_q K \leq n(m - d + 1)$, using
the column expansion $\Psi_\beta^{\mathrm{col}}$ of
Theorem~\ref{thm1}(2) and symplectic self-orthogonal Gabidulin codes of
length $2m$ over $\mathbb{F}_{q^n}$.
Throughout this subsection, fix a positive integer $s$ with
$\gcd(n, s) = 1$ and set $\sigma(y) := y^{q^s}$, which generates
$\mathrm{Gal}(\mathbb{F}_{q^n}/\mathbb{F}_q)$
\citep[Theorem~2.21]{lidl97}.

Use the reduced $\sigma$-polynomials and kernel bound of
Section~\ref{sec:fo_exp} over $\mathbb{F}_{q^n}$.
Write $L(y) = \sum_{t=0}^{n-1} c_t \sigma^t(y)$ ($c_t \in \mathbb{F}_{q^n}$),
read the index $t$ modulo $n$, put
\[
  B_L(u, v) := \mathrm{Tr}_{\mathbb{F}_{q^n}/\mathbb{F}_q}(u L(v))
  \qquad (u, v \in \mathbb{F}_{q^n}),
\]
and call $\{ t \in \mathbb{Z}/n\mathbb{Z} : c_t \neq 0 \}$ the
\emph{support} of $L$
(note that \citep[after Proposition~2.1]{longobardi20} and
\citep[(24)]{santonastaso26} write
$\mathrm{Tr}_{\mathbb{F}_{q^n}/\mathbb{F}_q}(f(u)v)$; for alternating
$B_L$, the same form has $f = -L$, preserving rank and support with
indices in the same powers of $\sigma$).
As the trace form is nondegenerate \citep[Theorem~2.24]{lidl97}, every
$\mathbb{F}_q$-bilinear form on $\mathbb{F}_{q^n}$ is $B_L$ for a unique
$\mathbb{F}_q$-linear map $L$, and its rank equals the rank of $L$.
Evaluation embeds the $n^2$-dimensional $\mathbb{F}_q$-space of reduced
$\sigma$-polynomials into $\mathrm{End}_{\mathbb{F}_q}(\mathbb{F}_{q^n})$.
The target has the same dimension, so evaluation is bijective; hence
every $\mathbb{F}_q$-linear map (and every $\mathbb{F}_q$-bilinear form
$B_L$) is represented by a unique reduced $\sigma$-polynomial $L$.

The next lemma relates an alternating form $B_L$ to the sums which
give the symplectic inner products of the rows of a generator matrix of
a generalized Gabidulin code.

\begin{lemma}\label{lem:fo_alt}
  Let $L(y) = \sum_{t=0}^{n-1} c_t \sigma^t(y)$ be a reduced
  $\sigma$-polynomial over $\mathbb{F}_{q^n}$.
  For $0 \leq r \leq \lfloor n/2 \rfloor$, the form $B_L$ is
  alternating (i.e., $B_L(u, u) = 0$ for all $u \in \mathbb{F}_{q^n}$)
  of rank $2r$ if and only if there exist
  $\mathbb{F}_q$-linearly independent $g_1, \ldots, g_{2r} \in \mathbb{F}_{q^n}$
  such that
  \[
    \sum_{j=1}^{r} \bigl( g_j \sigma^t(g_{r+j}) - g_{r+j} \sigma^t(g_j) \bigr)
    = c_t \qquad \text{for } 0 \leq t \leq n - 1.
  \]
\end{lemma}
\begin{proof}
  An $\mathbb{F}_q$-bilinear form $B_L$ on $\mathbb{F}_{q^n}$ is
  alternating of rank $2r$ precisely when it is the pullback of the
  standard symplectic form on $\mathbb{F}_q^{2r}$ under an
  $\mathbb{F}_q$-linear surjection $\mathbb{F}_{q^n} \to \mathbb{F}_q^{2r}$:
  forward, take symplectic coordinates on
  $\mathbb{F}_{q^n}/\mathrm{rad}\,B_L$; conversely, the radical of the
  pullback is the kernel of the surjection.
  By trace duality, such surjections are precisely the coordinate maps
  $u \mapsto \bigl(\mathrm{Tr}_{\mathbb{F}_{q^n}/\mathbb{F}_q}(g_i u)\bigr)_{i=1}^{2r}$
  with $g_1, \ldots, g_{2r} \in \mathbb{F}_{q^n}$ linearly independent
  over $\mathbb{F}_q$.
  Testing $B_L(u, v) = \mathrm{Tr}_{\mathbb{F}_{q^n}/\mathbb{F}_q}(u L(v))$
  against every $u \in \mathbb{F}_{q^n}$ shows that the pullback
  identity is equivalent to
  \[
    L(y) = \sum_{j=1}^r \Bigl(
      g_j\,\mathrm{Tr}_{\mathbb{F}_{q^n}/\mathbb{F}_q}(g_{r+j} y)
      - g_{r+j}\,\mathrm{Tr}_{\mathbb{F}_{q^n}/\mathbb{F}_q}(g_j y)
    \Bigr).
  \]
  Expanding each trace as a sum over $\sigma^t$ ($0 \leq t \leq n - 1$)
  and using uniqueness of the reduced $\sigma$-polynomial representative
  shows that this holds precisely when
  $\sum_{j=1}^r (g_j \sigma^t(g_{r+j}) - g_{r+j} \sigma^t(g_j)) = c_t$
  for all $0 \leq t \leq n - 1$.
\end{proof}

For $g = (g_1, \ldots, g_{2m}) \in \mathbb{F}_{q^n}^{2m}$ and an
integer $i \geq 0$, put
$g^{[i]} := (\sigma^i(g_1), \ldots, \sigma^i(g_{2m}))$.
When $w_R(g) = 2m$ and $1 \leq \ell \leq 2m$, the code $G_\ell(g)$ of
Subsection~\ref{subsec:fo_agtg} is the $\mathbb{F}_{q^n}$-linear span of
$g^{[0]}, \ldots, g^{[\ell-1]}$
\citep{delsarte78,gabidulin85,kshevetskiy05}.
For $0 \leq t \leq n - 1$ put
$\mu_t(g) := \langle g, g^{[t]} \rangle_s$ by \eqref{eq:symp_vec}.
For $0 \leq i \leq i' \leq n - 1$ we have
\begin{equation}\label{eq:fo_mu}
  \langle g^{[i]}, g^{[i']} \rangle_s = \sigma^i(\mu_{i'-i}(g))
  \quad \text{and} \quad
  \langle g^{[i']}, g^{[i]} \rangle_s = -\langle g^{[i]}, g^{[i']} \rangle_s.
\end{equation}

For any generator $\sigma$ of
$\mathrm{Gal}(\mathbb{F}_{q^n}/\mathbb{F}_q)$ and
$1 \leq m \leq \lfloor n/2 \rfloor$, if a nonzero $L$ has support
contained in $\{m, \ldots, n - m\}$ in powers of that $\sigma$, then
$L \circ \sigma^{-m}$ has reduced $\sigma$-degree at most $n - 2m$, so
the kernel bound gives $\mathrm{rank}_{\mathbb{F}_q} L \geq 2m$.

For the fixed step $s$, the next theorem gives an evaluation vector $g$
for which the column expansion of $G_m(g)$ is self-orthogonal with respect
to \eqref{eq:mt}, for every scaled trace-orthogonal basis as in
Theorem~\ref{thm1}(2).

\begin{theorem}\label{thm:fo_sympl}
  Let $n \geq 2m \geq 2$ and $\gcd(n, s) = 1$, with $\sigma(y) = y^{q^s}$.
  There is $g \in \mathbb{F}_{q^n}^{2m}$ with $w_R(g) = 2m$ and
  $\mu_t(g) = 0$ for $0 \leq t \leq m - 1$.
  For such $g$ and any scaled trace-orthogonal basis $\beta$ of
  $\mathbb{F}_{q^n}/\mathbb{F}_q$ as in Theorem~\ref{thm1}(2), the space
  $\Psi_\beta^{\mathrm{col}}(G_m(g))$ is $\mathbb{F}_q$-linear of
  dimension $mn$ and self-orthogonal with respect to \eqref{eq:mt}.
\end{theorem}
\begin{proof}
  Put $r := \lfloor n/2 \rfloor - m \geq 0$, so that
  $m + r = \lfloor n/2 \rfloor$ satisfies $0 < m + r < n$.
  Since $\sigma$ generates $\mathrm{Gal}(\mathbb{F}_{q^n}/\mathbb{F}_q)$,
  choose $\lambda \in \mathbb{F}_{q^n}$ moved by $\sigma^{m+r}$ and put
  \[
    L(y) := \sigma^{-(m+r)}(\lambda y) - \lambda \sigma^{m+r}(y).
  \]
  By $\sigma^{m+r}$-invariance of the trace,
  $B_L(u, v) = \mathrm{Tr}_{\mathbb{F}_{q^n}/\mathbb{F}_q}\bigl(\lambda(v \sigma^{m+r}(u) - \sigma^{m+r}(v) u)\bigr)$,
  which is the alternating form of \citep[\S 2, Lemmas~1--2]{gow09}
  with arguments reversed (in particular, alternating in every
  characteristic), and
  $\mathrm{supp}\,L \subseteq \{m + r, n - (m + r)\}$.
  Since $L(1) = \sigma^{-(m+r)}(\lambda) - \lambda \neq 0$, the support
  estimate before the theorem (applied with $m + r$ in place of $m$)
  gives
  $\mathrm{rank}_{\mathbb{F}_q} B_L = \mathrm{rank}_{\mathbb{F}_q} L \geq 2(m + r)$;
  evenness of alternating rank and
  $\mathrm{rank}_{\mathbb{F}_q} B_L \leq n$ force
  $\mathrm{rank}_{\mathbb{F}_q} B_L = 2(m + r)$.
  Applying Lemma~\ref{lem:fo_alt} with $m + r$ pairs then yields a tuple
  $(x_1, \ldots, x_{m+r} \mid z_1, \ldots, z_{m+r}) \in \mathbb{F}_{q^n}^{2(m+r)}$
  of $\mathbb{F}_q$-linearly independent elements with moments
  $\mu_t = 0$ for $0 \leq t < m + r$.
  For this tuple we use the moment definition and \eqref{eq:fo_mu} with
  $m$ replaced by $m + r$.
  By \eqref{eq:fo_mu} and $\mathbb{F}_{q^n}$-bilinearity, evaluations on
  this tuple of any two $\sigma$-polynomials of $\sigma$-degree below
  $m + r$ are symplectically orthogonal.

  By the prescribed-kernel remark after Lemma~\ref{lem:agtg_mrd}, choose
  a monic $\sigma$-polynomial $A$ over $\mathbb{F}_{q^n}$ of
  $\sigma$-degree $r$ with
  $\ker A = \mathrm{span}_{\mathbb{F}_q}\{x_{m+1}, \ldots, x_{m+r}\}$
  (taking $A := \mathrm{id}$ when $r = 0$), and set
  \[
    g := \bigl(A(x_1), \ldots, A(x_m) \mid A(z_1), \ldots, A(z_m)\bigr).
  \]
  The span of the retained inputs $x_1, \ldots, x_m, z_1, \ldots, z_m$
  meets $\ker A$ trivially, so $w_R(g) = 2m$.
  For $0 \leq t < m$, the $\sigma$-degrees of $A$ and $\sigma^t \circ A$
  are $r$ and $r + t < m + r$; since $A(x_j) = 0$ for $j > m$, we obtain
  \[
    \mu_t(g)
    = \sum_{j=1}^{m+r} \bigl(A(x_j)\sigma^t(A(z_j))
                             - A(z_j)\sigma^t(A(x_j))\bigr)
    = 0
  \]
  by the symplectic orthogonality just proved.

  For any $g$ satisfying the rank and moment conditions of the theorem,
  equation~\eqref{eq:fo_mu} gives
  $G_m(g) \subseteq G_m(g)^{\perp_s}$, the kernel bound gives
  $\dim_{\mathbb{F}_{q^n}} G_m(g) = m$, and Theorem~\ref{thm1}(2) gives
  $\dim_{\mathbb{F}_q} \Psi_\beta^{\mathrm{col}}(G_m(g)) = mn$ and
  self-orthogonality with respect to \eqref{eq:mt}.
\end{proof}

Maps $L$ for which $B_L$ is alternating and
$\mathrm{supp}\,L \subseteq \{m, \ldots, n - m\}$ occur in classical
constructions of alternating bilinear forms of minimum rank $2m$: for
$s = 1$ in either parity, see
\citep[Section~5.2, (27)--(28) and Proposition~5.3]{santonastaso26}
(with lower support index $m$ in our notation, crediting
\citep[Theorem~7]{delsarte75} for odd $n$ and
\citep[Theorem~4.1 and Remark~4.2]{cooperstein98} for both parities),
and for coprime steps $s$ and odd $n$, see
\citep[Eq.~(11) and Proposition~3.1(ii)]{longobardi20}.
For the evaluation vector $g$ of Theorem~\ref{thm:fo_sympl}, set
$L_g(y) := \sum_{t=0}^{n-1} \mu_t(g)\sigma^t(y)$.
By Lemma~\ref{lem:fo_alt}, $B_{L_g}$ is alternating of rank $2m$.
The vanishing of the first $m$ moments and
$\mu_{n-t}(g) = -\sigma^{-t}(\mu_t(g))$ for $1 \leq t < n$ give
$\mathrm{supp}\,L_g \subseteq \{m, \ldots, n - m\}$.

The next theorem gives optimal stabilizer codes for $n \geq 2m \geq 4$.
Their check spaces are column expansions of the evaluation codes of
Subsection~\ref{subsec:fo_agtg}.

\begin{theorem}\label{thm:fo_tall}
  Let $n \geq 2m \geq 4$, $1 \leq \ell \leq m - 1$, and
  $\gcd(n, s) = 1$.
  Choose an evaluation vector $g$ for step $s$ from
  Theorem~\ref{thm:fo_sympl}, a scaled trace-orthogonal basis $\beta$ of
  $\mathbb{F}_{q^n}/\mathbb{F}_q$ from Theorem~\ref{thm1}(2), a
  positive integer $h$, and $\eta \in \mathbb{F}_{q^n}$ with
  $N_{\mathbb{F}_{q^n}/\mathbb{F}_{q_0}}(\eta) \neq (-1)^{n\ell u}$.
  Let $C_0 := \mathcal{A}_{\ell, s, q_0}^{(n)}(\eta, h, g) \subseteq
  \mathbb{F}_{q^n}^{2m}$ and $C := \Psi_\beta^{\mathrm{col}}(C_0)$.
  Then $C$ is $\mathbb{F}_{q_0}$-linear, $C \subsetneq C^\perp$, and
  $C$ defines a stabilizer code with parameters $[[mn, k]]_q$ and
  minimum rank distance $d_R(C^\perp \setminus C) = \ell + 1$, where
  $k = n(m - \ell)$, attaining the bound of
  Theorem~\ref{thm:fo_general}.
  If $\eta = 0$, then $C_0 = G_\ell(g)$ and $C$ is
  $\mathbb{F}_q$-linear.
  If $\eta \neq 0$, then $q_0 \geq 3$, and $C$ is
  $\mathbb{F}_q$-linear if and only if $u \mid h$.
\end{theorem}
\begin{proof}
  Each $f_{\vec{a}}$ in the defining family of $C_0$ has
  $\sigma$-degree at most $\ell \leq m - 1$, so $C_0 \subseteq G_m(g)$
  and hence
  $C \subseteq \Psi_\beta^{\mathrm{col}}(G_m(g)) \subseteq C^\perp$ by
  Theorem~\ref{thm:fo_sympl}.
  Since $n\ell < mn$, the parameter transfer at the start of
  Section~\ref{sec:fo_constr} yields $C \subsetneq C^\perp$,
  $k = n(m - \ell)$, $d = \ell + 1$, and the $\mathbb{F}_q$-linearity
  criterion.
\end{proof}

At $n = 2m$ and $1 \leq \ell < m$, Theorems~\ref{thm3}
and~\ref{thm:fo_tall} both give $k = m(n - 2\ell)$ and $d = \ell + 1$.
The first uses row coordinates over $\mathbb{F}_{q^m}$ and the second
uses column coordinates over $\mathbb{F}_{q^{2m}}$, in each case
relative to $\mathbb{F}_q$.

\section{Optimal distance at fixed dimension and attainment of the column bound}\label{sec:fo_attain}
For each layout, Theorem~\ref{thm:fo_allK} gives the largest distance
at each integer $2 \leq K \leq q^{mn}$.
When this distance is one we take subspaces of the ambient space;
otherwise we take subspaces of the codes in Section~\ref{sec:fo_constr}.
A stabilizer code attains the optimum whenever $\log_p K$ is integral.
At each feasible $d \geq 2$ we construct a maximum-dimensional code with
nonsplitting checks and classify attainment of the column bound.

\begin{theorem}\label{thm:fo_allK}
  Let $q$ be a prime power and $m, n \geq 1$.
  \begin{enumerate}
  \item For every integer $\ell \geq 1$ with $\ell\max\{n, 2m\} < mn$,
    there is an $\mathbb{F}_q$-linear check space
    $C \subsetneq C^\perp$ in $\mathbb{F}_q^{n \times 2m}$ with
    $\log_q K = mn - \ell\max\{n, 2m\}$ and
    $d_R(C^\perp \setminus C) = \ell + 1$.
  \item For every integer $K$ with $2 \leq K \leq q^{mn}$, the largest
    minimum rank distance of a quantum code of dimension $K$ on $n$
    layers of $m$ cells is
    \[
      d_0 := 1 + \left\lfloor \frac{mn - \log_q K}{\max\{n, 2m\}} \right\rfloor .
    \]
    It is attained by a subspace of a stabilizer code with an
    $\mathbb{F}_q$-linear check space; moreover, if $\log_p K \in \mathbb{Z}$,
    it is attained by an $\mathbb{F}_p$-linear stabilizer check space
    (which can be chosen $\mathbb{F}_q$-linear when $\log_q K \in \mathbb{Z}$).
  \end{enumerate}
\end{theorem}
\begin{proof}
  (1) In each branch choose $s = 1$ and $\eta = 0$.
  If $n \geq 2m$, then $\ell \leq m - 1$, hence $m \geq 2$, and
  Theorem~\ref{thm:fo_tall} applies.
  If $n < 2m$, then $2\ell < n$, hence $n \geq 3$ and $m \geq 2$, and
  Theorem~\ref{thm3} applies.

  (2) Fix the given $K$; then
  $mn - (d_0 - 1)\max\{n, 2m\} \geq \log_q K$.
  If $d_0 = 1$, take $C_1 := \{0\}$ and let $Q_1 := (\mathbb{C}^q)^{\otimes mn}$
  be the entire space; otherwise let $C_1, Q_1$ be the check space and
  stabilizer code returned by part~(1) with $\ell = d_0 - 1$.
  In both cases the stabilizer code $Q_1$ has dimension
  $q^{mn - (d_0 - 1)\max\{n, 2m\}} \geq K$ and minimum rank distance
  $d_0$.
  Let $\Pi_1$ be the orthogonal projector onto $Q_1$.
  For any $K$-dimensional subspace $Q \subseteq Q_1$ with orthogonal
  projector $\Pi$, we have $\Pi = \Pi \Pi_1 = \Pi_1 \Pi$, so
  $\Pi_1 P(A) \Pi_1 = c_A \Pi_1$ implies
  $\Pi P(A) \Pi = \Pi(\Pi_1 P(A) \Pi_1)\Pi = c_A \Pi$.
  Hence every label of rank less than $d_0$ is detectable by $Q$, giving
  $d(Q) \geq d_0$, with equality by Theorem~\ref{thm:fo_general}.

  Suppose $\log_p K$ is integral.
  Work over $\mathbb{F}_q$ if $\log_q K$ is integral and over
  $\mathbb{F}_p$ otherwise.
  Start with $C := C_1$, which is linear over the chosen field and has
  size $|C_1| = q^{(d_0 - 1)\max\{n, 2m\}} \leq q^{mn}/K$, so
  $q^{mn}/(K|C_1|)$ is a power of the chosen field size.
  While $|C| < q^{mn}/K$, we have
  $|C^\perp| = q^{2mn}/|C| > q^{mn} > |C|$, so we may choose
  $v \in C^\perp \setminus C$ and adjoin the span of $v$ over that
  field.
  For every scalar $a$ in that field and $c \in C$,
  $\langle a v, c \rangle_t = \langle v, a c \rangle_t = 0$, and for all
  scalars $a, b$ in that field $\langle a v, b v \rangle_t = 0$ by
  alternation of $(A, B) \mapsto \mathrm{Tr}_{\mathrm{mat}}(A J B^T)$.
  Each step preserves linearity over the chosen field and isotropy, and
  multiplies $|C|$ by the field size.
  Terminating at $|C| = q^{mn}/K$ yields
  $C_1 \subseteq C \subsetneq C^\perp \subseteq C_1^\perp$ and
  $C^\perp \setminus C \subseteq C_1^\perp \setminus C_1$, so the
  stabilizer code of $C$ has dimension $K$ and minimum rank distance at
  least $d_0$, hence equal to $d_0$ by Theorem~\ref{thm:fo_general}.
\end{proof}

As a corollary we obtain the largest dimension at each feasible distance
$d \geq 2$.
It is attained by a stabilizer code whose check space does not split as
$C_X \times C_Z$ in the given coordinates.

\begin{corollary}\label{cor:fo_noncss}
  Let $q$ be a prime power and $m, n \geq 1$.
  For every integer $d \geq 2$ with $(d - 1)\max\{n, 2m\} < mn$, the
  largest dimension of a quantum code of minimum rank distance at least
  $d$ is $q^{mn - (d - 1)\max\{n, 2m\}}$.
  A stabilizer code of distance~$d$ attains this dimension with an
  $\mathbb{F}_q$-linear check space $C \subsetneq C^\perp$ in
  $\mathbb{F}_q^{n \times 2m}$ that does not split as $C_X \times C_Z$
  in the given coordinates.
\end{corollary}
\begin{proof}
  Theorem~\ref{thm:fo_general} gives the upper bound.
  Take an optimal $\mathbb{F}_q$-linear check space $C$ from
  Theorem~\ref{thm:fo_allK}(1) with $\ell = d - 1$.
  Since $d \geq 2$, equality in \eqref{eq:fo_bound} gives $|C| > 1$, so
  Theorem~\ref{thm:fo_equality} gives $d_R(C) = N - d + 2 > 1$ with $N$
  as in Theorem~\ref{thm:fo_general}.
  If $C$ does not split, we are done.
  Otherwise, take a nonzero check in $C$ supported entirely in one
  sector, and choose a column index where this check is nonzero.
  For each label, add its own column at that index to the paired column
  in the opposite sector.
  This invertible column operation preserves rank and \eqref{eq:mt},
  hence optimality and $d_R(C') = d_R(C) > 1$ for the image $C'$.
  If $C'$ split, the new opposite-sector component of that check would
  be a rank-one check in $C'$, contradicting $d_R(C') > 1$.
\end{proof}

We note that Corollary~\ref{cor:fo_noncss} uses a rank-preserving
symplectic shear to establish nonsplitting in the fixed $X, Z$
coordinates and makes no claim of inequivalence to CSS codes under
unrestricted symplectic transformations, which need not preserve rank.
The binary change of basis in \citep[Proposition~III.4(iii)]{kim26}
preserves both sector ranks but lowers the stacked distance from $2$
to $1$. For identical gates on the layers, the common right
multiplication in Lemma~\ref{lem:fault_bounds}(1) uses
$\mathbb{F}_q$-linearity on labels.
Over $\mathbb{F}_4$, applying the same Pauli-normalizer gate to the
first cell in every layer can lower the distance
(Example~\ref{ex:gate_examples}).
By contrast, for $n > m$ and $d \geq 2$, \eqref{eq:css_gap} excludes
additive CSS codes at equality in \eqref{eq:fo_bound} even after any
rank-preserving symplectic change of labels.

The next corollary determines when the bound \eqref{eq:fo_kim19} of
\citet{kim26} is attained.

\begin{corollary}\label{cor:fo_kim}
  Let $m, n \geq 1$ and let $d \geq 2$ be an integer with
  $(d - 1)\max\{n, 2m\} < mn$.
  There is an $\mathbb{F}_p$-linear check space
  $C \subsetneq C^\perp$ in $\mathbb{F}_q^{n \times 2m}$ attaining the
  mixed cell--row bound~\eqref{eq:fo_kim19} (i.e.,
  $\log_q K = n(m - d + 1)$ for odd $d$ and
  $\log_q K = (n - 2)(m - d + 2)$ for even $d$) with
  $d_R(C^\perp \setminus C) = d$ if and only if $d$ is odd and
  $n \geq 2m$, or $d = 2$ and $n \leq 2m$.
  In these cases $C$ can be chosen $\mathbb{F}_q$-linear.
\end{corollary}
\begin{proof}
  By Theorems~\ref{thm:fo_general} and~\ref{thm:fo_allK},
  \eqref{eq:fo_kim19} is attainable exactly when its right side equals
  that of \eqref{eq:fo_bound}.
  Applying Corollary~\ref{cor:fo_compare}(3) completes the proof.
\end{proof}

Together with the prior distance-$2$ and $2m \mid n$ odd-distance cases
noted in Section~1, Corollary~\ref{cor:fo_kim} completes the
classification for all layouts and prime powers, showing in particular
that \eqref{eq:fo_kim19} is never attained for even $d \geq 4$.

\begin{remark}\label{rem:fo_stack}
  For $2m \mid n$, equality in \eqref{eq:fo_bound} can be obtained from
  earlier constructions, as we now explain.
  At $(n, m, d) = (16, 4, 4)$ the row, whole-cell, and mixed cell--row bounds give $40$,
  $32$, and $28$; since $2m \mid n$, \citet[Corollary~III.6(i)]{kim26}
  already give maximum distance~$4$ at $k = 16$ for binary stabilizer
  codes ($j = 3$).
  For $2m \mid n$ and $1 \leq j < m$, stacking $n/(2m)$ copies of the
  prime-field code in \citep[\S 5.1, pp.~177--178]{nizuka26sita} by
  \citep[Lemma~III.5]{kim26} gives $k = n(m - j)$ and $d = j + 1$.
  We can derive the same parameters for any prime power.
  Ho's full-length checks \citep[Lemma~2.8 and Theorem~4.1]{ho26} have
  size $q^{2mj}$ and minimum rank $2m - j + 1$.
  Take normal-basis coordinates over $\mathbb{F}_{q^m}$ by inverting the
  map preceding \citep[Lemma~14]{ketkar06}.
  Expand the first coordinates in any $\mathbb{F}_q$-basis of
  $\mathbb{F}_{q^m}$ and the second in its trace-dual
  \citep[proof of Lemma~76, p.~49]{ketkar06}.
  Applying this fixed $\mathbb{F}_q$-linear isomorphism to each entry
  preserves the dimension of their span.
  By \citep[Lemma~18]{ketkar06} the trace-alternating dual is the
  Hermitian dual.
  Conjugation preserves rank, so MRD duality
  \citep{gabidulin85,ravagnani16} gives minimum rank
  $j + 1 < 2m - j + 1$ for this dual; its minimum words thus lie outside
  the checks.
  Each block contributes $2m(m - j)$ to $k$, and
  \citep[Lemma~III.5]{kim26} gives the asserted parameters.
  In particular, at $(16, 4, 4)$ that deduction already yields $k = 16$
  over every prime power, while our converse excludes $k > 16$ even for
  arbitrary quantum codes.
\end{remark}

\appendix
\section{Approximate single-layer universality with $T_{\pi/4}$}\label{app:universality}
Does adjoining $T_{\pi/4}$ on the first qudit to the
$\mathbb{F}_q$-symplectic gates give approximate universality on one
layer?
Proposition~\ref{prop:universality} answers this question affirmatively.
The answer is not used in
Sections~\ref{sec:fo_bounds}--\ref{sec:fo_attain}.

We use the notation of Section~\ref{sec:fo_prelim}.
For $N \geq 1$ let $\mathrm{U}(N)$ be the group of the $N \times N$ unitary
matrices and let $\mathrm{SU}(N)$ be its subgroup of the matrices of
determinant one.
We identify the operators on $m$ qudits with $q^m \times q^m$ matrices by
the computational basis.
Let $\mathcal{G}_{\mathrm{symp}}(m) \subset \mathrm{U}(q^m)$ denote the
subgroup generated by all $\mathbb{F}_q$-symplectic gates on
$r \in \{1, 2\}$ qudits ($r \leq m$, extended by the identity on the
remaining $m - r$ qudits); note that single-qudit symplectic gates
already include all scalar phase operators
$\mathrm{U}(1) := \{e^{i\phi} I : \phi \in \mathbb{R}\}$.
We work in the projective unitary group
$\mathrm{PU}(q^m) := \mathrm{U}(q^m)/\mathrm{U}(1)$.
Define the single-qudit diagonal gate
\[
  T_{\pi/4} := I + (e^{i\pi/4} - 1)|1\rangle\langle 1| \in \mathrm{U}(q)
\]
(using the multiplicative identity $1 \in \mathbb{F}_q$, so
$T_{\pi/4}|1\rangle = e^{i\pi/4}|1\rangle$ and
$T_{\pi/4}|y\rangle = |y\rangle$ for $y \in \mathbb{F}_q \setminus \{1\}$;
when $q = 2$, $T_{\pi/4} = \mathrm{diag}(1, e^{i\pi/4})$ is the
standard qubit $T$ gate), and let
$T_{\pi/4}^{(1)} := T_{\pi/4} \otimes I_{q^{m-1}} \in \mathrm{U}(q^m)$
apply $T_{\pi/4}$ to the first qudit.

\begin{proposition}\label{prop:universality}
  For any prime power $q$ and integer $m \geq 1$:
  \begin{enumerate}
  \item The subgroup $\mathcal{G}_{\mathrm{symp}}(m)$ contains the
    $m$-qudit Pauli group $\mathcal{P}_m$ and acts transitively on
    $\mathbb{F}_q^{2m} \setminus \{0\}$ via its induced action on Pauli
    labels.
    Consequently, $\mathcal{G}_{\mathrm{symp}}(m)$ acts irreducibly by
    conjugation on the real Lie algebra $\mathfrak{su}(q^m)$ of
    traceless skew-Hermitian $q^m \times q^m$ matrices.
  \item For any unitary gate $T \in \mathrm{U}(q^m)$, the closure of the
    projective image of $\langle \mathcal{G}_{\mathrm{symp}}(m), T \rangle$
    in $\mathrm{PU}(q^m)$ is either finite or all of $\mathrm{PU}(q^m)$.
  \item In particular, for $T = T_{\pi/4}^{(1)}$ (or any
    $T \in \mathrm{U}(q^m)$ for which the projective image of
    $\langle \mathcal{G}_{\mathrm{symp}}(m), T \rangle$ is infinite),
    the subgroup
    $\langle \mathcal{G}_{\mathrm{symp}}(m), T \rangle$ is dense in
    $\mathrm{U}(q^m)$, hence forms an approximately universal $q$-ary
    gate set on $m$ qudits (see \citep[Section~4.5]{nielsen10} and
    \citep{deutsch95,brylinski02} for background on universality).
  \end{enumerate}
\end{proposition}

We explain the idea of the proof.
By part~(1) the Pauli operators lie in $\mathcal{G}_{\mathrm{symp}}(m)$,
and $\mathcal{G}_{\mathrm{symp}}(m)$ permutes the nonzero Pauli labels
transitively.
Since conjugation by the Pauli operators acts on the lines
$\mathbb{C} P_m(v)$, $v \neq 0$, by pairwise distinct characters, this
gives the irreducibility in part~(1).
In part~(2) the Lie algebra of the closure is invariant under this
irreducible action, so it is zero or $\mathfrak{su}(q^m)$.
In part~(3) we show that $U = F T_{\pi/4} F^\dagger T_{\pi/4}$, where $F$
is the Fourier gate of Example~\ref{ex:gate_examples}, has infinite
projective order: otherwise $(\sqrt{2} - 2)/q$ would be an algebraic
integer, but its norm to $\mathbb{Q}$ is $2/q^2$.

\begin{proof}
  (1) \emph{Transitivity and irreducibility.}
  Every single-qudit Pauli operator $P_1(v)$ ($v \in \mathbb{F}_q^2$)
  induces the identity matrix $I_2 \in \mathrm{Sp}(2, \mathbb{F}_q)$ on
  labels, so $\mathcal{P}_m \subset \mathcal{G}_{\mathrm{symp}}(m)$.
  On a single qudit, by \citep[Section~5.1, Theorem~2 and Corollary~1,
  preprint p.~11]{grassl03} (reversing the conjugation convention
  inverts the induced actions and leaves the group unchanged), the
  single-qudit $\mathbb{F}_q$-symplectic gates realize the full label
  action $\mathrm{SL}(2, \mathbb{F}_q) = \mathrm{Sp}(2, \mathbb{F}_q)$
  in every characteristic.
  This group acts transitively on $\mathbb{F}_q^2 \setminus \{0\}$.
  For $m \geq 2$, given any nonzero
  $(a_1, \ldots, a_m \mid b_1, \ldots, b_m) \in \mathbb{F}_q^{2m}$,
  apply single-qudit $\mathbb{F}_q$-symplectic gates on each coordinate
  with $(a_j, b_j) \neq (0, 0)$ to map every nonzero pair to $(1, 0)$
  while fixing zero pairs.
  Swap one such coordinate into the first position (permuting both $X$
  and $Z$ sectors identically, which is a two-qudit
  $\mathbb{F}_q$-symplectic gate).
  For every other coordinate $k > 1$ with transformed entry $(1, 0)$,
  applying the inverse controlled-addition gate
  $\mathrm{CADD}_{1 \to k}^{-1} : |y_1, y_k\rangle \mapsto
  |y_1, y_k - y_1\rangle$ in $\mathcal{G}_{\mathrm{symp}}(m)$
  \citep[\S 5.1, Lemma~2, preprint p.~12]{grassl03} sends
  $(a_1, a_k \mid b_1, b_k) = (1, 1 \mid 0, 0)$ to $(1, 0 \mid 0, 0)$,
  clearing every remaining nonzero pair and yielding
  $(1, 0, \ldots, 0 \mid 0, \ldots, 0)$.
  Thus $\mathcal{G}_{\mathrm{symp}}(m)$ acts transitively on
  $\mathbb{F}_q^{2m} \setminus \{0\}$.

  The $q^{2m} - 1$ traceless Pauli matrices
  $\{P_m(v) : v \in \mathbb{F}_q^{2m} \setminus \{0\}\}$ form a
  $\mathbb{C}$-basis of $\mathfrak{sl}(q^m, \mathbb{C})$,
  the space of the traceless complex $q^m \times q^m$ matrices,
  and satisfy
  $P_m(u) P_m(v) P_m(u)^\dagger = \zeta_p^{-\langle u, v \rangle_t} P_m(v)$
  under the $n = 1$ case of \eqref{eq:mt}.
  By nondegeneracy of $\langle \cdot, \cdot \rangle_t$, the characters
  $u \mapsto \zeta_p^{-\langle u, v \rangle_t}$ are pairwise distinct
  for $v \in \mathbb{F}_q^{2m} \setminus \{0\}$.
  For $X = \sum_{w \neq 0} c_w P_m(w)$ and $v \neq 0$ this gives
  $q^{-2m} \sum_{u} \zeta_p^{\langle u, v \rangle_t} P_m(u) X P_m(u)^\dagger
  = c_v P_m(v)$ by the orthogonality of characters, where $u$ runs over
  $\mathbb{F}_q^{2m}$.
  Hence any nonzero $\mathrm{Ad}(\mathcal{P}_m)$-invariant
  $\mathbb{C}$-subspace of $\mathfrak{sl}(q^m, \mathbb{C})$ contains
  $\mathbb{C} P_m(v)$ for at least one $v \neq 0$, and transitivity of
  $\mathcal{G}_{\mathrm{symp}}(m)$ on $\mathbb{F}_q^{2m} \setminus \{0\}$
  forces any nonzero $\mathrm{Ad}(\mathcal{G}_{\mathrm{symp}}(m))$-invariant
  $\mathbb{C}$-subspace to equal $\mathfrak{sl}(q^m, \mathbb{C})$.
  If $W \subseteq \mathfrak{su}(q^m)$ is a nonzero
  $\mathrm{Ad}(\mathcal{G}_{\mathrm{symp}}(m))$-invariant
  $\mathbb{R}$-subspace, then $W + iW \subseteq \mathfrak{sl}(q^m, \mathbb{C})$
  is a nonzero $\mathrm{Ad}(\mathcal{G}_{\mathrm{symp}}(m))$-invariant
  $\mathbb{C}$-subspace, so $W + iW = \mathfrak{sl}(q^m, \mathbb{C})$.
  Since elements of $W$ are skew-Hermitian and elements of $iW$ are
  Hermitian, $W \cap iW = \{0\}$, whence
  $\dim_{\mathbb{R}} W = \dim_{\mathbb{C}}(W + iW) = q^{2m} - 1
  = \dim_{\mathbb{R}} \mathfrak{su}(q^m)$ and $W = \mathfrak{su}(q^m)$
  (cf.\ \citep[Lemma~2]{zhu17} for the transitivity criterion, and
  \citep[\S 4.1.3, (4.13)--(4.18), and Proposition~12.2,
  pp.~158--159]{heinrich21} for the gate description and the unitary
  $2$-design criterion).

  (2) \emph{The closure of the projective image.}
  Let $G \subseteq \mathrm{PU}(q^m)$ be the closure of the
  projective image of $\langle \mathcal{G}_{\mathrm{symp}}(m), T \rangle$.
  As a closed subgroup of the compact connected Lie group
  $\mathrm{PU}(q^m)$ (whose Lie algebra is identified with
  $\mathfrak{su}(q^m)$), $G$ is a compact Lie subgroup whose identity
  component $G^\circ$ is normal in $G$, so its Lie algebra
  $\mathfrak{g} \subseteq \mathfrak{su}(q^m)$ is
  $\mathrm{Ad}(\mathcal{G}_{\mathrm{symp}}(m))$-invariant.
  By part~(1), either $\mathfrak{g} = \{0\}$ (so $G$ is $0$-dimensional
  and compact, hence finite) or $\mathfrak{g} = \mathfrak{su}(q^m)$ (so
  $G^\circ = \mathrm{PU}(q^m)$ by connectedness of $\mathrm{PU}(q^m)$,
  and hence $G = \mathrm{PU}(q^m)$).

  (3) \emph{Density.}
  Whenever the projective image of
  $\langle \mathcal{G}_{\mathrm{symp}}(m), T \rangle$ is infinite, $G$
  cannot be finite, so part~(2) gives $G = \mathrm{PU}(q^m)$.
  Because $\mathcal{G}_{\mathrm{symp}}(m)$ contains the scalar subgroup
  $\mathrm{U}(1)$ and the quotient map
  $\mathrm{U}(q^m) \to \mathrm{PU}(q^m)$ is open, density of the
  projective image of $\langle \mathcal{G}_{\mathrm{symp}}(m), T \rangle$
  in $\mathrm{PU}(q^m)$ implies
  $\overline{\langle \mathcal{G}_{\mathrm{symp}}(m), T \rangle}
  = \mathrm{U}(q^m)$.

  It remains to show that the projective image of
  $\langle \mathcal{G}_{\mathrm{symp}}(m), T_{\pi/4}^{(1)} \rangle$
  is infinite for every prime power $q \geq 2$.
  Consider $U := F T_{\pi/4} F^\dagger T_{\pi/4} \in \mathrm{U}(q)$,
  so $U \otimes I_{q^{m-1}} \in
  \langle \mathcal{G}_{\mathrm{symp}}(m), T_{\pi/4}^{(1)} \rangle$.
  Put $z := e^{i\pi/4}$.
  Then $\det U = z^2$, and expanding both phase gates and using
  $|\langle 1 | F | 1 \rangle|^2 = 1/q$ gives
  \[
    \mathrm{Tr}\,U = q + 2(z - 1) + \frac{(z - 1)^2}{q}.
  \]
  If the projective class of $U \otimes I_{q^{m-1}}$ had finite order
  $M \geq 1$, then $U^M = \lambda I_q$ for some $\lambda \in \mathbb{C}^*$,
  so $\lambda^q = \det(U^M) = z^{2M}$ is a root of unity and hence all
  eigenvalues of $U$ are roots of unity.
  Then $\mathrm{Tr}\,U$ is an algebraic integer, so
  $z^{-1}(\mathrm{Tr}\,U - q - 2(z - 1)) = z^{-1}(z - 1)^2/q
  = (\sqrt{2} - 2)/q$ would be an algebraic integer in
  $\mathbb{Q}(\sqrt{2})$; however, its norm to $\mathbb{Q}$ is $2/q^2$,
  which is not an integer for any $q \geq 2$, a contradiction.
  Therefore the projective class of $U \otimes I_{q^{m-1}}$ has infinite
  order, completing the proof.
\end{proof}

We add three remarks to Proposition~\ref{prop:universality}.

\begin{remark}[Related criteria]\label{rem:app_criteria}
  Part~(2) of Proposition~\ref{prop:universality} is related to the following
  criteria for universality in the literature.
  For finite sets of determinant-one lifts, see
  \citep{sawicki17} for the scalar-commutant criterion
  and \citep[Theorem~4, p.~3]{borda26} for the criterion using
  infinitude and adjoint irreducibility.
  For $m = 1$ and $q = p$, \citep[Corollary~27, p.~11]{borda26} gives
  universality on adjoining any gate outside the Clifford group modulo
  phases (whereas the composite cyclic-label case in
  \citep[Theorem~30]{borda26} uses $(\mathbb{Z}/q\mathbb{Z})^2$ rather
  than $\mathbb{F}_q^2$ for nonprime prime powers $q$), and for the qubit $H, T, \mathrm{CNOT}$
  case, cf.\ \citep[Eq.~(2)]{boykin00}.
\end{remark}

\begin{remark}[Finite sets of gates]\label{rem:app_finite}
  The group $\mathcal{G}_{\mathrm{symp}}(m)$ is generated by infinitely many
  gates, and a finite set of gates is needed in the Solovay--Kitaev theorem.
  We explain how Proposition~\ref{prop:universality} gives a finite
  approximately universal set of gates.
  For fixed $q$ and $m$, let $\mathcal{F} \subset \mathrm{SU}(q^m)$ be a
  finite inverse-closed subset whose generated subgroup
  $\langle \mathcal{F} \rangle$ is dense in $\mathrm{SU}(q^m)$.
  By the Solovay--Kitaev theorem \citep{kitaev97,dawson06}, every special unitary in
  $\mathrm{SU}(q^m)$ can be approximated to operator-norm accuracy
  $\varepsilon$ by a word of length $\mathrm{polylog}(1/\varepsilon)$ in
  $\mathcal{F}$, yielding approximation of arbitrary unitaries in
  $\mathrm{U}(q^m)$ up to a global phase.
  To verify finiteness of the projective image of
  $\mathcal{G}_{\mathrm{symp}}(m)$ for every prime power $q$, note that if
  $V \in N_{\mathrm{U}(q^m)}(\mathcal{P}_m)$ satisfies
  $V P_m(x) V^\dagger = \lambda P_m(y)$, taking determinants gives
  $\lambda^{q^m} = \det P_m(x)/\det P_m(y)$, leaving at most $q^m$
  possibilities for $\lambda$ for each pair $(x, y)$.
  Since $\{P_m(x)\}$ is a finite spanning set of
  $\mathbb{C}^{q^m \times q^m}$, only finitely many conjugation actions on
  $\mathcal{P}_m$ are possible, and the kernel of this action consists
  solely of scalars.
  Thus the projective image of $N_{\mathrm{U}(q^m)}(\mathcal{P}_m)$ is
  finite, and hence so is that of $\mathcal{G}_{\mathrm{symp}}(m)$.

  To obtain a finite approximately universal set $\mathcal{F}$ from
  Proposition~\ref{prop:universality}, take determinant-one lifts of the
  finitely many projective classes in the image of
  $\mathcal{G}_{\mathrm{symp}}(m)$ in $\mathrm{PU}(q^m)$, a
  determinant-one lift of the projective class of $T_{\pi/4}^{(1)}$, the
  finite center of
  $\mathrm{SU}(q^m)$, and their inverses: by
  Proposition~\ref{prop:universality} and compactness, the closure
  $\overline{\langle \mathcal{F} \rangle}$ projects onto
  $\mathrm{PU}(q^m)$ and contains the center of $\mathrm{SU}(q^m)$, hence
  equals $\mathrm{SU}(q^m)$.
  When $[\mathbb{F}_q : \mathbb{F}_p] > 1$, the single-site Frobenius
  permutation $|y\rangle \mapsto |y^p\rangle$ acts on Pauli labels by
  $(a, b) \mapsto (a^p, b^p)$ by invariance of
  $\mathrm{Tr}_{\mathbb{F}_q/\mathbb{F}_p}$; this map is
  $\mathbb{F}_p$-linear but fails $\mathbb{F}_q$-linearity, so the
  projective image of $\mathcal{G}_{\mathrm{symp}}(m)$ is a proper
  subgroup of the finite projective normalizer.
  Adjoining another Pauli-normalizing gate (such as the $\mathbb{F}_4$
  gate $G|x\rangle = |x^2\rangle$ of Example~\ref{ex:gate_examples}) therefore stays in the finite
  branch of Proposition~\ref{prop:universality}(2) and does not yield
  universality.
\end{remark}

\begin{remark}[Fault tolerance]\label{rem:app_fault}
  While
  $\langle \mathcal{G}_{\mathrm{symp}}(m), T_{\pi/4}^{(1)} \rangle$
  is approximately universal on a single $m$-qudit layer, neither branch
  of Lemma~\ref{lem:fault_bounds} applies directly to circuits containing
  $T_{\pi/4}^{(1)}$: by Proposition~\ref{prop:universality}(3), adjoining
  $T_{\pi/4}^{(1)}$ yields infinite projective image, so $T_{\pi/4}^{(1)}$
  cannot normalize $\mathcal{P}_m$ for any prime power $q$.
  Hence Proposition~\ref{prop:universality} is a statement on the group
  generated by the gates, and it is not a statement on fault tolerance.
  A similar distinction arises for fault-tolerant computation with qubit
  codes in the Hamming metric (see, for example,
  \citep[Section~10.6]{nielsen10}).
  A fault-tolerant implementation using magic states would require a
  separate construction and analysis (cf.\ \citep[\S VII]{delfosse24stack}).
  We do not consider it in this paper.
\end{remark}

\section*{Declarations}
\noindent\textbf{Declaration of competing interest.}
The authors declare that they have no known competing financial
interests or personal relationships that could have appeared to
influence the work reported in this paper.

\medskip\noindent\textbf{Data availability.}
No data sets were generated or analyzed in this work.

\medskip\noindent\textbf{Declaration of generative AI and AI-assisted
technologies in the manuscript preparation process.}
The authors used Google Gemini and ChatGPT (OpenAI)  for the literature search, for drafting and checking proofs,
examples and parts of the text, and for improving the language and
readability of the paper.
The authors reviewed and edited the content as needed and take full
responsibility for the content of this paper.

\medskip\noindent\textbf{Acknowledgment.}
The first author's work was supported in part by JSPS KAKENHI Grant
Number JP23K10980.
He also acknowledges access to OpenAI models through the ChatGPT for
Academic Researchers program.

%\bibliographystyle{abbrvnat}
%\bibliography{mrabbrev,mybib}

\setlength{\bibsep}{3pt plus 1pt minus 1pt}

\end{document}